\documentclass[Afour,sagev,times]{sagej}

\usepackage{moreverb,url}
\usepackage{siunitx}
\DeclareSIUnit{\lux}{lx}
\DeclareSIUnit{\dBm}{dBm}

\usepackage{mhchem}
\usepackage{ragged2e}
\usepackage{csquotes}

\usepackage{xurl}
\usepackage[colorlinks,bookmarksopen,bookmarksnumbered,citecolor=red,urlcolor
=red]{hyperref}

\newcommand\BibTeX{{\rmfamily B\kern-.05em \textsc{i\kern-.025em b}\kern-.08em
T\kern-.1667em\lower.7ex\hbox{E}\kern-.125emX}}

\def\volumeyear{2026}

\begin{document}

\runninghead{Büning and Ballas}

\title{Power Densities of Energy Harvesting Systems -- A Comprehensive
Overview
%\itshape{SAGE Publications}
}

\author{Adrian Büning\affilnum{1} and Rüdiger G. Ballas\affilnum{1}}

\affiliation{\affilnum{1}Wilhelm Büchner Hochschule, Germany\\
%\affilnum{2}SAGE Publications Ltd, UK
}

\corrauth{Rüdiger G. Ballas, Wilhelm Büchner Hochschule,
Department of Engineering Sciences,
Hilpertstrasse 31,
Darmstadt, Hesse,
64295, Germany.}

\email{ruediger.ballas@wb-fernstudium.de}

\begin{abstract}
With the rapid growth of the Internet of Things (IoT), sustainable and
maintenance-free power supplies for distributed sensor systems are becoming
increasingly important. This paper presents a systematic literature and market
review of six major energy harvesting technologies: indoor photovoltaics,
thermoelectric generators, piezoelectricity, triboelectric nanogenerators, RF
energy harvesting, and hybrid systems.
A central contribution is the consistent distinction between three
power-density levels: physical theoretical limits, laboratory values reported
in research, and realistically achievable system values in commercial
applications. The analysis reveals a structural reality gap: laboratory results
overestimate practical system performance by one to two orders of magnitude
across all technologies.
Among individual technologies, indoor photovoltaics offers the highest
realistic power density, reaching
\SIrange{20}{100}{\micro\watt\per\centi\metre\squared} under
\SIrange{200}{1000}{\lux}, and is the most commercially mature option.
Thermoelectric generators achieve
\SIrange{10}{60}{\micro\watt\per\centi\metre\squared} for $\mathrm{\Delta T}
\geq \SI{10}{\kelvin}$ with high continuity. Piezoelectric harvesters provide
\SIrange{50}{800}{\micro\watt\per\centi\metre\cubed} in resonant vibration
environments but are frequency-sensitive. TENG and RF harvesting remain limited
to niche applications.
System-level analysis shows that power management reduces usable output to
about \SI{54}{\percent} of raw harvested power. Overall, hybrid systems enabled
by dual-source PMICs appear most promising for future battery-free IoT
applications.
\end{abstract}


\maketitle

\section{Introduction}
\label{I}
Energy harvesting (EH) refers to the extraction of small amounts of energy from
ambient sources (ambient energy), such as light, heat, mechanical vibrations,
or electromagnetic fields.
These forms of energy are available in almost all natural and
technical environments.
Energy harvesting utilizes these energy sources to
enable electronic
systems to operate self-sufficiently, that is, without an external power supply
or
regular
battery changes. In contrast to conventional
energy sources,
energy harvesting does not aim to provide high power outputs, but rather
to continuously supply micro-consumers, such as those typically
found in IoT devices,
cyber-physical systems (CPS) and autonomous sensor systems.

With the increasing prevalence of such systems, energy harvesting has
steadily gaine importance as a key technology for self-powered 
applications~\cite{Akinaga2020}.

\subsection{Motivation and problem statement}
\label{I.B}

The rapid expansion of the IoT poses fundamental challenges
to the conventional power supply for distributed sensor systems.
According to forecasts in the Ericsson Mobility Report, by 2030, 
more than 35 billion IoT devices worldwide will be actively 
connected~\cite{Jonsson2025}. A
significant proportion of these will be battery-powered with far-reaching
environmental and logistical consequences. The global market for
primary batteries alone generates several hundred thousand tons of hazardous
waste annually, as
lithium-ion and alkaline cells, despite existing recycling processes,
are economically costly
and have limited recovery efficiency~\cite{Harper2019}. In addition, in
industrial, infrastructural, or medical environments, a
scheduled battery change is often associated with significant costs, system
downtime, 
or even safety risks. Thus, an alternative connection with the
main supply may
not be possible.

Energy harvesting offers a promising alternative by converting locally
available ambient energy, such as light, heat, vibration or electromagnetic
fields, into usable electrical energy, thereby enabling maintenance-free 
long-term operation of distributed systems~\cite{Du2025}, \cite{Spies2026}.

However, various energy harvesting technologies differ
considerably in terms of their performance, operating conditions, and the
parameters
used to describe them. This gives rise to a key methodological problem: a
direct comparison of technologies is often difficult in the scientific
literature,
as no uniform measurement standards exist. Photovoltaic systems are 
typically specified in \si{\watt\per\metre\squared} relative to the active
cell area, thermoelectric
generators in \si{\micro\watt\per\centi\metre\squared} relative to the
contact area, piezoelectric transducers in
\si{\micro\watt\per\centi\metre\cubed} relative to the material volume, and
RF harvester performance
is often specified as Power Conversion Efficiency (PCE; ratio of electrical
output power to incident power) as a percentage at a defined
input power in \si{\dBm}. An uncritical
comparison of these
values would lead to incorrect conclusions. Furthermore,
there was a significant discrepancy between the 
peak values achieved under ideal
laboratory conditions and the
power densities usable under real-world environmental conditions. This
heterogeneity considerably complicates the selection of suitable
technologies for specific
applications and justifies the need for systematic,
standardized analysis.

\subsection{Objectives and contribution of the paper}
\label{I.C}
The aim of this paper is to systematically record, normalize, and
present a comparative overview of the power densities of the most important
energy harvesting technologies
based on standardized criteria. To this end, recent
research findings from peer-reviewed sources, primarily from to 2020–2026,
are evaluated,
typical power ranges under realistic operating conditions
and the technologies classified according to their physical operating
principles,
material properties, and environmental requirements.

A particular contribution of this work lies in the comprehensive
discrepancy analysis between laboratory values and market-ready practices, as
well as in the
development
of a cross-technology suitability matrix that provides developers with a sound
basis for selecting the optimal transducer principle
depending on the application scenario. Furthermore, using
system-level efficiency chain analysis and duty cycle modelling, it is
demonstrated
under which real-world operating conditions energy harvesting
can ensure the power supply for autonomous systems.

\subsection{Research question}
\label{I.D}
This paper addresses the following central research question:
\noindent\textit{Which energy harvesting technologies deliver the highest
usable
power
densities under realistic
environmental conditions,
and how do these technologies differ in terms of efficiency,
material properties, and typical applications?}

\noindent To provide a structured answer, the following sub-questions (SQ) were
examined.
\begin{itemize}
\item[SQ1] What power densities are reported in the current literature under
comparable and realistic conditions and how can
    these be normalized across technologies?
\item[SQ2] What discrepancy exists between scientific laboratory values
and the power densities of market-ready products and to what exxtent is this
attributable?
\item[SQ3] Which environmental factors (illuminance, temperature gradient,
vibration frequency, and RF field strength) have the greatest influence on
usable power density?
\item[SQ4] Which technologies are suitable for which application scenarios
(Industrial IoT, wearables, smart buildings) and can
universally applicable
    selection criteria be derived from this?
\item[SQ5] Which trends in materials science and systems engineering
will significantly increase the usable power densities in the coming years?
\end{itemize}

\subsection{Structure of the paper}
\label{I.E}

Following this introduction, Chapter~\ref{II} derives the physical
principles underlying the energy harvesting technologies under consideration.
In doing so, the relevant conversion principles are mathematically modelled,
and
theoretical performance limits, such as the Shockley–Queisser limit for
photovoltaics
or the Carnot efficiency for thermoelectrics, are established as benchmarks for
the
subsequent analysis. Chapter~\ref{III} describes the methodology of the
systematic
literature search, including the databases used, search terms, 
and the inclusion and exclusion criteria. In Chapter~\ref{IV}, the
results
of the search are presented on a technology-specific basis and the power
densities are compared using
standardized parameters. Chapter~\ref{V} bridges the gap in
market practice: representative commercially available
energy harvesting systems and their real-world power densities.
Chapter~\ref{VI} presents the results of a comprehensive evaluation,
including discrepancy analysis, system-level efficiency chain analysis, and
duty cycle modelling, and provides a suitability matrix for typical
application scenarios. Sub-questions SQ1 to SQ5 were explicitly
answered.
Finally, Chapter~\ref{VII} summarizes the key findings and
provides an outlook on the future developments in the field of energy
harvesting.

\section{Fundamentals of energy harvesting}
\label{II}

\subsection{Definition and classification of energy harvesting}
\label{II.A}

Building on the definition and rationale introduced in Chapter~\ref{I} this
section quantitatively derives the fundamental physical principles of the five
converter technologies under consideration and establishes the methodological
parameters for the subsequent technology comparison.
The focus is on technology-specific operating principles as well as
physical upper limits, which serve as reference points for the discrepancy
analysis
in Chapter~\ref{VI}.

The relevance of energy harvesting has significantly increased 
in recent years. Particularly in the context of the Internet of Things (IoT),
CPS, wearable electronics, and industrial automation
(Industry 4.0), sensor systems
are increasingly being deployed in environments where wired
power supply is not feasible and battery replacement is technically complex,
economically unattractive, or poses a safety risk. Energy harvesting
enables long-term energy supply in these scenarios without
external intervention, thereby contributing to greater reliability, lower
operating costs, and an improved environmental footprint~\cite{Akinaga2020}.

Various energy harvesting technologies exhibit varying
levels of technological maturity, ranging from commercially established
solutions
(PV, TEG)
to systems that are predominantly at the research and prototype stages
(TENG, flexible hybrid generators). The widespread availability
of usable ambient energy in
industrial and urban areas forms the basis for considering energy
harvesting as a key technology for future IoT infrastructure~\cite{Du2025},
\cite{Spies2026}.

\begin{figure*}[htbp]
    \centering
    \includegraphics[width=\textwidth]{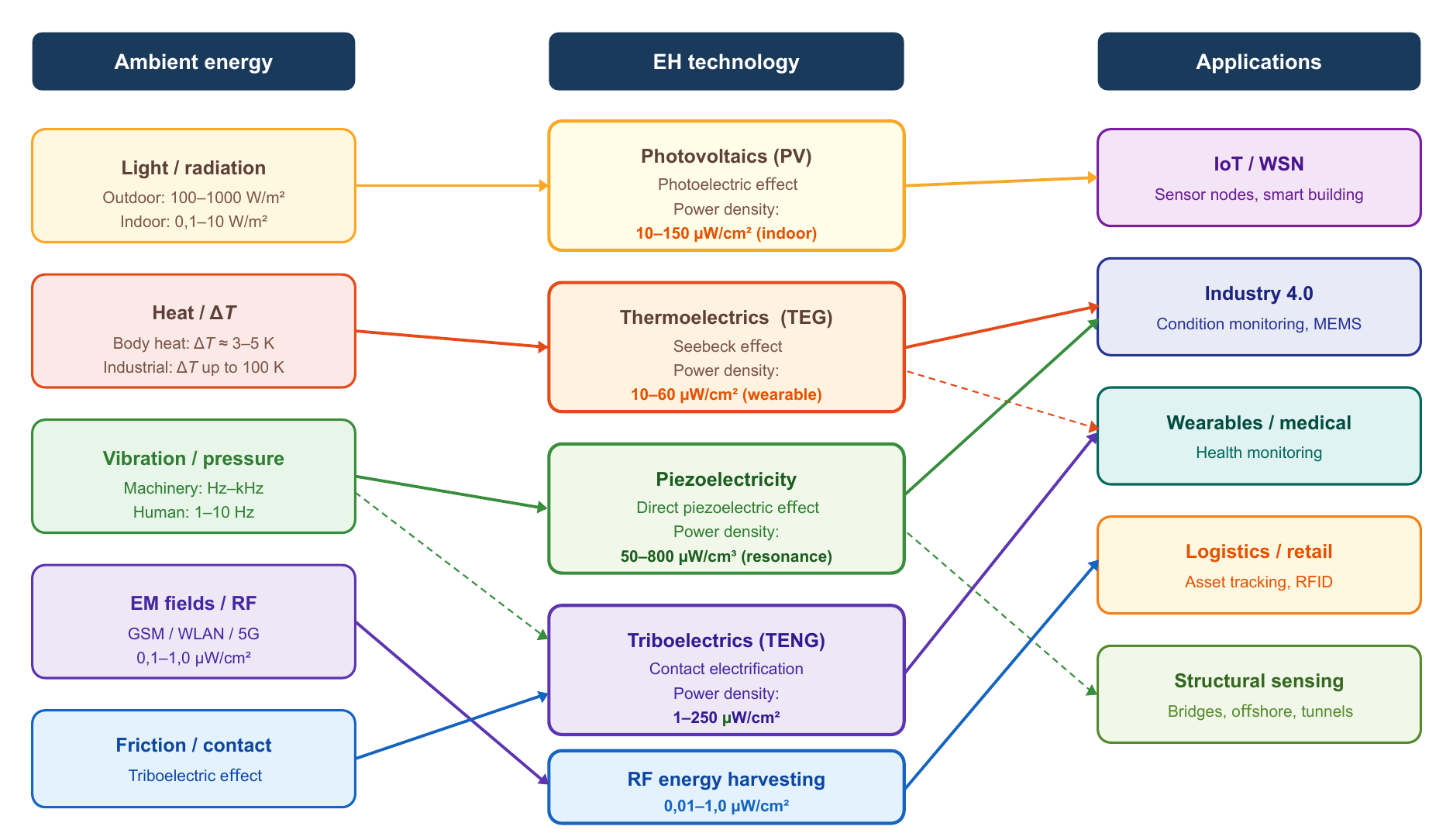}
\caption{Taxonomy of the energy harvesting technologies under consideration:
Ambient energy sources (left), conversion principles with typical
power densities (centre)
and fields of application (right). Dashed arrows indicate
secondary applications and hybrid operation. The power densities given are
for guidance only;
their validation based on the literature review is carried out in
Chapter~\ref{IV}, and
their suitability for specific application scenarios in Chapter~\ref{VI}.}
    \label{fig_Taxonomie}
\end{figure*}

Figure~\ref{fig_Taxonomie} provides an overview of the 
energy sources under consideration, the conversion principles derived from
them, and typical
fields of application.

\subsection{Typical applications and performance requirements}
\label{II.B}

Energy harvesting is used in a wide range of modern applications,
particularly where a long-term, maintenance-free power supply
is required, 
and a wired power supply is not feasible. The suitability of an
EH technology for a specific application scenario depends not only
on
the achievable power density but also on the ratio between
the continuous harvest yield and the power requirements of the target
electronics.

A key field of application is in \textbf{IoT sensor nodes and wireless sensor
networks (WSN)}, which are used in areas such as environmental monitoring,
smart buildings, and
predictive maintenance or logistics. Typical sensors for
temperature, humidity, or \ce{CO2} require only
\SIrange{5}{20}{\micro\watt} in standby mode,
whereas BLE or ZigBee transmission requires a short-term peak power of
\SIrange{10}{30}{\milli\watt}~\cite{2026a}. This
discrepancy between the continuous
power consumption and the required peak power is characteristic of almost all
IoT applications and necessitates dedicated energy buffering.

In the field of \textbf{industrial condition
monitoring}, sensors are used in motors, pumps, and gearboxes. The
standby power consumption
here, at \SIrange{50}{200}{\micro\watt}, is higher than that of simple
environmental sensors, while the peak power during data transmission via
\textit{Wireless}HART~\cite{2013d} can
reach \SIrange{1}{5}{\milli\watt}~\cite{Tran2020}, \cite{Hansen2020}.
Vibration and waste heat are available as energy sources directly at 
installation sites, which makes industrial environments particularly attractive
for EH systems.

In the field of \textbf{wearables and medical technology}, the power
requirements
typically range from \SIrange{50}{500}{\micro\watt} for heart monitors,
activity trackers, and glucose sensors~\cite{Someya2016}.
Biomechanical energy sources derived from human movement alone,
particularly in the case of irregular movement in the \SI{}{\hertz}
range, are
generally
insufficient to ensure an uninterrupted power supply~\cite{Zhao2026}.

For \textbf{asset tracking and logistics}, system power requirements of less
than
\SI{10}{\micro\watt} are achievable provided that the transmission intervals
are
significantly reduced.
This enables operation using only ambient field sources~\cite{Wang2026a}.

In addition to the scenarios described above, outdoor applications frequently
use energy-efficient LoRaWAN nodes, whose power requirements
typically
lie in the range of \SIrange{10}{20}{\micro\watt} in standby and
\SIrange{20}{50}{\milli\watt} during transmission~\cite{Bouguera2018}.
Table~\ref{tab_Leistungsanforderungen}
summarizes the typical power requirements of all the
application scenarios considered. This serves as a frame of reference
for the
evaluation of technologies, as described in Chapter~\ref{VI}.

\begin{table*}[t]
\renewcommand{\arraystretch}{1.2}
\newcolumntype{L}[1]{>{\RaggedRight\arraybackslash}p{#1}}
    \centering
    \caption{Power requirements for typical residential application scenarios}
    \label{tab_Leistungsanforderungen}
    \begin{tabular}{L{5.5cm}L{4.5cm}L{2.7cm}L{3cm}}
\hline
\textbf{Application scenario} & \textbf{Protocol} & \textbf{Standby power} &
\textbf{Peak power} \\
\noalign{\smallskip}\hline\noalign{\smallskip}
%\hline
Temperature / climate sensor & BLE / ZigBee & \SIrange{5}{20}{\micro\watt} &
\SIrange{10}{30}{\milli\watt} \\ 
\noalign{\smallskip}\hline\noalign{\smallskip}

%\hline

Vibration monitoring (IIoT) & \textit{Wireless}HART &
\SIrange{50}{200}{\micro\watt} & \SIrange{1}{5}{\milli\watt} \\
\noalign{\smallskip}\hline\noalign{\smallskip}

LoRaWAN outdoor node & LoRaWAN & \SIrange{10}{20}{\micro\watt} &
\SIrange{20}{50}{\milli\watt} \\ \noalign{\smallskip}\hline\noalign{\smallskip}
        
Asset tracking / logistics & passive ambient IoT & $<\SI{10}{\micro\watt}$ &
$<\SI{10}{\micro\watt}$ \\ \noalign{\smallskip}\hline\noalign{\smallskip}
        
Wearable heart monitor & BLE & \SIrange{50}{200}{\micro\watt} &
\SIrange{5}{15}{\milli\watt} \\ \noalign{\smallskip}\hline\noalign{\smallskip}
        
Structural sensors & LoRa / \textit{Wireless}HART &
\SIrange{20}{100}{\micro\watt} & \SIrange{1}{10}{\milli\watt} \\
\noalign{\smallskip}\hline\noalign{\smallskip}
    \end{tabular}
\end{table*}

The question of which EH technology is suitable for which of these scenarios
is systematically addressed in Chapter~\ref{VI} based on the research
and market data from
Chapters~\ref{IV} and~\ref{V}.

\subsection{System architecture and efficiency chain}
\label{II.C}

\begin{figure*}[htbp]
    \centering
    \includegraphics[width=\textwidth]{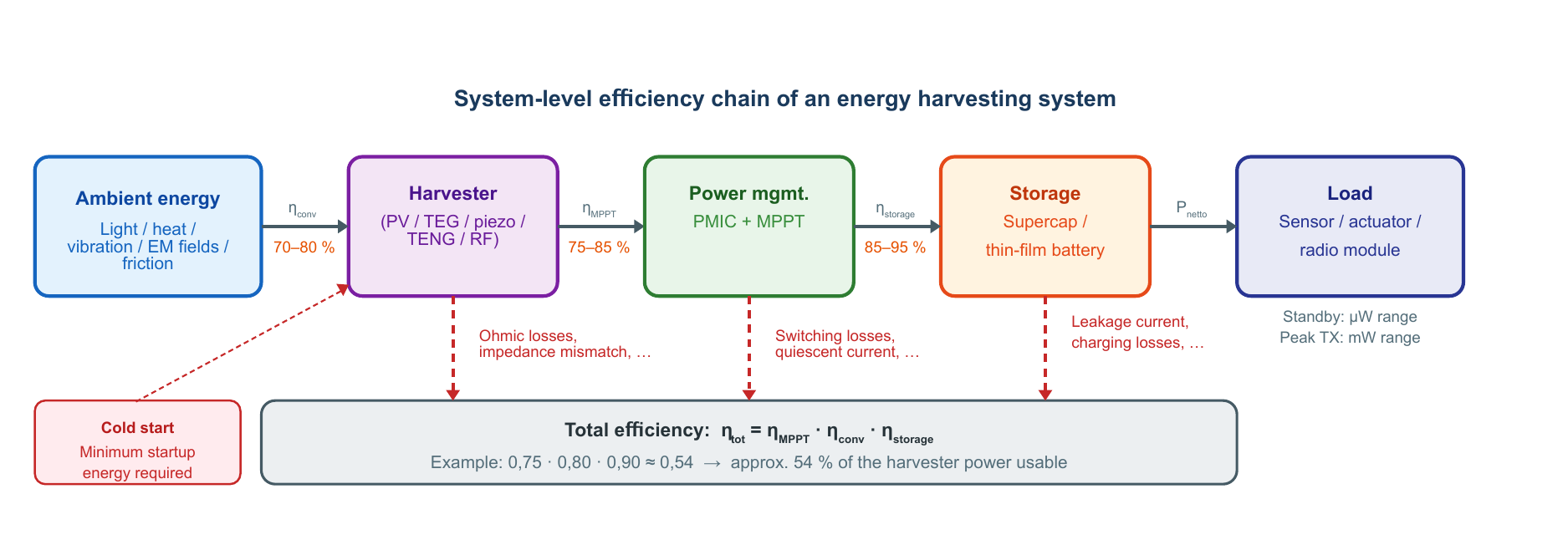}
\caption{System-level efficiency chain of an energy harvesting system with
typical efficiency ranges for the individual stages. Red dotted arrows
indicate loss paths; the calculation example uses reference values from the
midpoint of the specified efficiency ranges as a
reference calculation; the quantitative system analysis is carried out in
Section~\ref{VI.C}.}
    \label{fig_Effizienzkette}
\end{figure*}

An energy harvesting system typically consists of four main functional
components: an energy converter (harvester),
a power management integrated circuit (PMIC), an
energy storage device, and a sensor or actuator as the payload.
Figure~\ref{fig_Effizienzkette} schematically illustrates the system-level
efficiency chain
with typical efficiency ranges of the individual
stages.
The \textbf{Harvester} converts ambient energy into an initial
raw electrical voltage. Depending on the technology, this takes a wide variety
of
forms: piezoelectric and triboelectric converters generate
high-frequency alternating voltages with peak values of several hundred volts
at
low current;
TEGs supply direct voltage in the millivolt range, and photovoltaic cells
provide
a load-dependent DC voltage. In all cases,
downstream
conditioning is essential before energy can be utilized.

\textbf{Power management} comprises of several functional stages. For
AC voltage sources (piezo, TENG, and RF), rectification is
required first.
Passive diode bridges are inefficient at low
input power; modern CMOS topologies with actively
controlled MOSFETs and gate compensation techniques significantly reduce this
loss
and enable operation from as low as \SI{-19.4}{\dBm}
input power~\cite{Wang2026a}. 
A downstream DC/DC converter adjusts the voltage level to the
operating voltage of the load, and modern PMICs additionally implement
Maximum Power Point
Tracking (MPPT), which dynamically adjusts the input resistance to the internal
resistance
of the harvester. Without MPPT, the extractable power can be decreased by more
than
\SI{50}{\percent} under varying
environmental conditions.

An \textbf{energy storage device}, typically a supercapacitor or a
thin-film battery, buffers the continuously harvested energy and makes it
available on demand as short-term peak power, for example, for
radio transmission. The leakage currents and charging losses reduce the
effective
amount of usable energy.

\subsubsection{Overall efficiency and systemic losses}
\label{II.C.1}

The net usable power at the output of the efficiency chain is given by
the product of the partial efficiencies of the individual stages:
\[
\eta_{\mathrm{tot}} = \eta_{\mathrm{conv}} \cdot \eta_{\mathrm{MPPT}} \cdot
\eta_{\mathrm{storage}}
\]
Under representative assumptions for standard PMICs
-- $\eta_{\mathrm{MPPT}} = 0.80$, $\eta_{\mathrm{conv}} = 0.75$ and
$\eta_{\mathrm{storage}} = 0.90$ --
the overall efficiency was approximately \SI{54}{\percent}.
Therefore, of the physically converted harvester power, only
slightly
more
than half of the payload
is available permanently. This factor forms the basis for the
quantitative duty-cycle analysis described in Section~\ref{VI.C}.

A critical aspect in practice is the cold-start issue: the PMIC
requires a defined
minimum amount of energy to start-up. If the available ambient power is
permanently
below this level, the system efficiency remains zero. This
explains the
failure of numerous laboratory concepts under real-world scenarios.

\subsection{Physical principles of the most important
EH technologies}
\label{II.D}

\subsubsection{Photovoltaics: Principles of operation and physical
limitations}
\label{II.D.1}

Photovoltaics (PV) are one of the most widely used and technologically
mature energy harvesting methods. The operating principle is based on the
photoelectric effect: photons with sufficient energy generate
electron-hole pairs in the semiconductor material, which are separated by the
built-in electric
field of a p-n junction and enable an electric current
to flow.

For energy harvesting applications,
\textbf{indoor photovoltaics (IPV)} are particularly relevant, as many IoT and
sensor systems are
operated indoors.
The available light spectrum differs fundamentally from
sunlight: while outdoor illumination under standard test conditions (AM 1.5G)
has
an irradiance of \SI{1000}{\watt\per\metre\squared}, the
optical power density of typical indoor lighting is only
\SIrange{0.1}{10}{\watt\per\metre\squared}. Furthermore,
LEDs and fluorescent lamps have narrower spectra, which alters the requirements
for the spectral sensitivity of semiconductor materials.

\begin{figure*}[htbp]
    \centering
    \includegraphics[width=\textwidth]{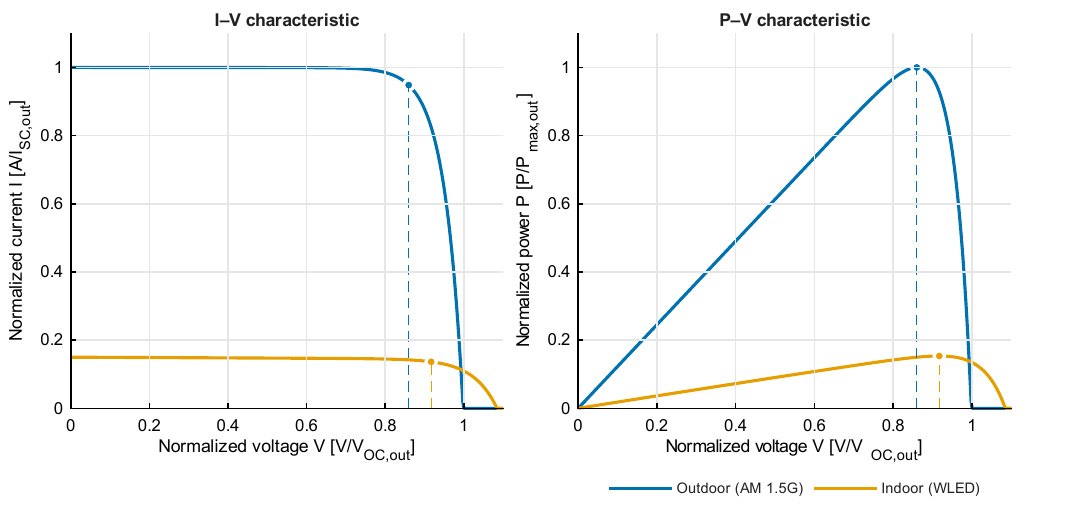}
\caption{I-V curve (left) and P-V curve (right) of a
photovoltaic cell for outdoor (AM\,1.5G, blue) and indoor conditions (WLED,
\SI{1000}{\lux}, orange),
normalised to $I_{\mathrm{sc,out}}$. The model uses parameters from a
high-quality indoor-optimised cell (OPV/a-Si: $R_{\mathrm{sh}} =
\SI{10}{\kelvin\per\Omega}$,
$I_0 = \SI{10e-12}{\ampere}$); absolute short-circuit currents and
output powers differ by about three orders of magnitude
($I_{\mathrm{sc,in}}/I_{\mathrm{sc,out}} \approx 1/300$),
which is why the indoor curve has been scaled up by this factor for visibility.
The small difference in fill factor results mainly from the
$\approx \SI{37}{\milli\volt}$ lower open-circuit voltage
$V_{\mathrm{oc,in}}$ ($\approx \SI{0.73}{\volt}$ vs. \SI{0.77}{\volt}),
which appears as a curve that drops off earlier on the normalised voltage axis.
The plotted MPP points mark the operating points of the MPPT controller.}
    \label{fig_PVKennlinie}
\end{figure*}

\textit{Electrical model (I-V characteristic curve):}
The electrical behavior of a solar cell is described by a
\textbf{single-diode model}:
$$I = I_{\mathrm{ph}} - I_0 \left[ \exp\left( \frac{q(V + I R_\mathrm{s})}{n k
T} \right) - 1 \right] - \frac{V + I R_\mathrm{s}}{R_{\mathrm{sh}}}$$
The characteristic quantities are the photocurrent $I_{\mathrm{ph}}$
(proportional to the incident irradiance), series resistance
$R_\mathrm{s}$
(contact resistance, conductivity), and shunt resistance
$R_{\mathrm{sh}}$ (leakage currents at defects and edges).
Figure~\ref{fig_PVKennlinie} shows the resulting
I-V and P-V characteristics for the outdoor and indoor conditions in direct
comparison.
The key physical difference in indoor operation lies in the
\textbf{dominance of the shunt resistance} $R_{\mathrm{sh}}$: because the
photocurrent
$I_{\mathrm{ph}}$ becomes
very small under low-light conditions, even minimal leakage currents through
$R_{\mathrm{sh}}$ lead to a disproportionate drop in the open-circuit voltage
$V_{\mathrm{oc}}$
and \textbf{fill factor} $FF$. This effect is particularly pronounced in
standard silicon cells with a moderate shunt resistance (
$R_{\mathrm{sh}} \approx$ \SIrange{1}{10}{\kilo\ohm}).
High-quality indoor-optimized cells made of amorphous silicon or organic
semiconductors exhibit significantly higher
$R_{\mathrm{sh}}$ values
($> \SI{5}{\kilo\Omega}$) due to the optimized layer architecture, which
considerably reduces the FF drop under low light. Figure~\ref{fig_PVKennlinie}
models this
more favorable case; the fill factor difference
between outdoor and indoor ($FF_{\mathrm{out}} \approx 0.75$,
$FF_{\mathrm{in}} \approx 0.71$) is correspondingly small. The fill factor
describes the ratio of the
actual power extracted at the Maximum Power Point (MPP) to the
theoretical maximum power derived from $V_{\mathrm{oc}}$ and $I_{\mathrm{sc}}$:
$$FF = \frac{P_{\mathrm{MPP}}}{V_{\mathrm{oc}} I_{\mathrm{sc}}} =
\frac{V_{\mathrm{MPP}} I_{\mathrm{MPP}}}{V_{\mathrm{oc}} I_{\mathrm{sc}}}$$
The values of $FF \approx 0.75\text{–}0.82$ are typical for good outdoor
cells, and
the fill factor drops to $FF \approx 0.50\text{–}0.65$ under indoor conditions
due to
$R_{\mathrm{sh}}$ dominance
to $FF \approx 0.50\text{–}0.65$. This explains why silicon cells optimized for
sunlight
perform significantly worse indoors, despite formally sufficient
photocurrent generation, than thin-film technologies developed for low-light
conditions.

\textit{Theoretical efficiency limits (Shockley–Queisser limit):}
The maximum efficiency of a single-junction solar cell is determined by the
\textbf{Shockley–Queisser (SQ) limit}. It considers the
fundamental losses due to the
non-absorption of photons below the bandgap $E_g$ as well as the
thermalization of high-energy photons:
\begin{itemize}
\item \textbf{Outdoor (AM 1.5G):} The classical SQ limit is
$\eta_{\mathrm{max}} \approx \SI{33.7}{\percent}$ for an optimal bandgap
of $E_g \approx \SI{1.34}{\electronvolt}$.
\item \textbf{Indoor (LED spectrum):} Because artificial light sources emit a
narrower
spectrum that can be more precisely tuned to a single bandgap, the theoretical
limit here is significantly higher. With
optimal bandgap matching to a white LED spectrum ($E_g \approx
\SI{1.9}{\electronvolt}$),
efficiencies of up to \SI{50}{\percent} are theoretically
achievable~\cite{Grandhi2025}.
\end{itemize}
For a standard LED lighting of \SI{1000}{\lux}, this results in an optical
power density of approximately \SI{300}{\micro\watt\per\centi\metre\squared}. 
Considering the
SQ limit for
indoor spectra ($\eta_{\mathrm{th}} \approx \SI{50}{\percent}$), the
absolute \textbf{physical upper limit for thr IPV} is approximately 
\SI{150}{\micro\watt\per\centi\metre\squared}. This value serves
in Chapter~\ref{VI} as a benchmark for classifying measured
values.

\subsubsection{Thermoelectrics: Thermophysical modelling and
performance limits}
\label{II.D.2}

Thermoelectric generators (TEGs) convert temperature gradients directly into
electrical energy. The operating principle is based on the
\textbf{Seebeck effect}:
the temperature difference $\Delta T$ between two contact points of a
semiconductor material induces an open-circuit voltage according to
$$V = S \cdot \mathrm{\Delta} T$$
where $S$ is the specific Seebeck coefficient of the material. In
contrast to photovoltaics, thermoelectricity is a purely thermodynamic
process,
and its efficiency is largely determined by heat transport within the solid.

The extractable electrical power of the TEG is based on the
Seebeck effect. Taking into account internal resistances and
heat transport, the power density $w$ scales in the region of small
temperature differences approximately quadratically with the effective
temperature difference across the converter material: $w \propto (\Delta
T_{\mathrm{eff}})^2$.

The absolute upper limit is dictated by the \textbf{Carnot efficiency}, 
$\eta_\mathrm{C} = (T_\mathrm{h} - T_\mathrm{c})/T_\mathrm{h}$. For
small temperature differences, such as those typical of
IoT and wearable applications ($\Delta T \approx \SI{5}{\kelvin}$,
$T_h \approx \SI{310}{\kelvin}$), the Carnot limit is
$\eta_\mathrm{C} \approx \SI{1.6}{\percent}$.
Owing to the finite $zT$ values, real systems achieve only a
fraction of this.

\begin{figure}[h]
    \centering
    \includegraphics[width=0.5\textwidth]{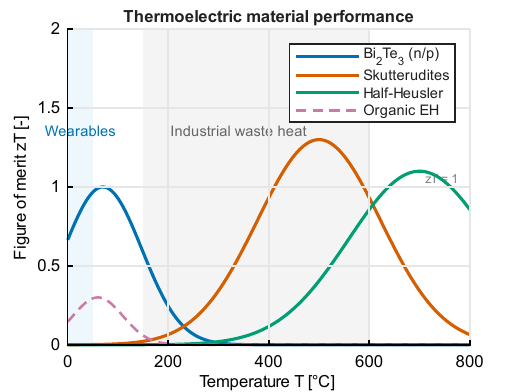}
\caption{Dimensionless figure of merit $zT$ for selected thermoelectric
material classes as a function of temperature (schematic representation based
on
established literature values).
The coloured background areas indicate relevant temperature ranges.}
    \label{fig_Gütezahl}
\end{figure}

\textit{Material classes and temperature ranges:}
Figure~\ref{fig_Gütezahl} shows the thermal coefficient $zT$ of the
most important
classes of thermoelectric materials as a function of the temperature.
\ce{Bi2Te3}-based materials are optimized for
the low-temperature range of up to approximately \,\SI{200}{\celsius} and are
therefore
the
standard choice for IoT and wearable applications. For higher temperatures,
such as
those
encountered in industrial waste heat, material classes such as PbTe,
Skutterudites or Half-Heusler alloys are used, which reach their $zT$ maximum
at
\SIrange{400}{700}{\celsius}. Organic and polymer-based
TEG materials, while exhibiting significantly lower $zT$ values, offer
the advantage of mechanical
flexibility, which makes them attractive
for wearable applications~\cite{Dutt2025}, \cite{Luo2026}.

The colored background areas in Figure~\ref{fig_Gütezahl} illustrate
that wearable applications operate at body temperatures ($T_h \approx
\SI{310}{\kelvin}$) operate
on the steeply falling left-hand branch of the \ce{Bi2Te3} curve, well
below the material optimum at approximately \SI{75}{\celsius}. Real-world IoT
systems
with $\Delta T \leq \SI{5}{\kelvin}$ thus typically utilise less than
\SI{10}{\percent} of the material-specific zT maximum.

The power density of a TEG scales approximately quadratically with the
effective temperature difference acting on the converter material.
$$w \propto \frac{S^2}{4 R \cdot A} \cdot (\Delta T_{\mathrm{eff}})^2$$
The crucial practical consideration is the difference between the nominal
temperature difference of the environment and the $\Delta T_{\mathrm{eff}}$
acting on the semiconductor material: thermal contact resistances at
the
interfaces, as well as heat transfer resistances to the environment,
significantly reduce the
effective usable
temperature gradient. This relationship forms the physical
basis for the discrepancy analysis described in Chapter~\ref{VI}.

\textit{Theoretical power density benchmark:}
A technology-specific benchmark for
discrepancy analysis can be derived from the quadratic scaling relationship
and Carnot efficiency.
For a \ce{Bi2Te3} TEG with typical material parameters ($S \approx
\SI{200}{\micro\volt\per\kelvin}$, $zT \approx 1$) and a temperature gradient
of $\Delta T
= \SI{20}{\kelvin}$, the following results from the simplifying assumption
of optimal impedance matching and negligible thermal
contact resistance: a theoretical power density of
$$w_{\mathrm{th}} = \frac{S^2}{4\,\rho\,L} \cdot (\Delta T)^2 \approx
\SI{25}{\milli\watt\per\centi\metre\squared}$$
for a typical $\mu$TEG leg length of $L \approx \SI{1.5}{\milli\metre}$, $S
\approx \SI{200}{\micro\volt\per\kelvin}$ and a specific electrical
resistance
of $\rho \approx \SI{10}{\micro\ohm\cdot\metre}$. This value represents 
the \textbf{physical upper limit for an optimized $\mu$TEG} under the
conditions mentioned and serves in Chapter~\ref{VI} as the
Level~1
benchmark for the three-stage power density comparison. Real systems fall
significantly short of
this value owing to finite $zT$ values (typically $zT < 1$ at
room temperature),
thermal contact resistance, and electrical contact resistance.

\subsubsection{Piezoelectricity: Mechanical resonance and electromechanical
coupling}
\label{II.D.3}

Piezoelectric energy generation is based on the \textbf{direct
piezoelectric effect}: when a piezoelectric material is mechanically
deformed that is
stretched, compressed or bent the alignment of the
electric dipoles in the crystal lattice shifts, thereby generating a measurable
electrical
voltage.
This effect is suitable for utilizing mechanical energy sources such as
periodic vibrations, pressure pulses, or movements, as occurs in machines,
vehicles, or the human body.

Piezoelectric materials can be divided into two basic classes
that differ fundamentally in terms of their electromechanical properties.
\begin{itemize}
\item \textit{Ceramic materials} such as lead zirconate titanate (PZT) offer
high piezoelectric coefficients and thus high coupling efficiency
but are brittle and have low mechanical tolerance to large deformations.
\item \textit{Polymeric materials} such as polyvinylidene fluoride (PVDF) are
flexible, lightweight, and mechanically robust but exhibit lower
piezoelectric
    coefficients and higher internal damping.
\end{itemize}
The choice of material directly influences the damping ratio $\zeta$ of the
harvester, which determines for the achievable
power density and bandwidth.

The performance of the piezoelectric harvesters follows the model of a
damped single-mass oscillator (Williams–Yates model). The extractable
power is
extremely narrow and reaches its maximum only when the external
excitation frequency exactly matches the resonance frequency $\omega_0$ of the
harvester.
In practice, deviations of just a few \SI{}{\hertz} lead to a
power drop of over \SI{90}{\percent}.

\begin{figure}[t]
    \centering
    \includegraphics[width=0.5\textwidth]{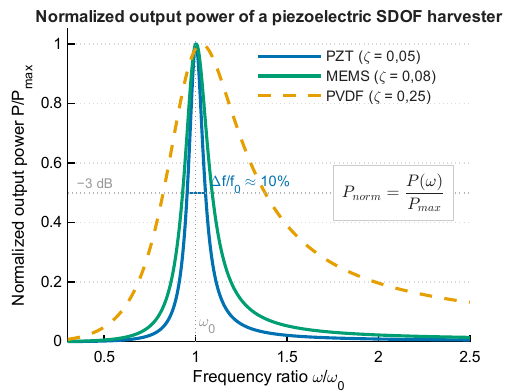}
\caption{Normalised output power of a piezoelectric SDOF harvester as
a function of the frequency ratio $\omega/\omega_0$ for three
damping ratios. The embedded information box shows the Williams–Yates
relationship.}
    \label{fig_PiezoResonanz}
\end{figure}

\textit{Narrow bandwidth as a fundamental limitation:}
Figure~\ref{fig_PiezoResonanz} shows the normalized output power as
a function of the frequency ratio $\omega/\omega_0$ for three different
damping ratios.
The half-width of the resonator was approximately $\Delta\omega
\approx 2\zeta\omega_0$. For a low-damped PZT system with $\zeta =
0.05$, this implies a bandwidth of merely \SI{10}{\percent} around the
resonance frequency, outside which the power drops to less than
\SI{1}{\percent} of the maximum value.
However, real-world environmental vibrations are often broadband, stochastic,
or
vary in their dominant frequency over time, which severely limits the
effectiveness
of narrowband harvesters without active-frequency tuning.
This fundamental conflict between the power density and bandwidth forms
the physical basis for the differences between the laboratory and field
measurements
discussed in Chapters \ref{IV} and \ref{VI}.

\textit{Theoretical power density limit (Williams-Yates):}
From the Williams–Yates model, the
theoretical maximum value of the extractable power density can be derived for
the resonance case ($\omega =
\omega_0$) with optimal damping ($\zeta_{\mathrm{opt}} = \zeta_\mathrm{p}$):
$$w_{\mathrm{th}} = \frac{\rho_\mathrm{m} \cdot A^2}{8 \cdot \omega_0 \cdot
\zeta_\mathrm{t}}$$
where $\rho_\mathrm{m}$ is the mass density of the vibrating body, $A$ is the
excitation amplitude, and $\zeta_\mathrm{t} = \zeta_\mathrm{m} +
\zeta_\mathrm{e}$
denotes the total damping ratio comprising the mechanical ($\zeta_\mathrm{m}$)
and electrical ($\zeta_\mathrm{e}$) damping. For typical
industrial vibration conditions ($A = \SI{1}{g}$, $f_0 = \SI{100}{\hertz}$,
PZT density $\rho_\mathrm{m} \approx \SI{7600}{\kilogram\per\metre\cubed}$,
mechanical damping $\zeta_\mathrm{m} = 0.05$), with optimal
matching $\zeta_\mathrm{e} = \zeta_\mathrm{m}$
and thus $\zeta_\mathrm{t} = 0.10$ a \textbf{theoretical volumetric
power density} is
$$w_{\mathrm{th}} \approx \SI{1.5}{\milli\watt\per\centi\metre\cubed}$$
This value applies exclusively under idealized resonance conditions with
single-frequency sinusoidal excitation and represents the physical upper limit
(Level~1) for the three-stage comparison in Chapter~\ref{VI}. It is
\textit{volumetrically normalized} and therefore not directly comparable with
the area-based
power densities
(\si{\micro\watt\per\centi\metre\squared}) of the other EH technologies; the
methodological classification is carried out in accordance with the
normalization conventions. It is not applicable to broadband or stochastic
environmental vibrations, as discussed in Section~\ref{VI.B.3}.

\subsubsection{Triboelectric nanogenerators (TENGs): Contact induction and
physical limits}
\label{II.D.4}

Triboelectric nanogenerators (TENGs) utilize a combination of two
physical effects: \textbf{contact electrification (triboelectric
effect)}
and \textbf{electrostatic induction}. When two materials with
different electron affinities are repeatedly brought into contact and
separated from one another,
charge separation occurs at the surface. The resulting
surface charges generate an electric field that, with a suitable
electrode arrangement, enables current to flow in the external circuit.

Compared with piezoelectricity, TENGs are characterized by two distinctive
properties: they can utilize very slow and irregular movements
in the sub-\SI{}{\hertz} to \SI{}{\hertz} range, and they typically generate
very high
voltages while producing low currents.

\textit{Triboelectric series:}
The triboelectric effect depends heavily on the properties of the materials.
Materials can be arranged along a triboelectric series, which
describes
the extent to which a material releases or absorbs electrons upon contact.
Through
carefully selected material combinations, such as strongly negative
polytetrafluoroethylene (PTFE) or polydimethylsiloxane (PDMS), in combination
with
highly positive nylon or metals, charge separation
per contact cycle can be maximized. Modern TENG systems also utilize
nanostructured surfaces to increase the effective contact area and, thus, the
charge density
per unit area~\cite{Li2026}.

\textit{Electric model:}
The physical behavior of a TENG is described by the time-dependent capacitance
$C(x)$; and the electric potential between the electrodes
is given by 
$$V = -\frac{Q}{C(x)} + V_{\mathrm{oc}}(x)$$
where the open-circuit voltage $V_{\mathrm{oc}}$ is given by the surface charge
density
$\sigma$ and the separation distance $x(t)$:
$$V_{\mathrm{oc}}(x) = \frac{\sigma \cdot x(t)}{\epsilon_0}$$
Thus, the usable power is primarily determined by $\sigma$ and contact
frequency.

\begin{figure*}[htbp]
    \centering
    \includegraphics[width=\textwidth]{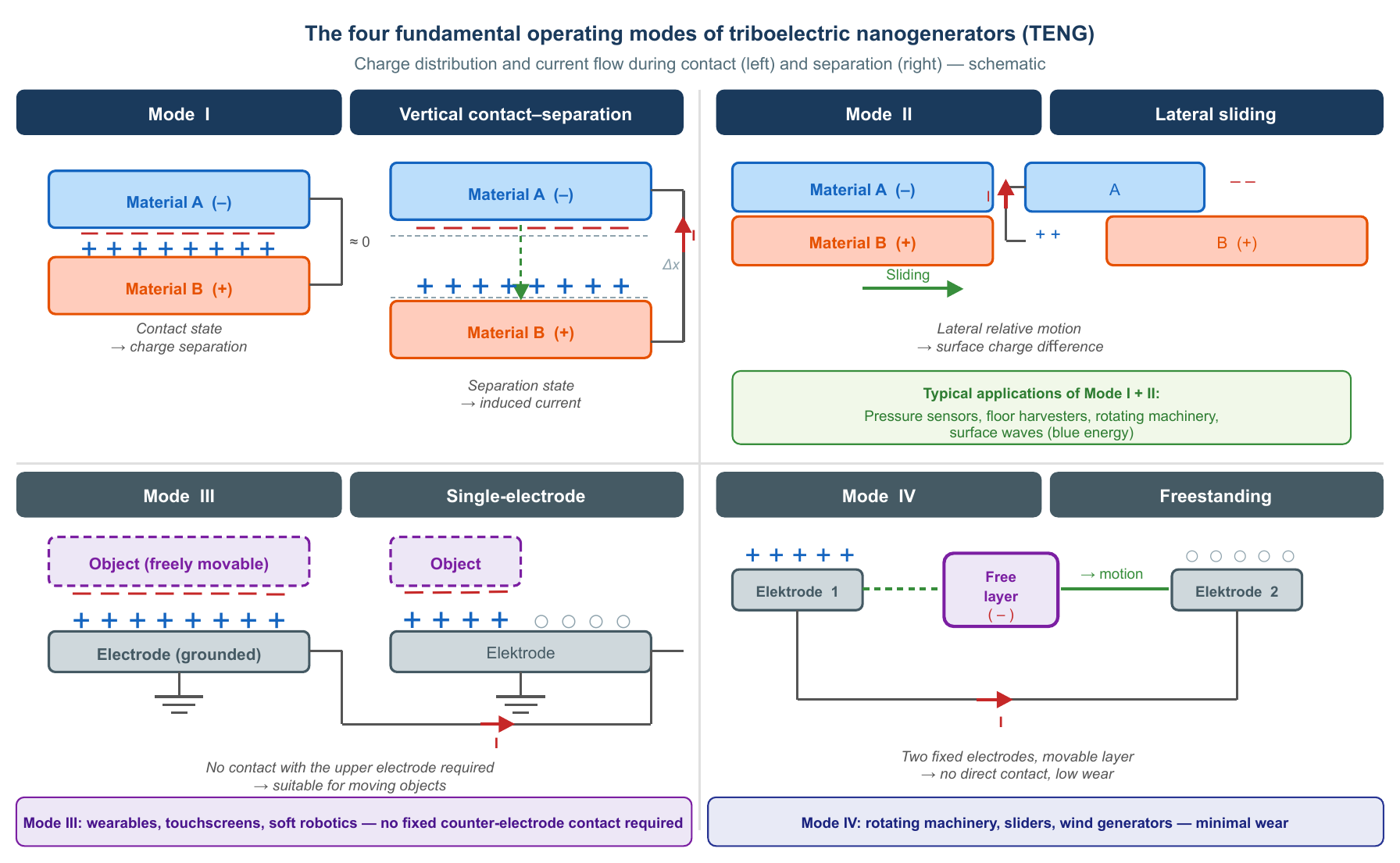}
\caption{The four basic operating modes of triboelectric nanogenerators
(I: Vertical Contact-Separation, II: Lateral Sliding, III: Single-Electrode,
IV: Freestanding). Shown for each mode are the contact and separation states,
along with
a schematic representation of the charge distribution and the direction of
current flow in the external circuit.
Mode IV (Freestanding) achieves the lowest
material fatigue and thus the highest long-term stability through minimal
material contact; however, the mechanically complex guidance of the free layer
increases manufacturing complexity.}
    \label{fig_TengModi}
\end{figure*}

\textit{Four operating modes:}
Figure \ref{fig_TengModi} shows the four basic operating modes: (I)
Vertical Contact-Separation: high power density, mechanical wear,
(II) Lateral Sliding:
suitable for rotating systems, (III) Single-Electrode: low wear for
free-standing objects, and (IV) Freestanding: minimal contact and high
long-term
stability.
The choice of the mode determines the form of motion in which harvesting can
occur.

\textit{Physical upper limit (Paschen limit):}
The power density of a TENG is not primarily limited by mechanical factors but
by the maximum achievable \textbf{surface charge density} $\sigma$.
As soon as the electric field at the material surfaces exceeds the breakdown
field strength
of air, micro discharges occur (Paschen’s law),
which neutralize the accumulated charge. The breakdown field strength of air
at atmospheric pressure is $E_{\mathrm{BD}} \approx
\SI{3.3e6}{\volt\per\metre}$ --
which applies to dry air and represents the physical upper limit,
below which no micro-discharges occur. The maximum physically
stable surface charge density is given by
$$\sigma_{\mathrm{max}} = \epsilon_0 \cdot E_{\mathrm{BD}}
\approx 8.85 \times 10^{-12}\,\si{\farad\per\metre} \cdot
\SI{3.3e6}{\volt\per\metre}$$
$$\approx \SI{29.2}{\micro\coulomb\per\metre\squared}$$
This value is analogous to the Shockley–Queisser limit in
photovoltaics and
the Carnot efficiency in thermoelectrics, which is the fundamental physical
upper limit of TENG performance. Chapter~\ref{VI} serves as
a benchmark for classifying laboratory values.

\textit{Power density benchmark derived from the Paschen limit:}
The maximum surface charge density $\sigma_{\mathrm{max}} \approx
\SI{26.6}{\micro\coulomb\per\metre\squared}$ can be converted into a
theoretical
peak power density.
For a TENG in the vertical contact separation mode with contact area
$A$, separation distance $x$ and contact frequency $f$, the following
applies under
idle conditions:
$$P_{\mathrm{th}} = \sigma_{\mathrm{max}}^2 \cdot \frac{f \cdot
x_{\mathrm{max}}}{\epsilon_0}$$
Realistic parameters ($f = \SI{5}{\hertz}$, $x_{\mathrm{max}} =
\SI{10}{\milli\metre}$, optimal load matching) yield a
\textbf{theoretical power density per unit area} of
$w_{\mathrm{th}} \approx \SI{50}{\micro\watt\per\centi\metre\squared}$.
This value marks the absolute physical upper limit (Level~1) of a
conventional friction TENG under specified operating conditions and
serves as a reference point for the discrepancy analysis in Chapter~\ref{VI}.
It is
fundamentally limited by Paschen’s law at atmospheric air pressure,
and while it can be increased through vacuum encapsulation or gas filling,
it cannot be generally utilized for practical IoT applications.

\subsubsection{RF Energy Harvesting:} 
\label{II.D.5} 

\begin{figure*}[htbp]
    \centering
    \includegraphics[width=\textwidth]{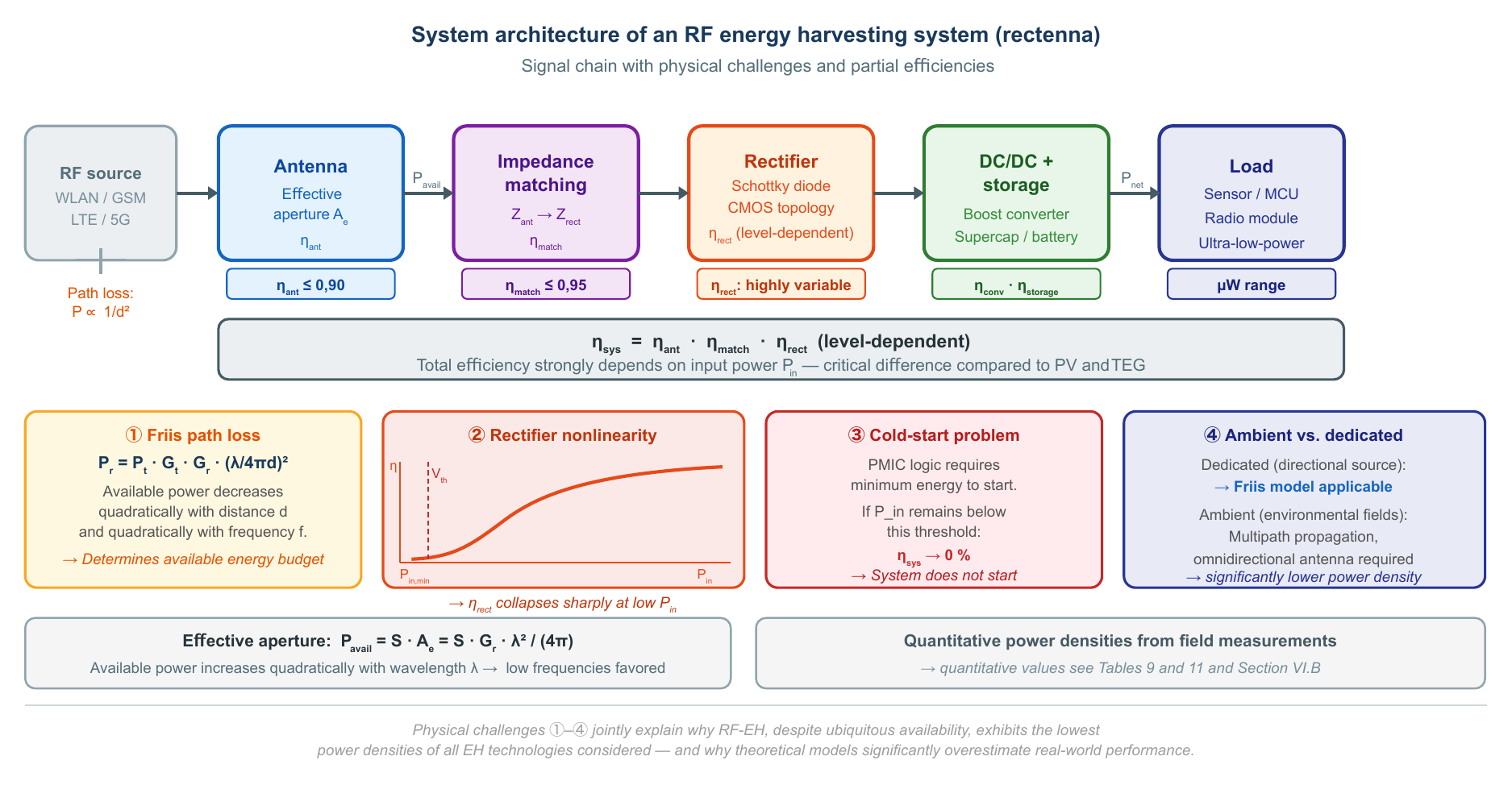}
\caption{Signal chain of an RF energy harvesting system (rectenna) with
partial efficiencies and the four key physical challenges:
(1) Friis path loss, (2) rectifier non-linearity (level-dependent
$\eta_{\mathrm{rect}}$), (3) cold-start problem, and (4) ambient vs.
dedicated source scenario.}
    \label{fig_RFRectenna}
\end{figure*}

Wave Propagation and
RF energy harvesting (RF-EH) refers to the generation of electrical energy from
electromagnetic fields emitted by radio sources, such as Wi-Fi routers,
mobile phone base stations, or RFID systems. A
receiving antenna converts electromagnetic waves into a high-frequency
alternating voltage, which is then converted into a
usable direct voltage via a rectifier circuit. The combination of the antenna
and
rectifier is known as a rectenna (rectifying antenna), and forms the
core of every RF-EH system. Figure~\ref{fig_RFRectenna} shows the
complete
signal chain with the physical challenges at each stage.
Physical challenges (1)–(4) jointly explain why RF-EH, despite ubiquitous
availability, exhibits the lowest power densities of all EH technologies
considered and why theoretical models significantly overestimate realworld
performance.

\textit{Energy balance (Friis transfer equation):}
The power $P_\mathrm{r}$ theoretically available at the receiving antenna from
a dedicated source is described by the \textbf{Friis transmission equation}:
$$P_\mathrm{r} = P_\mathrm{t} \cdot G_\mathrm{t} \cdot G_\mathrm{r} \cdot
\left( \frac{\lambda}{4 \pi d} \right)^2$$
where $P_\mathrm{t}$ is the transmit power, $G_\mathrm{t}$ and $G_\mathrm{r}$
are the
antenna gains of the transmitter and receiver, respectively, $\lambda = c/f$ is
the
wavelength, and
$d$ is the distance between the transmitter
and receiver. The equation shows that the receivable power
decreases quadratically with distance and with frequency. For an
Ambient RF EH,
which utilizes existing ambient signals, the available
power flux density $S$ at the harvester’s location is the relevant quantity.
The
receivable
power is then given by the \textbf{effective aperture} $A_\mathrm{e}$
of the antenna.
$$P_{\mathrm{avail}} = S \cdot A_\mathrm{e} = S \cdot \frac{G_\mathrm{r} \cdot
\lambda^2}{4 \pi}$$
The effective aperture scales quadratically with the wavelength; therefore,
lower frequencies allow for a larger
effective
aperture and thus a higher received power for the same physical antenna size.
This relationship explains the
interest in multiband systems that simultaneously utilize several frequency
bands.

\textit{System and partial efficiencies:}
The overall efficiency of an RF EH system is given by the chain of
partial efficiencies.
$$\eta_{\mathrm{sys}} = \eta_{\mathrm{ant}} \cdot \eta_{\mathrm{match}} \cdot
\eta_{\mathrm{rect}}$$
\begin{itemize}
\item $\eta_{\mathrm{ant}}$: Radiation efficiency of the antenna (ohmic
losses, mismatch losses)
\item $\eta_{\mathrm{match}}$: Efficiency of the impedance matching network
between the antenna and rectifier
\item $\eta_{\mathrm{rect}}$: RF-to-DC conversion efficiency of the rectifier
\end{itemize}
The crucial physical difference from other EH technologies
lies in the highly level-dependent behavior of $\eta_{\mathrm{rect}}$: At very
low
input powers, as is typical for ambient field strengths, the
voltage must first exceed the threshold voltage $V_{\mathrm{th}}$ of the
rectifier diodes. Below this threshold, no rectification occurred and
$\eta_{\mathrm{rect}} \to 0$. As the input power increases,
$\eta_{\mathrm{rect}}$ increases
non-linearly before dropping off again at very high power levels owing to
parasitic effects. This nonlinear behavior makes RF EH systems particularly
sensitive to fluctuations in the ambient field strength.

\textit{Cold-start problem:}
The cold-start problem introduced in Section~\ref{II.C} is particularly
critical in RF-EH, as the available power levels in real-world environments
vary significantly depending on location
and time, and are often close to the start threshold.

\textit{Ambient RF vs. Dedicated Source:}
For system design, the distinction between a dedicated source
(known transmitter, Friis model directly applicable) and ambient RF-EH
(ambient signals with no control over the source, direction, or level) is
fundamental.
The latter scenario is relevant to the IoT, but is also the most physically
challenging
one.
The four physical challenges (path loss,
rectifier non-linearity, cold start, and ambient losses) collectively explain
why
RF-EH, despite the near-ubiquitous availability of electromagnetic
fields in urban environments, exhibits the lowest usable power densities
of all the EH technologies considered. The quantitative classification
is provided in Chapter~\ref{IV}.

\textit{Theoretical maximum for Ambient RF EH:}
For ambient RF scenario relevant to IoT, the theoretical maximum power
density can be derived from the
Friis equation.
In a well-served urban environment with multiple simultaneous sources (GSM,
LTE, Wi-Fi), the typical power flux density
$S$ lies in the range of
\SIrange{0.01}{1.0}{\micro\watt\per\centi\metre\squared}~\cite{Dembowski2011},
where S =
\SI{1.0}{\micro\watt\per\centi\metre\squared}
represents the upper limit of a heavily covered urban environment (e.g. in the
immediate
vicinity of a GSM base station) and is not
representative of typical IoT deployments.
Under the idealised assumption of an isotropic receiver with 
unit gain ($G_\mathrm{r} = 1$) at \SI{1}{\giga\hertz},
an effective aperture of $A_\mathrm{e} = \lambda^2/(4\pi) \approx
\SI{7.2}{\centi\metre\squared}$ a
maximum receivable power of:
$$P_{\mathrm{th}} = S \cdot A_\mathrm{e} \approx
\SIrange{0.07}{0.7}{\micro\watt}$$
In relation to the effective antenna aperture, this corresponds to a 
\textbf{maximum theoretical power density} of:
$$w_{\mathrm{th}} \approx
\SIrange{0.01}{1.0}{\micro\watt\per\centi\metre\squared}$$
This value represents the physical upper limit (Level~1) for Ambient-RF-EH
under realistic urban conditions, not under idealized laboratory irradiation
from a dedicated source, which
would allow values of up to \SI{50}{\micro\watt\per\centi\metre\squared},
but is not relevant for IoT applications. The extreme proximity of
the theoretical maximum and the real system value
(\SIrange{0.1}{1.0}{\micro\watt\per\centi\metre\squared} in Chapter~\ref{IV})
structurally explains why RF-EH leaves no scope for significant
efficiency gains through material optimization, and the limiting factor
is the available power flux density
of the environment, not the converter efficiency.

\subsubsection{Hybrid energy harvesting technologies: Physical
complementarity}
\label{II.D.6}

EH technologies described in Sections~\ref{II.D.1} to~\ref{II.D.5}
each have characteristic strengths and weaknesses
that stem directly from its physical conversion principles. No
single technology covers all relevant environmental conditions
simultaneously: photovoltaics fail in the dark, thermoelectric
generators do not supply energy without a temperature gradient,
piezoelectric harvesters drop off drastically outside their resonance frequency
and RF-EH relies on sufficient electromagnetic field strengths.
\textbf{Hybrid EH systems} combine two or more conversion principles
to
exploit these complementary properties and achieve a robust,
temporally stable energy supply.

The physical basis for meaningful hybridization is the
\textbf{physical complementarity} of the combined sources, which
can be divided into two categories:
\textit{temporal complementarity} exists when two sources are available
alternately
or within complementary time windows. A paradigmatic
example is the combination of PV and RF-EH: photovoltaics provide high power
densities during the day
and in sufficient light, whereas RF fields
are continuously available regardless of the time of day and lighting
conditions.
The situation is similar to PV and TEG if the heat source (e.g.
process waste heat) is continuously available
in low-light environments or at night.

\begin{figure*}[htbp]
    \centering
    \includegraphics[width=\textwidth]{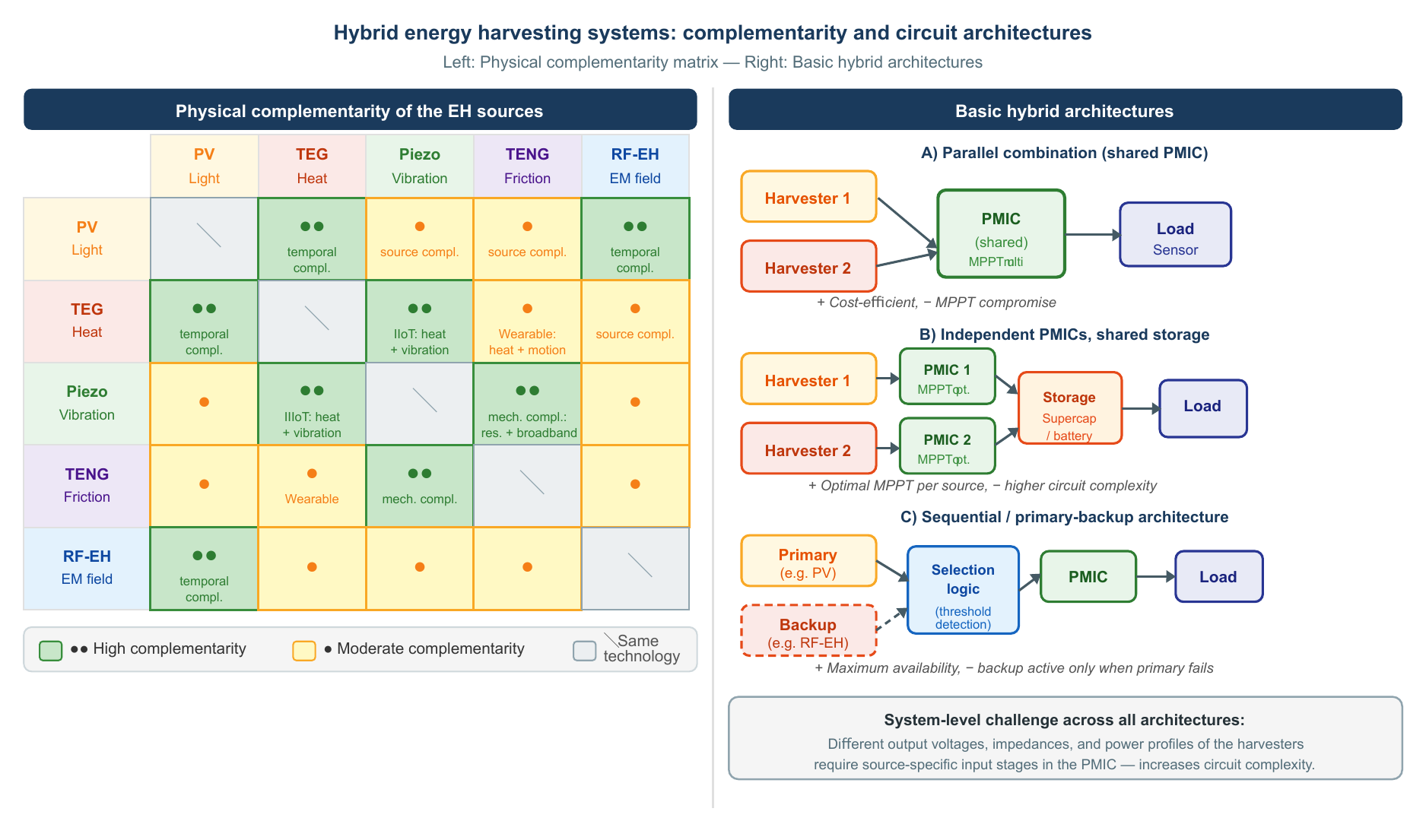}
\caption{Left: Complementarity matrix of the five EH technologies under
consideration.
Right: The three basic hybrid architectures, with their respective
advantages and disadvantages.}
    \label{fig_HybridEH}
\end{figure*}

\textit{Source complementarity} occurs when several
forms of physical energy are simultaneously present at a given location and can
be
harvested independently by
different transducers. In
industrial environments, machine vibrations and waste heat often occur
simultaneously; a combination of a piezo harvester and a TEG can utilize both
sources in parallel without interfering with one another.
Similarly, piezoelectric and triboelectric technologies complement each other
mechanically: the
piezo harvester delivers a high power density in resonance at defined
frequencies, while the TEG covers the broadband, low-frequency and
irregular motion components outside the resonance
range~\cite{Wang2023}, \cite{Zhao2026}.
Figure~\ref{fig_HybridEH} (left) shows the physical
complementarity of the five EH technologies considered in an
overview matrix.
The circuit-level implications of this complementarity, specifically the
three fundamental hybrid architectures made possible by dual-source PMICs,
whose circuit implementation is described in Section~\ref{VI.D.1}, and their
suitability for specific
application scenarios are evaluated in Section~\ref{VI.D} on the basis of
the
data
compiled in Chapters~\ref{IV} and~\ref{V}.

\subsection{Power density and comparative metrics}
\label{II.E}

\subsubsection{Power density as a key parameter}
\label{II.E.1}

Power density is the key parameter for evaluating and comparing
energy harvesting technologies~\cite{Dembowski2011}. It describes
the achievable electrical output power in relation to a physical
reference quantity, typically the active area or volume of the
converter, and thus enables an assessment of technological efficiency that is
independent of the absolute size of the system
evaluation of the technology’s efficiency.

The power density directly determines whether a system can operate
autonomously,
the size of the harvester required, and the size of the
energy buffer
must be dimensioned to meet the peak load requirements.

\subsubsection{Standardisation conventions and
the comparability problem}
\label{II.E.2}

A fundamental methodological problem in cross-technology comparisons
of EH systems is the lack of a standardized basis for comparison.
In the literature, each technology has its own reference parameters
based on its physical operating principles. The results are presented in
Table~\ref{tab_Normierungen}.

\begin{table*}[htbp]
\renewcommand{\arraystretch}{1.2}
\newcolumntype{L}[1]{>{\RaggedRight\arraybackslash}p{#1}}
    \centering
    \caption{Standardisation conventions for power densities in EH
technologies}
    \label{tab_Normierungen}
    \begin{tabular}{L{2.9cm}L{2.9cm}L{3.9cm}L{5.9cm}}
        \noalign{\smallskip}\hline\noalign{\smallskip}
\textbf{Technology} & \textbf{Standard unit} & \textbf{Reference parameter} &
\textbf{Reason} \\ 
\noalign{\smallskip}\hline\noalign{\smallskip}

Photovoltaics & \si{\micro\watt\per\centi\metre\squared},
\si{\milli\watt\per\centi\metre\squared} & Active cell area & Light strikes
surface; direct comparability with irradiance \\ 
\noalign{\smallskip}\hline\noalign{\smallskip}

Thermoelectricity & \si{\micro\watt\per\centi\metre\squared},
\si{\milli\watt\per\centi\metre\squared} & Contact area between heat source and
TEG &
Heat flux is area-dependent; thermal resistance scales with A \\ 
\noalign{\smallskip}\hline\noalign{\smallskip}

Piezoelectric & \si{\micro\watt\per\centi\metre\cubed},
\si{\milli\watt\per\centi\metre\cubed} & Volume of the piezoelectric material &
Energy density is volumetric; mass of the vibrator determines resonance
behaviour
\\ 
\noalign{\smallskip}\hline\noalign{\smallskip}

Triboelectric & \si{\micro\watt\per\centi\metre\squared} 
& Contact or electrode area & Charge density $\sigma$
is area-dependent (Paschen
limit)
\\
\noalign{\smallskip}\hline\noalign{\smallskip}

RF-EH & \si{\micro\watt\per\centi\metre\squared}, \si{dBm} & Effective aperture
of the antenna & Received power scales with $A_\mathrm{e}$; frequently
expressed as
input power level in \si{dBm} \\ 
\noalign{\smallskip}\hline\noalign{\smallskip}
    \end{tabular}
\end{table*}

A superficial comparison of these values led to incorrect
conclusions. A piezoelectric harvester with
\SI{500}{\micro\watt\per\centi\metre\cubed}
and a PV module with \SI{50}{\micro\watt\per\centi\metre\squared} are not
directly comparable; the first value is volumetric, the second is
area-based, and both were
measured under completely different environmental conditions. Normalization
to a uniform basis, where physically meaningful, as well as the explicit
specification
of the measurement conditions, are therefore indispensable prerequisites for
robust technology comparison. The methodology of the literature review
described in Chapter~\ref{III}
considers this fact through the defined extraction and normalization
rules.

\subsubsection{Efficiency and impedance matching}
\label{II.E.3}

In addition to power density, two additional parameters are relevant for system
design. The \textbf{efficiency} $\eta$ describes the ratio between
the physically available ambient power and usable
electrical output power of the converter. It is material-dependent and
is limited at the upper end by the physical limits derived in
Section~\ref{II.D}: the Shockley–Queisser limit (PV), 
Carnot efficiency (TEG), Williams-Yates model (Piezo), Paschen limit
(TENG), and Friis-limited ambient power density
(RF-EH). Table~\ref{tab_TheoretischeGrenzen} summarizes these limits
quantitatively.
However, the efficiency alone is not sufficiently meaningful. High
efficiency with a very low absolute power density does not result in a
practical system~\cite{Dembowski2011}.

\textbf{Impedance matching} is a prerequisite for the maximum
power transfer from the harvester to the downstream circuit. At the
so-called
\textbf{Maximum Power Point (MPP)}, the load impedance matches the
internal resistance of the harvester. Deviations from this, owing to
impedance mismatch
or inadequate MPPT, lead to measurable power losses, which are directly
incorporated into the
overall efficiency $\eta_{tot}$ from Section~\ref{II.C}.

\begin{table*}[htbp]
\renewcommand{\arraystretch}{1.2}
\newcolumntype{L}[1]{>{\RaggedRight\arraybackslash}p{#1}}
    \centering
    \caption{Theoretical power density limits for the  EH technologies under
consideration (Level 1) with associated physical limiting mechanisms and
reference conditions}
    \label{tab_TheoretischeGrenzen}
    \begin{tabular}{L{2cm}L{3cm}L{3.7cm}L{3cm}L{3.5cm}}
        \hline
        \textbf{Technology} & 
        \textbf{Physical limit} & 
        \textbf{Limiting mechanism} & 
        \textbf{Reference condition} & 
        \textbf{Theoretical maximum} \\ 
        \noalign{\smallskip}\hline\noalign{\smallskip}

        PV (Indoor) & 
        Shockley–Queis\-ser limit &
 
Spectral absorption, thermalisation; $E_g \approx \SI{1.9}{\electronvolt}$ &
        \SI{1000}{\lux} (WLED) & 
        $\approx\SI{150}{\micro\watt\per\centi\metre\squared}$ \\ 
        \noalign{\smallskip}\hline\noalign{\smallskip}
        
TEG & 
        Carnot + Seebeck efficiency & 
        Thermodynamic efficiency limit; $zT \leq 1$ at room temperature & 
        $\Delta T = \SI{20}{\kelvin}$, $T_\mathrm{h} = \SI{310}{\kelvin}$ &
         
$\approx\SI{25}{\milli\watt\per\centi\metre\squared}$* \\ 
\noalign{\smallskip}\hline\noalign{\smallskip}

        Piezoelectricity & 
        Williams–Yates model (resonance) & 
        Mechanical damping, narrow bandwidth; $\zeta_\mathrm{t} = 0{.}05$ &
         
$1 \si{\g}$, \SI{100}{\hertz}, PZT & 
        $\approx\SI{1.5}{\milli\watt\per\centi\metre\cubed}$† \\
\noalign{\smallskip}\hline\noalign{\smallskip}

        TENG & 
        Paschen limit &
 
Max. surface charge density; $\sigma_{\mathrm{max}} \approx
\SI{26.6}{\micro\coulomb\per\metre\squared}$ &
        \SI{5}{\hertz}, $x_{\mathrm{max}} = \SI{10}{\milli\metre}$ &
         
$\approx\SI{50}{\micro\watt\per\centi\metre\squared}$ \\
\noalign{\smallskip}\hline\noalign{\smallskip}

        RF-EH (Ambient) &
         
Friis equation + ambient density & 
        Power flux density of the environment; isotropic receiver & 
        Urban environment, \SI{1}{\giga\hertz} & 
        \SIrange{0.01}{0.1}{\micro\watt\per\centi\metre\squared}‡ \\ \hline

    \end{tabular}
    \\[5pt]
    \small{* Optimised impedance matching, negligible thermal 
contact resistances; real systems typically \SIrange{10}{30}{\percent} of this
value.}\\
    \small{†Volumetric normalisation; applies exclusively to single-frequency 
    resonance excitation (see Section~\ref{II.D.3}).}\\
    \small{‡Upper limit determined by available ambient power density, 
    not by transducer physics; a dedicated source allows up to 
$\SI{50}{\micro\watt\per\centi\metre\squared}$, but is not relevant for ambient
IoT~\cite{Dembowski2011}.}
\end{table*}

The table immediately highlights a structural finding that is central to the
subsequent discrepancy analysis: in the case of RF-EH (ambient),
the theoretical maximum and the actual system value are almost identical; 
the
limiting
factor is the ambient power density itself, not the
converter efficiency. With all other technologies, however, there is a
significant gap between the theoretical maximum and commercial
system value, which can be attributed to physical and system-related causes
(see Chapter~\ref{VI}).

\section{Methodology of the systematic literature review}
\label{III}

\subsection{Purpose of the literature review}
\label{III.A}

The literature review had two main methodological objectives. First, the
systematic identification and extraction of quantitative performance data from
the
current
scientific literature: power density
(\si{\watt\per\centi\metre\squared}, \si{\watt\per\centi\metre\cubed}),
efficiency, and the respective measurement conditions under which these
values
were obtained,
in particular, illuminance (\si{\lux}), temperature gradient ($\Delta T$),
vibration frequency (\si{\hertz}), and RF field strength (\si{\dBm}). Second,
the
identification of
representative, market-ready EH products to place the scientific
results
in Chapter~\ref{V} within a practical context.

The research thus creates an empirical database for the comparative
analysis in Chapter~\ref{IV} as well as for the discrepancy and suitability
analysis
in Chapter~\ref{VI}, in which research questions SQ1-SQ5 are answered.
Figure~\ref{fig_Literaturanalyse} shows the complete
selection process.

\subsection{Databases and search sources}
\label{III.B}

The literature review was conducted using four established scientific databases
that, when used in combination, ensure broad and complementary
coverage of the research field.
\begin{itemize}
\item \textbf{IEEE Xplore} (https://ieeexplore.ieee.org):\\Focus on
circuit design, MEMS, system integration, and applied electronics, 
particularly relevant for piezoelectricity, RF-EH, and PMIC designs.
\item \textbf{ScienceDirect}\,\,(https://www.sciencedirect.com): \\Broad
interdisciplinary coverage, particularly strong in materials science,
    energy technology, and sensor technology.
\item \textbf{SpringerLink}\,\,(https://link.springer.com):\\Supplementary
coverage
in physics, nanotechnology, and wearable systems,
including numerous nature journals, including \textit{Nature Communications}
and
\textit{Nature Electronics}.
\item \textbf{IOP Science} (https://iopscience.iop.org):\\Specializes in
physics and energy systems; home to the \textit{Journal of Physics:
Energy}, a key publication platform for thermoelectric and
photovoltaic energy harvesting research.
\end{itemize}
The combination of these four sources ensured that both
application-oriented engineering research and fundamental
material studies were covered.

\subsection{Search terms and search strategy}
\label{III.C}

For each EH technology, specific search terms in English
were defined to identify quantitative performance data.
Table~\ref{tab_Suchbegriffe} presents an overview of the results. The search
terms
were
entered individually and without Boolean operators into the search fields of
the respective
databases to make full use of the database-specific relevance sorting. The
search was conducted in full text or titles, abstracts, and keywords,
depending
on the capabilities of the respective database interface. The only
technical filter applied was the \textbf{publication period of 2020–2026},
to reflect the current
state of research. Older reference works were included where necessary,
provided they supplied fundamental parameters or benchmark values
that
are cited as standards in more recent literature.

\begin{table*}[h]
\renewcommand{\arraystretch}{1.2}
\newcolumntype{L}[1]{>{\RaggedRight\arraybackslash}p{#1}}
    \centering
\caption{Search terms for literature research on
energy harvesting technologies}
%\begin{center}
	\begin{tabular}{L{4.5cm}L{12.1cm}}
		\noalign{\smallskip}\hline\noalign{\smallskip}
		\textbf{Technology} & \textbf{Search terms} \\ 
		\noalign{\smallskip}\hline\noalign{\smallskip}
        General & 
``Energy harvesting review'', “ambient energy harvesting”, “power density
energy
harvesting” \\ 
\noalign{\smallskip}\hline\noalign{\smallskip}
        Photovoltaics & 
“indoor photovoltaics power density”, “PV energy harvesting” \\
\noalign{\smallskip}\hline\noalign{\smallskip}
Thermoelectric & 
        “thermoelectric generator power density”, “micro TEG” \\ 
        \noalign{\smallskip}\hline\noalign{\smallskip}
        Piezoelectric & 
“piezoelectric energy harvesting power density”, “vibration energy harvester
performance” \\ 
\noalign{\smallskip}\hline\noalign{\smallskip}
        Triboelectric & 
“triboelectric energy harvesting”, “triboelectric nanogenerator power density”
\\ \noalign{\smallskip}\hline\noalign{\smallskip}
        RF harvesting & 
“RF energy harvesting power density”, “rectenna efficiency in RF energy
harvesting” \\ 
\noalign{\smallskip}\hline\noalign{\smallskip}
	\end{tabular}
	\label{tab_Suchbegriffe}
%\end{center}
\end{table*}

\subsection{Inclusion and exclusion criteria}
\label{III.D}

To ensure the quality and comparability of the extracted data,
clear inclusion and exclusion criteria were defined prior to review.

\textit{Inclusion criteria: } A source was included if at least
one of the following criteria was met.
\begin{itemize}
\item Peer-reviewed articles from one of the listed databases
    \item Publication year 2020–2026
\item Contains quantitative performance data (power density, efficiency,
or output power with specification of the active area or volume)
\item Clear description of measurement conditions (at least one of the
following:
\si{\lux} value, $\Delta T$, vibration frequency, RF field strength, or
input power)
    \item Experimental validation of the reported values
    \item Focus on IoT, autonomous sensor technology, wearables or Industry 4.0
\end{itemize}

\textit{Exclusion criteria:} A source will not be included if:
\begin{itemize}
    \item No quantitative performance data is available
\item Measurement conditions are specified incompletely or are not
reproducible,
in particular, the absence of \si{\lux} value, $\Delta T$, frequency, or
input power level.
This point is derived directly from the standardization framework introduced in
Section~\ref{II.E}, and a power density value without specification of the
operating conditions is not usable for a
    cross-technology comparison.
\item Only simulation results without experimental validation
are available
\item The focus is on algorithms, MPPT or signal processing without
physical performance data
\item Patents, blogs, conference posters (as opposed to full
peer-reviewed conference papers), or marketing materials without peer review
are available.
\end{itemize}

\subsection{Data collection procedure}
\label{III.E}

\begin{figure*}[hbtp]
    \centering
    \includegraphics[width=\textwidth]{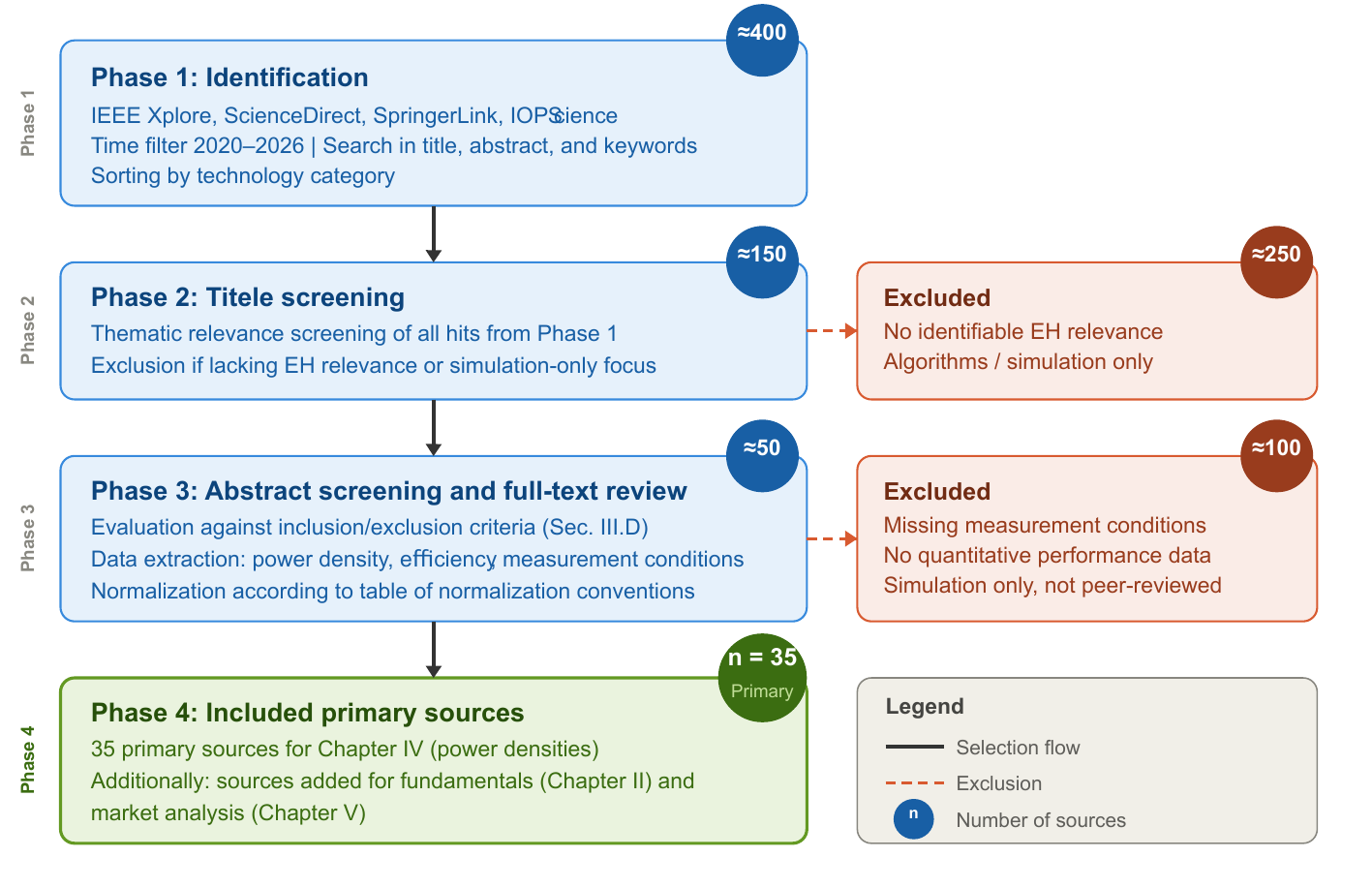}
\caption{Selection process for the systematic literature review in accordance
with
PRISMA guidelines. The focus on peer-reviewed sources (2020–2026) results in
a final dataset of $n = 35$ primary studies.}
    \label{fig_Literaturanalyse}
\end{figure*}

Data collection was performed in four consecutive steps corresponding to the
selection process shown in
Figure~\ref{fig_Literaturanalyse}.

\textit{Step 1 (Identification):} Search terms from
Table~\ref{tab_Suchbegriffe} were entered into all the four databases.
All hits were 
collected using a time filter (2020–2026) and sorted by the
technology category. Based on this preliminary sorting, a
structured list of sources
was created for screening.

\textit{Step 2 (title screening):} All the titles were reviewed for thematic
relevance. Sources with no discernible EH relevance or with a clear focus on
excluded topics (algorithms and pure simulation) were already discarded at
this stage.

\textit{Step 3 (abstract screening and full-text review):} For thematically
relevant hits, the abstracts were read and checked against the
inclusion criteria.
Sources containing references to quantitative performance data and complete
measurement conditions were obtained in the full text and evaluated in full.

\textit{Step 4 (Data extraction and normalization):} The power densities,
efficiency figures, and measurement conditions were systematically
extracted from the included
sources.
For sources that did not specify a direct power density, but provided output
power and
active area, the power density was calculated as follows:
$$p = \frac{P_{\mathrm{out}}}{A_{\mathrm{active}}} \
\left[\si{\micro\watt\per\centi\metre\squared}\right]$$
All values were converted to standardized formats. Deviating units
were converted in accordance with the standardization conventions from
Table~\ref{tab_Normierungen} in
Section~\ref{II.E} (e.g. \SI{}{\milli\watt\per\metre\squared} $\to$
\si{\micro\watt\per\centi\metre\squared}). Values that were determined under
idealized laboratory conditions
and were not comparable to real-world operating scenarios where
marked separately as laboratory peak values. Sources with measurement
conditions that could not
be fully reconstructed even
after reading the full text were discarded in accordance with the
exclusion criteria.

\subsection{Analytical assessment framework: Three-tier
performance density levels}
\label{III.F}

The analysis of the data researched below requires a nuanced
level of analysis. It is methodologically unacceptable to equate the
theoretical
physical limits,
published
laboratory values, and real-world system performance in a single comparison.
Therefore, a
key methodological contribution of this work lies in the
consistent
distinction between the three levels of power density, which is essential for
a
robust
comparison of technologies:

\textit{Level~1: Theoretical Maximum} refers to the physically possible
upper limit, which follows directly from the fundamental laws of
thermodynamics, quantum mechanics or electrodynamics. This limit is, 
in principle, insurmountable, but, in practice, is always
significantly below this level. The technology-specific limits and 
reference conditions under which they apply are summarized in
Table~\ref{tab_TheoretischeGrenzen}.

\textit{Level~2: Laboratory values} comprise the best experimentally achieved
power densities
reported in the literature. These values
are obtained under optimized laboratory conditions -- ideal illumination, exact
resonance frequency, maximum temperature gradient, and dedicated
transmitter and are not directly transferable to real-world applications.
These form the basis of Chapter~\ref{IV}.

\textit{Level~3: The realistic system value} describes the actual
usable net power density of commercially available systems under
real operating conditions after deducting all system-related losses from
impedance matching, voltage conversion, and storage
(see Section~\ref{II.C}). These values are documented in Chapter~\ref{V}, using
specific market products.

The gap between Level~1 and Level~3, the so-called \textbf{Reality Gap}, is
quantified in Chapter~\ref{VI} for each technology
and traced back to its physical and system-related causes.

\subsection{Data analysis and comparison}
\label{III.G}

The analysis of the extracted data is presented in Chapter~\ref{IV} in
three
stages:
First, the power densities within each technology category
are presented
and the range between the minimum and maximum values is documented.
Subsequently, the values are compared across technologies, taking into account
the respective
measurement conditions, with explicit reference to the uniform standardization
basis
from Section~\ref{II.E}. In Chapter~\ref{VI}, the data
obtained
are finally combined with the power densities of market-ready products from
Chapter~\ref{V} to systematically
quantify the discrepancy between research and
practice and to answer research questions SQ1 to SQ5.

\section{Energy harvesting technologies and their power densities}
\label{IV}

This chapter presents the results of the systematic
literature review. The aim is to quantify the performance of the various
energy harvesting technologies
on the basis of specific power densities documented in current research
and to create the necessary database
to answer research questions SQ1 to SQ5, in particular, the cross-technology
comparison and the discrepancy analysis, in Chapter~\ref{VI}.
The physical operating principles and theoretical performance limits are
derived
in Chapter~\ref{II}.
To ensure objective comparability, the values are, where
physically appropriate, normalized to the area
(\si{\micro\watt\per\centi\metre\squared}) or volume
(\si{\micro\watt\per\centi\metre\cubed} or
\si{\milli\watt\per\centi\metre\cubed}), in accordance with the conventions
defined in
Section~\ref{II.E} and Table~\ref{tab_Normierungen}.

\subsection{Photovoltaics (indoor and outdoor)}
\label{IV.A}

Photovoltaics are considered the most mature technology in the field of energy
harvesting. It is characterized by high scalability, established
manufacturing processes and the widest commercial availability of all
the energy harvesting principles under consideration. The performance of a PV
harvester
depends largely on the illuminance, measured in \si{\lux} for
indoor applications or in \si{\watt\per\metre\squared} for outdoor use,
as well as the specific
light spectrum (e.g. AM 1.5G sunlight, white light LED, or fluorescent lamp).
Both factors directly determine how close a real-world system is to
the theoretical limits of the
Shockley–Queisser limit derived in Section~\ref{II.D.1}.

\subsubsection{Research findings}
\label{IV.A.1}

While conventional outdoor photovoltaics based on crystalline silicon
(c-Si) achieve efficiencies close to the theoretical Shockley–Queisser limit of
approximately
\SI{33.7}{\percent}
and, with power densities in the range of
\SIrange{15}{20}{\milli\watt\per\centi\metre\squared} under
standard test conditions (AM 1.5G), represent by far the most powerful
energy-harvesting converters, current research in the EH context focuses
more strongly on
indoor photovoltaics. The reason lies in the
realities of application: the vast majority of autonomous IoT sensor nodes
are operated indoors, where sunlight is not available, and
artificial
light sources with typical illuminance levels of \SIrange{200}{1000}{\lux}
generate optical power densities of merely
\SIrange{60}{300}{\micro\watt\per\centi\metre\squared}, which is
approximately four
orders of magnitude lower than the AM 1.5G standard.

For indoor operation, established materials such as amorphous silicon
(a-Si) exhibit good spectral matching, but their efficiency is
increasingly surpassed by newer classes of materials. Perovskite solar cells
(PSC) and
organic solar cells (OSC) can be optimized for the narrower-band spectra
of artificial
light sources, thereby benefiting from the increased theoretical
SQ limit of up to \SI{50}{\percent} for indoor spectra (cf.
Section~\ref{II.D.1}).
As Kay et al.~\cite{Kay2025} systematically demonstrated,
spectral matching is the dominant design parameter for indoor PV modules,
and targeted tuning
of the bandgap to the emission spectrum of indoor lighting enables
efficiency gains that can not be achieved through material optimization
alone.

Yufenyuy et al.~\cite{Yufenyuy2026} provided system-level evidence of the
battery-free practicality of IPV, 
characterizing several types of PV modules under various
indoor lighting scenarios, optimizing the operating point using
the Grey Wolf Algorithm (GWO) to the respective maximum power point, and
thus demonstrated the interference-free operation of a
TH01-WH temperature sensor even at an illuminance of just
\SIrange{60}{300}{\micro\watt\per\centi\metre\squared} (incandescent lamp) with
a
system efficiency of
\SI{67.54}{\percent}~\cite{Yufenyuy2026}. This value indicates
that it is not solely the harvester power density, but also the
precision of the MPPT controller under weak and spectrally varying
light sources, which is the system factor determining performance
-- a finding directly supported by the duty cycle analysis in
Section~\ref{VI.C}.

Table~\ref{tab_LeistungsdichtenPV} summarizes the power densities
determined during the research for various
PV technologies under standardized measurement conditions.

\begin{table*}[htbp]
    \renewcommand{\arraystretch}{1.2}
\newcolumntype{L}[1]{>{\RaggedRight\arraybackslash}p{#1}}
    \centering
\caption{Results of research into power densities of PV
energy harvesting technologies}
    \label{tab_LeistungsdichtenPV}
    \begin{tabular}{L{2.5cm}L{2.7cm}L{2.5cm}L{3cm}L{2cm}L{2.2cm}}
        \noalign{\smallskip}\hline\noalign{\smallskip}
\textbf{Material / Type} & \textbf{Light source / Intensity} &
\textbf{Efficiency (PCE)} & \textbf{Power density ($P_{\mathrm{el}}$)} &
\textbf{Comment} & \textbf{Source / Year} \\ 
\noalign{\smallskip}\hline\noalign{\smallskip}

Perovskite (halide, single junction) & \SI{1000}{\lux} (WLED) &
\SIrange{35.0}{40.1}{\percent} &
$\sim\SI{120}{\micro\watt\per\centi\metre\squared}$* & Peak value
Laboratory prototype & \cite{Grandhi2025} 2025 \\ 
\noalign{\smallskip}\hline\noalign{\smallskip}

Perovskite (mini-module, $\sim \SI{1}{centi\metre\squared}$) & \SI{1000}{\lux}
(WLED) & \SIrange{18.7}{23.2}{\percent} &
\SI{97.5}{\micro\watt\per\centi\metre\squared} & Module scale, more practical &
\cite{Decitre2025} 2025 \\ 
\noalign{\smallskip}\hline\noalign{\smallskip}

Organic PV† (OSC, single-junction) & \SI{1000}{\lux} (WLED) &
\SI{30.6}{\percent} & \SI{118}{\micro\watt\per\centi\metre\squared} &
Peak value laboratory prototype & \cite{Wang2024a} 2024 \\ 
\noalign{\smallskip}\hline\noalign{\smallskip}

Organic PV† (standard) & \SI{500}{\lux} (FL) &
\SIrange{18.0}{22.0}{\percent} & \SI{25}{\micro\watt\per\centi\metre\squared} &
Represen\-tative laboratory standard & \cite{Decitre2025} 2025 \\
\noalign{\smallskip}\hline\noalign{\smallskip}

DSSC (dye-sensitised solar cells, tandem) & \SI{1000}{\lux} (WLED) &
\SIrange{14.2}{32.0}{\percent} &
\SIrange{60}{85}{\micro\watt\per\centi\metre\squared} & Wide range depending on
dye & \cite{Elawady2026} 2026 \\ 
\noalign{\smallskip}\hline\noalign{\smallskip}
TMD (MoS$_2$/WS$_2$ as HTL) & \SI{1000}{\lux} (WLED) & 
$\sim$\SIrange{12.0}{17.0}{\percent} &
\SIrange{25.0}{50.0}{\micro\watt\per\centi\metre\squared} &
Hole-conductor optimisation & \cite{Tountas2025} 2025 \\ 
\noalign{\smallskip}\hline\noalign{\smallskip}

Amorphous silicon (a-Si) & \SI{1000}{\lux} (WLED) &
\SIrange{8.0}{10.0}{\percent} & $\sim
\SI{25.0}{\micro\watt\per\centi\metre\squared}$ & Commercial standard &
\cite{2026b} 2026 \\ 
\noalign{\smallskip}\hline\noalign{\smallskip}

Amorphous silicon (a-Si) & \SI{200}{\lux} 
(Indoor, diffuse) & $\sim$
\SIrange{5.0}{7.0}{\percent} &
\SIrange{2}{5}{\micro\watt\per\centi\metre\squared} & Low-light scenario &
\cite{Freunek2013} 2013 \\ 
\noalign{\smallskip}\hline\noalign{\smallskip}

Monocrystalline Si & AM 1.5G (Sun) & \SIrange{20.0}{26.7}{\percent} &
\SIrange{15}{20}{\milli\watt\per\centi\metre\squared} & Outdoor reference value
&
\cite{Green2025} 2025 \\ 
\noalign{\smallskip}\hline\noalign{\smallskip}

    \end{tabular}
    \\[5pt]
\small{*Upper value: Perovskite laboratory prototype under ideal WLED
conditions
(\SI{1000}{\lux}). Commercial system values (a-Si, OPV):
\SIrange{22}{44}{\micro\watt\per\centi\metre\squared} at
\SIrange{500}{1000}{\lux} [general literature standard].}
    \small{†OPV}
\end{table*}

\subsubsection{Context and relevance to the research question}
\label{IV.A.2}

The data in Table~\ref{tab_LeistungsdichtenPV} first highlight the
drastic difference in power output between outdoor and indoor use: even
the
highest-performing indoor laboratory prototypes (perovskite,
$\sim\SI{120}{\micro\watt\per\centi\metre\squared}$) achieve only around
\SIrange{0.6}{0.8}{\percent} of the power density of a monocrystalline
Si cell
under sunlight. This is crucial for answering the research question and, in
particular,
UF3 (influence of environmental factors): Illuminance
is by far the most important factor influencing the usable
PV power density, even more so than the choice of material, because even a
highly efficient
perovskite cell at \SI{200}{\lux} utilizes only a fraction of its
\SI{1000}{\lux} potential.

For SQ1 (standardization), the data show that PCE alone does not
constitute a sufficient criterion for comparison; it is always stated relative
to the optical
input power of the respective light source and, without this
information, does not allow for a cross-technology comparison. Only the
absolute
power density
under clearly defined measurement conditions was reliable.
Therefore, the discrepancy between the peak values in research (perovskite:
$\sim\SI{120}{\micro\watt\per\centi\metre\squared}$, OSC:
$\sim\SI{118}{\micro\watt\per\centi\metre\squared}$) and commercially
established
a-Si modules ($\sim\SI{25}{\micro\watt\per\centi\metre\squared}$ at
\SI{1000}{\lux}) is a factor of approximately 5–6. The causes,
in particular, the lack of long-term stability
of perovskite cells under the influence of moisture and oxygen, as well as the
still immature manufacturing processes for organic cells on a
module scale, are systematically analyzed in the discrepancy analysis in
Section~\ref{VI.B}.

\subsection{Thermoelectricity}\label{IV.B}

Thermoelectric generators directly convert temperature differences into
electrical energy. The physical principles are derived in
Section~\ref{II.D.2}.
A characteristic feature of thermoelectricity in the EH context is the
availability of heat flow that is independent of the time of day and
light conditions. Thus, TEGs are a
complementary
technology to photovoltaics. However, the achievable power densities depend
heavily on the thermal system architecture and differ significantly from
peak laboratory values.

\subsubsection{Research findings}
\label{IV.B.1}

The review shows that the current research is pursuing two clearly distinct
avenues. On the one hand, maximizing power density at high
controlled temperature differences in laboratory and industrial settings;
on the other hand, optimizing thermal coupling and mechanical
flexibility for
wearable and IoT applications with very low available $\Delta
T$ values.

In a laboratory setting, \ce{Bi2Te3}-based micro-TEGs ($\mu$TEGs) achieve
power densities under controlled conditions that surpass all other
thermoelectric technologies considered, given a comparable converter area: Dutt
et al.~\cite{Dutt2025} report a power density of \SI{11.5} \mW/cm² for
optimised \ce{Bi2Te3} $\mu$TEGs at
$\Delta T = \SI{20}{\kelvin}$
a power density of \SI{11.5}{\milli\watt\per\centi\metre\squared}. Luo et
al.~\cite{Luo2026} demonstrated the use of a printed
origami TEG approach at $\Delta T = \SI{30}{\kelvin}$ and
a power density of \SI{1.51}{\milli\watt\per\centi\metre\squared} and
emphasized that the origami folding structure significantly reduces the thermal
resistance
of the component itself,
allowing for a more efficient utilization of the available temperature
gradient.

For scalable sensor applications, Sherkat et al.~\cite{Sherkat2025}
demonstrated
a PCB-based vertical
$\mu$TEG design at $\Delta T = \SI{10}{\kelvin}$ with a power density
of approximately \SI{0.5}{\milli\watt\per\centi\metre\squared} and emphasized
that
this
architecture, owing to its CMOS-compatible fabrication, offers a direct path to
system integration.

In the context of wearables, this research reveals the so-called thermal gap:
the
fundamental discrepancy between the nominal temperature difference between
the body core ($\sim \SI{37}{\celsius}$) and the environment ($\sim
\SI{20}{\celsius}$,
$\Delta T_{\mathrm{nominal}} = \SI{17}{\kelvin}$ -- a standard assumption that
at elevated
ambient temperatures, e.g. \SI{28}{\celsius} in tropical climates, drops to
$\sim \SI{9}{\kelvin}$ and reduces the usable power density by a factor of
approximately 3.6
$\Delta T$ dependence) and the $\Delta T_{\mathrm{eff}}$ actually
acting on the thermoelectric material.
Owing to the high thermal resistance of the skin, housing, and 
transition resistance to the environment, typically
only \SIrange{1}{3}{\kelvin}
is actually dropped across the semiconductor material. Kuang et
al.~\cite{Kuang2025} quantify this
effect directly and achieve a power density of
\SI{20.5}{\micro\watt\per\kelvin}
low-thermal-resistance model
at $\Delta T_{\mathrm{eff}} \approx \SIrange{1}{3}{\kelvin}$ a
power density of \SI{20.5}{\micro\watt\per\centi\metre\squared}. Miao et
al.~\cite{Miao2024} demonstrated, using a comfortable
\ce{Bi2Te3}-based wearable TEG equipped with a textile
integration strategy featuring optimized heat transfer to the skin,
a significantly higher
output power in direct comparison with the body, and emphasized that
thermal coupling, not the semiconductor material itself, is the limiting
factor for
wearable TEGs. Prasad et al.\cite{Prasad2024} highlighted in
this context the phonon-glass-electron-crystal concept.
Nanostructured interfaces,
which reduce thermal conductivity $\kappa$ without impairing electrical
conductivity $\sigma$ are, from a materials science perspective,
the most promising
approach for increasing the figure of merit zT and thus the achievable
power density at small $\Delta T$ values.

The power densities achieved across all application contexts considered are
summarized in Table~\ref{tab_LeistungsdichtenTEG}.

\begin{table*}[htbp]
\renewcommand{\arraystretch}{1.2}
\newcolumntype{L}[1]{>{\RaggedRight\arraybackslash}p{#1}}
   \centering
\caption{Power densities of thermoelectric energy harvesting technologies
under various operating conditions}
    \label{tab_LeistungsdichtenTEG}
    \begin{tabular}{L{3cm}L{3cm}L{4.3cm}L{3cm}L{2cm}}
        \hline
\textbf{Material / Type} & \textbf{Application context} & \textbf{Measurement
conditions}
& \textbf{Power density} & \textbf{Source / Year} \\ 
\noalign{\smallskip}\hline\noalign{\smallskip}

Micro-TEG (\ce{Bi2Te3}) & IoT / High-power, Laboratory & $\Delta T =
\SI{20}{\kelvin}$, active cooling &
\SI{11.5}{\milli\watt\per\centi\metre\squared} & \cite{Dutt2025} 2025 \\
\noalign{\smallskip}\hline\noalign{\smallskip}

Vertical $\mu$TEG (PCB-based) & Scalable sensor technology & $\Delta T =
\SI{10}{\kelvin}$ & $\sim \SI{0.5}{\milli\watt\per\centi\metre\squared}$ &
\cite{Sherkat2025} 2025 \\ \noalign{\smallskip}\hline\noalign{\smallskip}

Printed Origami TEG & Flexible waste heat utilisation & $\Delta T$ =
\SI{30}{\kelvin} &
\SI{1.51}{\milli\watt\per\centi\metre\squared} & \cite{Luo2026} 2026
\\ \noalign{\smallskip}\hline\noalign{\smallskip}
Wearable TEG (\ce{Bi2Te3}, textile-integrated) & Biomonitoring, skin &
body~heat, $\Delta T_{\mathrm{eff}} \approx$ \SIrange{2}{10}{\kelvin} &
\SI{18.4}{\micro\watt\per\centi\metre\squared} & \cite {Miao2024}
2024 \\ \noalign{\smallskip}\hline\noalign{\smallskip}

Wearable TEG (flexible, low-$R_{th}$) & biomonitoring, skin & body heat,
$\Delta T_{\mathrm{eff}} \approx \SIrange{1}{3}{\kelvin}$ &
\SI{20.5}{\micro\watt\per\centi\metre\squared} & \cite{Kuang2025} 2025 \\
\noalign{\smallskip}\hline\noalign{\smallskip}

Standard module (Micropelt) & Industrial standard & $\Delta T$ =
\SI{3}{\kelvin} & \SIrange{60}{710}{\micro\watt\per\centi\metre\squared}* &
\cite{Dembowski2011} 2020 \\ \noalign{\smallskip}\hline\noalign{\smallskip}

Industrial harvesting (large-scale) & Process waste heat & $\Delta T$ =
\SI{80}{\kelvin} & $\sim\SI{2.0}{\milli\watt\per\centi\metre\squared}$ &
\cite{Luo2026} 2026 \\ \noalign{\smallskip}\hline\noalign{\smallskip}

    \end{tabular}
    \\[5pt]
\small{*Values from~\cite{Dembowski2011} indicate the manufacturer’s
performance range for the Micropelt module, depending on load matching and
thermal
installation conditions; these are not individual measurements taken under
defined laboratory conditions.}
\end{table*}

\subsubsection{Context and relevance to the research question}
\label{IV.B.2}

The data in Table~\ref{tab_LeistungsdichtenTEG} show a
power range spanning more than three orders of magnitude within a single
technology. This finding
is of central importance to the research question. Whilst
\ce{Bi2Te3}-$\mu$TEGs achieve values of
\SI{11.5}{\milli\watt\per\centi\metre\squared} in the laboratory at $\Delta T =
\SI{20}{\kelvin}$, the usable
power density for a comparable
\ce{Bi2Te3}-based converter in a wearable system architecture (flexible,
skin-coupled, $\Delta T_{\mathrm{eff}} \approx \SIrange{1}{3}{\kelvin}$)
to approximately \SI{20}{\micro\watt\per\centi\metre\squared}, a decrease by a
factor of $\sim 575$. This extreme variation is
not a failure of the material but a direct consequence of the
quadratic $\Delta T$ dependence derived in
Section~\ref{II.D.2} in
conjunction with the parasitic
thermal resistances of the system architecture. Thus, thermoelectricity
provides
the most striking evidence for SQ3 (influence of
environmental factors); no other
environmental parameter produces, for a single technology, a comparably
strong effect on the usable power density as the effective
temperature gradient $\Delta T_{\mathrm{eff}}$.

For SQ1 (normalization), it should be noted that some of the literature
normalizes to the
active converter area, whereas others normalize to the total volume of the
module.
In the case of wearable TEGs, the latter leads to systematically optimistic
results. The
table values, insofar as they can be reconstructed, are based uniformly on the
active converter area.

Finally, for the discrepancy analysis in Section~\ref{VI.B}, a comparison
with the industry-standard module (Micropelt, $\Delta T = \SI{3}{\kelvin}$:
\SIrange{60}{70}{\micro\watt\per\centi\metre\squared}) is revealed.
Even under a temperature difference of only \SI{3}{\kelvin}, which is
realistic for industrial surfaces
and far below the
laboratory conditions of \SIrange{20}{30}{\kelvin}, commercially available TEG
modules deliver significantly higher power densities
than
wearable TEGs operating at body temperature. This underscores that
thermoelectrics
truly demonstrate their strength not in the wearable sector but in the
industrial
condition monitoring context, where stable and comparatively high
heat fluxes on
pipelines, motors, or process plants are permanently available.

\subsection{Piezoelectric}
\label{IV.C}

Piezoelectric harvesters convert mechanical vibrations or pressure pulses
into electrical energy via the direct piezoelectric effect. The
mechanical-electrical model of the single-mass oscillator, the frequency
dependence
of the extractable power according to the Williams-Yates model, and the
resulting
narrowband nature as a fundamental limitation are derived in
Section~\ref{II.D.3}. These theoretical relationships form the
framework
for interpreting the measured values, as presented below. Power is
primarily
determined by the
excitation frequency relative to the natural frequency $\omega_0$,
vibration amplitude,
and damping ratio $\zeta$ of the harvester.

\subsubsection{Research findings}\label{IV.C.1}

The research reveals a clear trend away from pure lead zirconate titanate
(PZT) towards high-performance single crystals, flexible composites,
and thin-film systems. PZT remains the standard for MEMS applications in the
industrial \SI{}{\kilo\hertz} range because of its high piezoelectric
coefficients, the standard for MEMS applications in the industrial
\SI{}{\kilo\hertz} range,
but is increasingly reaching its limits in terms of mechanical robustness,
biocompatibility, and
regulatory requirements.

In the field of high-performance ceramic and single-crystal materials,
Radeef et al.\cite{Radeef2025} demonstrated in a comprehensive
review that MEMS-based
PZT thin-film cantilevers, when resonantly excited with 1.0 g acceleration at
\SI{100}{\hertz}, achieve power densities of
\SIrange{120}{150}{\micro\watt\per\centi\metre\squared}.
Prasad et al.~\cite{Prasad2024} reported an
extrapolated peak value
of $\sim\SI{320}{\micro\watt\per\centi\metre\squared}$ for Cu-Mn-doped
PIN-PMN-PT single-crystal stacks under optimized high-load excitation, which
was
achieved through increased
phase stability and reduced dielectric losses compared to standard PZT.

Ren et al.\cite{Ren2025a} reported a remarkable outlier with
a cantilevered
ferroelectric oxide thin film on a flexible substrate.
The combination of single-crystal ferroelectric and a cantilevered
architecture,
which eliminates the mechanical constraints that limit strain in conventional
substrate-bound designs, enables a reported
power density of up to \SI{63.5}{\milli\watt\per\centi\metre\cubed} under
optimised
resonant excitation. This value exceeds all other piezoelectric
entries in the literature by more than an order of magnitude,
and should be classified as a laboratory peak value under ideal conditions. For
CMOS-integrable applications, Radeef et al.~\cite{Radeef2025} also
demonstrated that aluminum nitride
(AlN)-based MEMS harvesters achieve power densities of
\SIrange{40}{60}{\micro\watt\per\centi\metre\squared} at high-frequency
vibrations, reaching approximately
\SIrange{40}{60}{\percent} of the PZT power density,
while offering the advantage of direct CMOS process compatibility.

This study reveals a distinct division in the field of biomechanical
applications. Flexible PVDF nanocomposite films designed for airflow or
large-area
bending deliver only
\SIrange{2.5}{8.0}{\micro\watt\per\centi\metre\squared}~\cite{Radeef2025}, a
value that reflects the limitations of
polymer materials with low
piezoelectric coefficients and high internal damping. Zhao
et al.~\cite{Zhao2026}, on the other hand, demonstrated that through mechanical
intelligence in the form of
frequency conversion (up-conversion), low-frequency movements such as
human gait ($\sim \SI{1}{\hertz}$) can be converted into a significantly
higher natural frequency
of the piezoelectric element, which increases the achievable power density in
sole-mounted harvesters to
\SIrange{10}{50}{\micro\watt\per\centi\metre\squared}. For the
industrial use of machinery in the \SI{}{\kilo\hertz} range,
Dembowski~\cite{Dembowski2011} reported power densities of ceramic transducers
of
up to \SI{800}{\micro\watt\per\centi\metre\cubed}, which empirically confirms
the cubic frequency dependence of the maximum
extractable power derived in
Section~\ref{II.D.3} according to the Williams-Yates model.

The collected power densities are presented in
Table~\ref{tab_LeistungsdichtenPiezo}.

\begin{table*}[t]
\renewcommand{\arraystretch}{1.2}
\newcolumntype{L}[1]{>{\RaggedRight\arraybackslash}p{#1}}
    \centering
\caption{Comparison of power densities of piezoelectric
energy harvesting technologies}
    \label{tab_LeistungsdichtenPiezo}
    \begin{tabular}{L{3cm}L{3cm}L{3.5cm}L{3cm}L{2.8cm}}
        \hline
\textbf{Material / Type} & \textbf{Configuration} & \textbf{Excitation
/ Condition}
& \textbf{Power density} & \textbf{Source / Year} \\
\noalign{\smallskip}\hline\noalign{\smallskip}

Ferroelectric oxide thin film (free-standing) & Free-standing film, flexible &
Resonance, optimised excitation & \SI{63.5}{\milli\watt\per\centi\metre\cubed}*
&
\cite{Ren2025a} 2025 \\ \noalign{\smallskip}\hline\noalign{\smallskip}

Cu-Mn-PIN-PMN-PT & Single-crystal stack & High load, optimised & $\sim
\SI{320}{\micro\watt\per\centi\metre\squared}$† &
\cite{Prasad2024} 2025 \\ \noalign{\smallskip}\hline\noalign{\smallskip}

MEMS (PZT) & Thin-film cantilever & Vibration ($\SI{1.0}{g}$/\SI{100}{\hertz})
&
\SIrange{120}{150}{\micro\watt\per\centi\metre\squared} &
\cite{Radeef2025} 2025 \\ \noalign{\smallskip}\hline\noalign{\smallskip}

Industrial (ceramic, PZT) & Ceramic transducer & Machinery
(\si{\kilo\hertz} range) & up to \SI{800}{\micro\watt\per\centi\metre\cubed}‡ &
\cite{Dembowski2011} 2020 \\ \noalign{\smallskip}\hline\noalign{\smallskip}

AlN (aluminium nitride) & MEMS, CMOS-integrable & High-frequency vibration &
\SIrange{40}{60}{\micro\watt\per\centi\metre\squared} &
\cite{Radeef2025} 2025 \\ \noalign{\smallskip}\hline\noalign{\smallskip}

Biomechanical (shoe, up-conversion) & Mechanically intelligent & Human gait
($\sim$\SI{1}{\hertz}) & \SIrange{10}{50}{\micro\watt\per\centi\metre\squared}
& \cite{Zhao2026} 2026 \\ \noalign{\smallskip}\hline\noalign{\smallskip}
        
Flexible PVDF nanocomposite & Flexible film & Airflow/Bending &
\SIrange{2.5}{8.0}{\micro\watt\per\centi\metre\squared} &
\cite{Radeef2025} 2025 \\ \noalign{\smallskip}\hline\noalign{\smallskip}

    \end{tabular}
    \\[5pt]
\small{*Laboratory peak value under idealised resonant excitation,
freestanding architecture without substrate-related limitations;
\textit{volumetric normalisation} —
not directly comparable with area-based
\si{\micro\watt\per\centi\metre\squared} values (see
Table~\ref{tab_Normierungen}).}
\small{†Value extrapolated based on the
efficiency increase relative to standard PZT reported by Prasad et al.}
\small{‡Values from~\cite{Dembowski2011} provide a summary of
manufacturer specifications and literature values; this is not a
single measurement under defined laboratory conditions.}
\end{table*}

\subsubsection{Context and relevance to the research question}
\label{IV.C.2}

Table~\ref{tab_LeistungsdichtenPiezo} shows a power range of
more than two orders of magnitude within the area-normalized
piezoelectric values. In the
literature, values ranging from \SI{2.5}{\micro\watt\per\centi\metre\squared}
for
low-frequency PVDF bending up to $\sim
\SI{320}{\micro\watt\per\centi\metre\squared}$ for optimised
single-crystal excitation. Added to this is the volumetrically normalised
outlier value of
\SI{63.5}{\milli\watt\per\centi\metre\cubed} (Ren et al., 2025), which, due to
the incompatible normalisation basis,
cannot be directly included in this comparison (cf.
Table~\ref{tab_Normierungen}). Unlike photovoltaics, where
illuminance acts as
a continuous control variable, the excitation frequency in
piezoelectric
harvesters is a discrete system variable. A value outside the resonance range
leads, as shown in Section~\ref{II.D.3}, to a non-linear
power drop,
which makes simple linear scaling impossible. Therefore, the comparability of
the
table values strictly requires that the excitation frequency and
acceleration
be specified as the measurement conditions.

For SQ3 (influence of environmental factors), the data revealed a clear
hierarchy of influencing factors. The excitation frequency relative to the
natural frequency
$\omega_0$
is the dominant parameter, followed by the vibration amplitude. In contrast,
the
choice of material (PZT vs. AlN vs. PVDF) acts as a secondary
factor,
which primarily
determines the maximum power in the resonant case and the damping
characteristics.
The observed spread between the industrial \SI{}{\kilo\hertz} harvesters
and biomechanical
\SI{}{\hertz} systems directly reflects the cubic
frequency dependence of the Williams–Yates equation.

For SQ5 (Trends), cantilevered thin-film architectures (Ren et al., 2025)
and lead-free alternatives such as AlN and KNN should be noted as the most
important lines of development. Both are discussed in Section~\ref{VI.F}.

\subsection{Triboelectric}
\label{IV.D}

Triboelectric nanogenerators (TENGs) use a combination of
contact electrification and electrostatic induction for energy conversion.
The physical
model of the time-dependent capacitance $C(x)$, the four fundamental operating
modes,
and the fundamental upper limit of the surface charge density, determined by
the
Paschen limit ($\sigma_{\mathrm{max}} \approx
\SI{26.6}{\micro\coulomb\metre\squared}$), were derived in
Section~\ref{II.D.4}.
TENGs are distinguished from piezoelectric harvesters by
their two characteristic properties. They are designed for very slow and
irregular movements in the sub-\si{\hertz} to \si{\hertz} range and
typically generate
very high voltages alongside low currents, which places specific
demands on the downstream rectifier and PMIC stage.

\subsubsection{Research findings}
\label{IV.D.1}

The research shows that the field of triboelectricity has exhibited
exceptionally high innovation momentum in recent years, which is reflected in a
wide
range of reported power densities, reflecting both
advances in materials science and architectural innovations.

In the area of structural innovations, Li et al.~\cite{Li2026} present a
conceptually new
electrode architecture with the phase-shift design: through
a phase-shifted arrangement of several in-plane sliding electrodes, the
electrical response per movement cycle is multiplied, resulting in a
power density normalised to the excitation frequency of
\SI{25.4}{\micro\watt\per\centi\metre\squared\per\hertz} for
in-plane sliding configurations and
\SI{13.3}{\micro\watt\per\centi\metre\squared\per\hertz} for 3D-stacked
vertical-contact arrangements. This frequency-normalized parameter is
methodologically more meaningful for
TENGs than an absolute
power density value, as the output power of TENGs, unlike that of
resonant piezo systems, is not tied to a fixed natural frequency,
but scales directly with the contact frequency.

A technological outlier is provided by a study published in Nano
Energy~\cite{He2025a} on a fully integrated
magneto-mechano-triboelectric
nanogenerator (MM-TENG), which utilises stray magnetic fields from power lines
as its primary
mechanical excitation source: the reported power density of
\SI{48.2}{\milli\watt\per\centi\metre\cubed}
in the packaged state represents by far the highest volumetric value in
the entire TENG literature. This value should be classified as a special case
study.
The combination of magnetically induced mechanical excitation,
triboelectric conversion, and full PMIC integration within a single component
results in a
system architecture that is not comparable to that of conventional
friction-based
TENGs
and is specifically designed for use in the vicinity of high-voltage power
lines.

For large-area and marine applications, Duan et
al.~\cite{Duan2023} demonstrated, using a scalable rolling TENG cylinder
excited by water waves (\SIrange{0.5}{1}{\hertz})
a volumetric power density of $\sim\SI{15}{\watt\per\metre\cubed}$ —
a value that, due to the cylindrical design, is volumetrically
normalized and cannot be directly compared with the area-based
\si{\micro\watt\per\centi\metre\squared} values of the other TENG entries
(see Table~\ref{tab_Normierungen}); which however, this does not diminish the
fundamental suitability of TENGs
for blue energy harvesting in the low-frequency range.

In the field of biomechanical wearable applications, several sources have
reported
power densities of
\SIrange{5}{15}{\micro\watt\per\centi\metre\squared}\cite{Radeef2025} for
flexible biomaterial TENGs during human movement.
Both lines of development -- frequency-optimized enhancement through
electrode architecture and the material-optimized broadband capability of
flexible
polymer systems --
demonstrate that the actual TENG contribution lies in the range of
\SIrange{5}{25}{\micro\watt\per\centi\metre\squared}. Systems that combine
TENGs
with piezoelectric or electromagnetic
transducers achieve significantly higher
total power densities owing to their source complementarity. These hybrid
configurations are discussed separately in
Section~\ref{IV.F}.

The collected power densities are summarised in
Table~\ref{tab_LeistungsdichtenTENG}.

\begin{table*}[htbp]
\renewcommand{\arraystretch}{1.2}
\newcolumntype{L}[1]{>{\RaggedRight\arraybackslash}p{#1}}
    \centering
\caption{Results of the research into power densities of triboelectric
energy harvesting technologies (TENG)}
    \label{tab_LeistungsdichtenTENG}
    \begin{tabular}{L{3.5cm}L{3cm}L{3cm}L{3cm}L{2.8cm}}
        \noalign{\smallskip}\hline\noalign{\smallskip}
\textbf{Type / Material} & \textbf{Configuration} & \textbf{Excitation source}
&
\textbf{Power density} & \textbf{Source / Year} \\
\noalign{\smallskip}\hline\noalign{\smallskip}

MM-TENG (magneto-mechanical, integrated) & Fully integrated, encapsulated &
Magnetic field stray field (power line) &
\SI{48.2}{\milli\watt\per\centi\metre\cubed}* & \cite{He2025a} 2025 \\
\noalign{\smallskip}\hline\noalign{\smallskip}

Phase-Shift TENG & In-plane sliding & Vibration &
\SI{25.4}{\micro\watt\per\centi\metre\squared\per\hertz} &
\cite{Li2026} 2026 \\ \noalign{\smallskip}\hline\noalign{\smallskip}
        
3D-Stacking TENG & Vertical contact & Mechanical pressure &
\SI{13.3}{\micro\watt\per\centi\metre\squared\per\hertz} &
\cite{Li2026} 2026 \\ \noalign{\smallskip}\hline\noalign{\smallskip}

Rolling-structured TENG & Multi-layered cylinder & Water waves
(\SIrange{0.5}{1}{\hertz}) & $\sim \SI{15}{\watt\per\metre\cubed}$† &
\cite{Duan2023} 2023 \\ \noalign{\smallskip}\hline\noalign{\smallskip}

Biomaterial TENG (flexible) & Flexible housing & Human movement &
\SIrange{5}{15}{\micro\watt\per\centi\metre\squared} &
\cite{Radeef2025} 2025 \\ \noalign{\smallskip}\hline\noalign{\smallskip}

    \end{tabular}
    \\[5pt]
\small{*Special case: magnetically induced excitation, not comparable with
friction-based TENGs for IoT ambient energy. Volumetric normalization to
total packaged volume is
not directly comparable with area-based
\si{\micro\watt\per\centi\metre\squared} values (see
Table~\ref{tab_Normierungen}).}
\small{†Volumetric power density due to the cylindrical design;
area-based values cannot be derived directly.}
\end{table*}

\subsubsection{Context and relevance to the research question}
\label{IV.D.2}

The data available on triboelectricity present greater methodological
challenges than those for the
technologies considered previously. The reported power densities of the pure
TENG systems
span a range of approximately four orders of magnitude. From
\SI{5}{\micro\watt\per\centi\metre\squared} for flexible biomaterial TENGs to
\SI{48.2}{\milli\watt\per\centi\metre\cubed} for the volumetrically normalized
MM-TENG special case~\cite{He2025a}, and are only directly
comparable to a limited extent owing to differing
normalization bases (areal density vs. volumetric density,
absolute power vs. frequency-normalized density). This is a key
finding:
when specifying the power density for TENGs, it is essential to specify the
excitation frequency, operating mode, and normalization basis, as otherwise
systematically
misleading comparisons arise.

Contact frequency and material pairing (triboelectric series) were the
dominant environmental factors (SQ3). The operating mode also determines
the
form of motion that can be harvested. A major technological trend (SQ5)
is the hybridization of TENGs with piezoelectric or
electromagnetic
transducers to exploit the complementary properties of both the
principles.
The potential for synergy is quantified in Section~\ref{IV.F}.

\subsection{RF Energy Harvesting}
\label{IV.E}

RF energy harvesting refers to the generation of electrical energy from
electromagnetic fields emitted by radio sources, such as Wi-Fi routers,
mobile phone base stations, 
or RFID systems. The physical system model of the
rectenna signal chain, Friis transfer equation, level-dependent
behavior of the
rectifier efficiency $\eta_{\mathrm{rect}}$ and 
cold-start problem were derived in Section~\ref{II.D.5}. RF-EH is
structurally unique
among the technologies considered. It is the only technology in which
the
energy source -- urban radio fields -- is available across the board and almost
continuously
over time, without requiring physical coupling to a local source
(light, heat, or vibration). However, this high temporal availability
contrasts with what is by far the lowest usable power density
of all the EH technologies under consideration.

\subsubsection{Research findings}
\label{IV.E.1}

The performance of RF-EH systems is primarily determined by the power
conversion efficiency and sensitivity threshold of the rectenna.
The research reveals two parallel lines of development: the
extension of multiband coverage to compensate for the low
power density
of individual frequency bands and the reduction of the sensitivity threshold
through
improved rectifier topologies.

In the field of multiband systems, Wang et al.~\cite{Wang2025c} presented a
compact five-band rectenna system that covers the
entire spectrum from GSM \SI{900}{\mega\hertz} to \SI{3.5}{\giga\hertz}
with omnidirectional characteristics and achieved a PCE of
\SI{20.1}{\percent} at an input power of \SI{-20}{\dBm}.
This value is
significant in the context of real-world ambient field strength.
\SI{-20}{\dBm} corresponds
to a power level that is typically achievable in urban environments in the
immediate vicinity of
Wi-Fi routers or
LTE base stations. An omnidirectional
antenna pattern is a necessary condition for
ambient operation,
as the orientation of the device towards the source cannot be controlled
in real-world IoT applications.

Wang et al.~\cite{Wang2026a} with a highly sensitive
CMOS rectifier, which, through a special
gate compensation technique, effectively eliminates the threshold voltage of
the diodes
and thereby achieves a sensitivity threshold of \SI{-19.4}{\dBm} at
\SI{200}{\mega\hertz} under load.
Compared to conventional diode-bridge rectifiers, which
typically only operate efficiently from \SIrange{-15}{-10}{\dBm} onwards, this
represents an
improvement of more than
an order of magnitude in the input power and significantly expands the
practical
range of application.

For metamaterial-based approaches, Keshavarz and
Shariati~\cite{Keshavarz2022} reported a PCE of
over \SI{50}{\percent} at \SI{-10}{\dBm} across four frequency bands
(\SIlist{1.8;2.1;2.4;2.6}{\giga\hertz}) using a quad-band harvester based on a
D-CRLH metamaterial substrate. This value applies to a defined, directional
input power and is therefore more typical of 
(\SIlist{1.8;2.1;2.4;2.6}{\giga\hertz}). This value applies to a defined
directional input power, and is therefore more applicable to the
dedicated-source scenario
than to ambient operation.

Ha et al.~\cite{Ha2024} demonstrated a broadband rectenna
with a low profile and wide reception angle at \SI{12}{\giga\hertz}, which
is relevant for miniaturized IoT nodes with
compact antenna geometries. Mohammadshah et
al.~\cite{Mohammadshah2023} presented a
triple-band dual-CP rectenna for
ambient RF operation at \SIlist{1.8;2.1;2.4}{\giga\hertz} with circular
polarization, which stabilizes the received power regardless of the 
orientation of the device.
The most practically relevant reference value for the research question is
provided by the real-world
field measurement from Dembowski~\cite{Dembowski2011}. In urban environments
with LTE and Wi-Fi coverage, the actual usable ambient RF power density at
any
location is typically
\SIrange{0.1}{1.0}{\micro\watt\per\centi\metre\squared}.
This value forms the key reference parameter for the discrepancy analysis, as
described in
Section~\ref{VI.B}.

The collected power data are listed in Table~\ref{tab_LeistungsdichtenRF}.

\begin{table*}[htbp]
\renewcommand{\arraystretch}{1.2}
\newcolumntype{L}[1]{>{\RaggedRight\arraybackslash}p{#1}}
    \centering
\caption{Findings from the research into RF energy harvesting systems and their
performance}
    \label{tab_LeistungsdichtenRF}
    \begin{tabular}{L{3cm}L{3cm}L{3.5cm}L{3cm}L{2.8cm}}
\noalign{\smallskip}\hline\noalign{\smallskip}
\textbf{System type} &
\textbf{Frequency bands} & \textbf{Special feature} &
\textbf{Efficiency / Performance} & \textbf{Source / Year} \\
\noalign{\smallskip}\hline\noalign{\smallskip}

Five-band rectenna & \SIlist{0.94;1.8;2.1;2.6;3.5}{\giga\hertz} &
Omnidirectional, compact & PCE: \SI{20.1}{\percent} at \SI{-20}{\dBm} &
\cite{Wang2025c} 2025 \\ \noalign{\smallskip}\hline\noalign{\smallskip}
    
CMOS Rectifier & \SI{200}{\mega\hertz} (GSM) & Gate compensation, wide 
dynamic 
Range & PCE $> \SI{20}{\percent}$ at \SI{-19.4}{\dBm} &
\cite{Wang2026a} 2026 \\ \noalign{\smallskip}\hline\noalign{\smallskip}
    
Quad-band harvester & \SIlist{1.8;2.1; 2.4;2.6}{\giga\hertz} & D-CRLH
Metamaterial substrate & PCE: $> \SI{50}{\percent}$ at \SI{-10}{\dBm} &
\cite{Keshavarz2022} 2022 \\ \noalign{\smallskip}\hline\noalign{\smallskip}
    
Triple-band dual-CP rectenna & \SIlist{1.8;2.1;2.4}{\giga\hertz} & Circular
polarisation, ambient operation & PCE: \SI{60}{\percent} at \SI{2}{\dBm}
(Dedicated Source)* & \cite{Mohammadshah2023} 2023 \\
\noalign{\smallskip}\hline\noalign{\smallskip}
    
Wide-Angle Rectenna & \SI{12}{\giga\hertz} & Low profile, wide
reception angle & Compact antenna geometry & \cite{Ha2024} 2024\\
\noalign{\smallskip}\hline\noalign{\smallskip}

Ambient RF (Urban) & Diverse (LTE/Wi-Fi) & Real-world field measurement &
\SIrange{0.1}{1.0}{\micro\watt\per\centi\metre\squared} &
\cite{Dembowski2011} 2020 \\ \noalign{\smallskip}\hline\noalign{\smallskip}
    
    \end{tabular}
    \\[5pt]
\small{*PCE value under a dedicated feed (\SI{2}{\dBm}), not
representative of ambient RF conditions.}
\end{table*}

\subsubsection{Context and relevance to the research question}
\label{IV.E.2}

The research findings highlight a specific
methodological problem in the RF-EH literature with regard to UF1
(normalisation): the PCE, as the primary metric, is
highly
dependent on the input level. A value such as \enquote{PCE: \SI{50}{\percent}
at \SI{-10}{\dBm}} is meaningless without specifying the input level and does
not
allow
a direct comparison with
systems characterised at \SI{-20}{\dBm}. The absolute usable
power density under real ambient conditions, i.e. the field measurement
of \SIrange{0.1}{1.0}{\micro\watt\per\centi\metre\squared}, is therefore the
only reliable comparative parameter for UF2 and the discrepancy analysis in
Chapter~\ref{VI}.

For SQ3 (environmental factors), the distance from the source was the dominant
parameter,
which acted quadratically according to the Friis equation. In real
environments,
multipath propagation, temporal fluctuations in the transmit power, and the
need for omnidirectional reception characteristics superimpose on this distance
effect
and further reduce
the usable power density compared with the idealized
Friis model.

For SQ4 (suitability for application), the data indicate that the RF-EH in its
current form is only suitable as a sole energy source for applications with
extremely low power requirements, below
\SI{1}{\micro\watt} in
continuous operation, such as passive
supply chain tags (see Section~\ref{V.C}). For all other IoT scenarios listed
in 
Table~\ref{tab_Leistungsanforderungen}, RF-EH is only suitable as a
supplementary source in a hybrid system, as discussed in
Section~\ref{VI.D}.

\subsection{Hybrid energy harvesting systems}
\label{IV.F}

The individual technologies considered in Sections~\ref{IV.A} to~\ref{IV.E}
exhibit complementary strengths and weaknesses, the physical basis for which
was established in
Section~\ref{II.D.6}.
Current research is investigating the targeted combination of two or
more conversion principles within an integrated system to increase the
achievable
total power density and the temporal availability of the energy supply
compared to the best individual technology. This section
describes
the power densities of hybrid systems reported in the literature. A
system-level evaluation of the hybridization strategy with regard to the
research questions is provided in Section~\ref{VI.D}.

\subsubsection{Research findings}
\label{IV.F.1}

The hybrid studies examined can be divided into two
categories based on their combination logic: kinetic multi transducer systems,
which integrate various
mechanical transducer principles, and thermo-optical
hybrid systems, which combine photovoltaics and thermoelectrics.

In the field of kinetic hybridization, Zhao et al.~\cite{Zhao2026}
demonstrated a tri-hybridized system that combines a
piezoelectric transducer, electromagnetic
induction generator (EM), and triboelectric nanogenerator in a
smart mechanical assembly. Under intense
biomechanical excitation (walking and running), a total power density of
up to \SI{450}{\micro\watt\per\centi\metre\squared} was achieved. The
system architecture utilizes
the complementary frequency characteristics of the three transducer principles.
The
piezo component delivered the highest peak power at resonance, the EM component
provided a broadband base supply, and the TENG component covered low-frequency
and irregular motion components outside the piezo resonance range. The authors
reported a power increase of over \SI{50}{\percent} compared with the
respective highest-power individual components under identical
excitation conditions.

Yu et al.~\cite{Yu2025} investigated an
electret-piezoelectric complementary coupling system that combined a TENG-like
electret generator with a piezoelectric
transducer. With an airflow excitation of \SI{6}{\metre\per\second},
a total power of \SI{1.13}{\milli\watt} is achieved
(an absolute power value for which no area normalisation is specified
and which is therefore not directly comparable with the area-normalised values
of Zhao et al.),
whereby both 
the usable bandwidth and the absolute output power are increased compared to
the
respective individual components. This study quantifies the
relative contributions of both conversion principles as a function of
wind speed and demonstrates that the electret component provides the dominant
energy contribution, particularly at
low
flow velocities below the response threshold of the piezoelectric
element.

In the field of thermo-optical hybridization, Mirza et
al.~\cite{Mirza2021} demonstrated that a combined PV-TEG system with an
intelligent operating point controls
the total system efficiency, which exceeds that of both individual technologies
separately,
when the thermal power loss of the solar cell is directly utilized as
input energy for the TEG. Gürbüz et al.~\cite{Gurbuz2023}
extended this concept to include a phase-change material (PCM) layer,
which buffers the thermal energy over time and stabilizes the effective
temperature
gradient
at the TEG even under intermittent solar irradiation.
Both studies were primarily designed for medium to large system scales and
did not provide power density values normalized to areas typical of IoT.
Therefore, they
are listed in
Table~\ref{tab_LeistungsdichtenHybrid} as qualitative references without
an absolute area value.
The results are summarized in
Table~\ref{tab_LeistungsdichtenHybrid}.

\begin{table*}[htbp]
\renewcommand{\arraystretch}{1.2}
\newcolumntype{L}[1]{>{\RaggedRight\arraybackslash}p{#1}}
    \centering
    \caption{Results of the research into hybrid energy harvesting systems}
    \label{tab_LeistungsdichtenHybrid}
    \begin{tabular}{L{2.5cm}L{2.5cm}L{2.5cm}L{3cm}L{2.5cm}L{1.8cm}}
\noalign{\smallskip}\hline\noalign{\smallskip}\textbf{System type /
combination} & \textbf{Configuration} &
\textbf{Excitation condition} & \textbf{Power density (total)} &
\textbf{Improvement over best individual component} & \textbf{Source / Year} 
\\
\noalign{\smallskip}\hline\noalign{\smallskip}
Piezo+EM+TENG (tri-hybrid) & Biomechanically integrated & Intense movement
(walking/running) & up to \SI{450}{\micro\watt\per\centi\metre\squared} &
$>
\SI{50}{\percent}$ & \cite{Zhao2026} 2026 \\
\noalign{\smallskip}\hline\noalign{\smallskip}
    
Electret piezo+TENG & Bending / and Airflow & Airflow
(\SI{6}{\metre\per\second}) & \SI{1.13}{\milli\watt} (total)* & Increased
compared to
individual components & \cite{Yu2025} 2025 \\
\noalign{\smallskip}\hline\noalign{\smallskip}
    
PV+TEG\,(with MPPT control) & Serial-thermal & Solar radiation+ Waste heat
& N/A (system level)† & Efficiency increase compared to PV alone &
\cite{Mirza2021} 2021 \\ \noalign{\smallskip}\hline\noalign{\smallskip}
    
PV+TEG+PCM buffer & Thermally buffered & Intermittent irradiation &
N/A (system level)† & Stabilised $\Delta T$ at the TEG &
\cite{Gurbuz2023} 2023 \\ \noalign{\smallskip}\hline\noalign{\smallskip}
    
    \end{tabular}
    \\[5pt]
    \small{*Absolute power value; area normalization not specified.}
\small{†No power density values normalized to areas typical of IoT
are available; studies are primarily designed for medium-scale systems.}
\end{table*}

\subsubsection{Context and relevance to the research question}
\label{IV.F.2}

The data available on hybrid EH systems are methodologically more heterogeneous
than those for
individual technologies. A direct comparison of power densities between
different
hybrid configurations is only possible to a limited extent, owing to differing
standardization bases,
excitation conditions, and system boundaries. Nevertheless,
it can be stated with some certainty
that all the studies reviewed report a measurable
performance increase compared to the best individual component, which 
exceeds \SI{50}{\percent} for kinetic systems~\cite{Zhao2026}, \cite{Yu2025}.
For SQ5 (Trends), it
is significant that
hybridization in the current
research literature is no longer treated as an experimental concept, but as
an established systems engineering approach, with direct reference to the
dual-source PMICs described in Chapter~\ref{V} as circuit-level
enabling components.

\subsection{Comparative overview}
\label{IV.G}

\begin{figure*}[htbp]
    \centering  
\includegraphics[width=\textwidth]{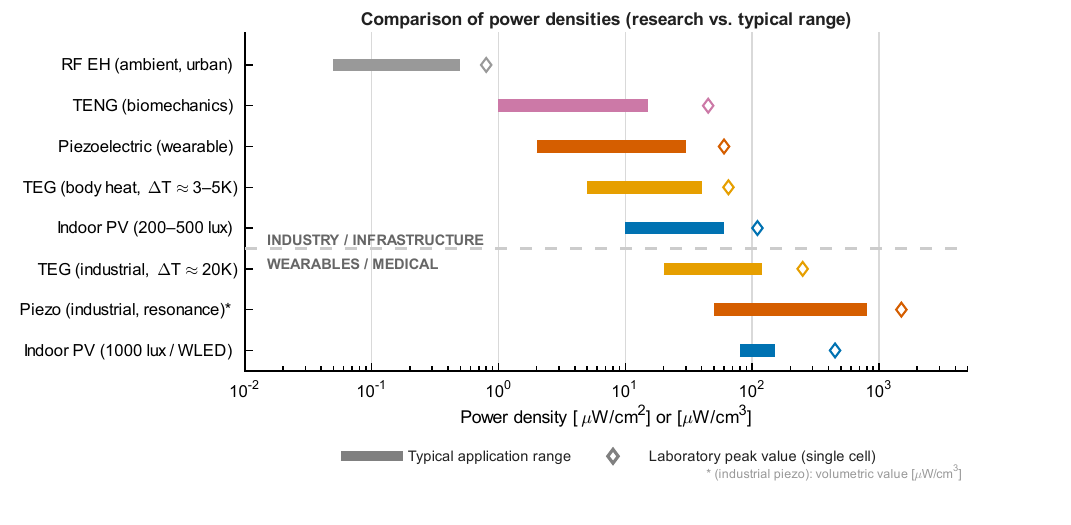}
\caption{Power density ranges of the EH technologies under consideration in
their technology-specific operational contexts (logarithmic scale). The bars
indicate the
range of typical values determined from the literature review; dashed
lines mark laboratory peak values under idealised conditions. In
contrast
to Figure~\ref{fig_LeistungsdichteVergleich}, only the
values achievable under realistic operating conditions (levels~2/3)
are shown here, not the theoretical maximum (level~1).}
    \label{fig_Leistungsdichten}
\end{figure*}

Table~\ref{tab_Leistungsdichten} consolidates the research results documented
in
Sections~\ref{IV.A}-\ref{IV.F} into
a cross-technology
comparison framework. Because the performance of TEGs and piezoelectric devices
depends heavily on the
context of use, both technologies are presented with separate
context rows. Figure~\ref{fig_Leistungsdichten} shows the
power ranges on a logarithmic scale.
The dividing line should be understood as context-based guide, not
as a technology-specific boundary: thermoelectrics appear in
both ranges, as $\mu$TEGs for body heat (top) and large-area
industrial TEGs (bottom) are physically identical, but fundamentally different
in size and
temperature level. The five-decade total range
(\SI{0.1}{\micro\watt\per\centi\metre\squared} to
\SI{20000}{\micro\watt\per\centi\metre\squared})
means that a linear representation is not appropriate.

\begin{table*}[t]
\renewcommand{\arraystretch}{1.2}
\newcolumntype{L}[1]{>{\RaggedRight\arraybackslash}p{#1}}
    \centering
\caption{Summary of the realistic power densities of all
EH technologies considered}
    \label{tab_Leistungsdichten}
    \begin{tabular}{L{2.5cm}L{4.5cm}L{4cm}L{4.6cm}}
        \noalign{\smallskip}\hline\noalign{\smallskip}
\textbf{Technology} & \textbf{Context} & \textbf{Typical power density} &
\textbf{Primary influencing factor} \\
\noalign{\smallskip}\hline\noalign{\smallskip}

PV & Outdoor (AM 1.5G) & \SIrange{10}{20}{\milli\watt\per\centi\metre\squared}
& Sun position / Cloud cover \\ \noalign{\smallskip}\hline\noalign{\smallskip}
        
PV & Indoor (\SIrange{200}{1000}{lux}) &
\SIrange{2}{120}{\micro\watt\per\centi\metre\squared} & Illuminance /
Spectrum \\ \noalign{\smallskip}\hline\noalign{\smallskip}
        
TEG & Industry ($\Delta T = \SIrange{3}{20}{\kelvin}$) &
\SI{60}{\micro\watt\per\centi\metre\squared}{-}\SI{11.5}
{\milli\watt\per\centi\metre\squared}* & Effective temperature gradient
$\Delta
T_{eff}$ \\ \noalign{\smallskip}\hline\noalign{\smallskip}
        
TEG & Wearable (body heat) &
${\sim}$\SIrange{5}{50}{\micro\watt\per\centi\metre\squared} & Thermal
contact resistance \\ \noalign{\smallskip}\hline\noalign{\smallskip}
        
Piezo & Industrial (\si{\kilo\hertz} range) &
\SIrange{120}{800}{\micro\watt\per\centi\metre\cubed}† & Resonance frequency /
Amplitude\\ \noalign{\smallskip}\hline\noalign{\smallskip}

Piezo & Biomechanical (\si{\hertz} range) &
\SIrange{2.5}{50}{\micro\watt\per\centi\metre\squared} & Frequency matching to
$\omega_0$ \\ \noalign{\smallskip}\hline\noalign{\smallskip}

TENG & Wearable / Environment &
\SIrange{5}{15}{\micro\watt\per\centi\metre\squared} & Contact frequency /
material pairing \\ \noalign{\smallskip}\hline\noalign{\smallskip}
        
RF-EH & Ambient (Urban) &
\SIrange{0.1}{1.0}{\micro\watt\per\centi\metre\squared} & Distance from source
/
Field strength \\ \noalign{\smallskip}\hline\noalign{\smallskip}

Hybrid (kinetic) & Biomechanical / Airflow & up to
\SI{450}{\micro\watt\per\centi\metre\squared}‡ & Source complementarity \\
\noalign{\smallskip}\hline\noalign{\smallskip}

    \end{tabular}
    \\[5pt]
\small{*Range covers $\Delta T = \SI{3}{\kelvin}$ (system level, 
Micropelt~\cite{Dembowski2011}) to $\Delta T = \SI{20}{\kelvin}$ (laboratory,
active cooling~\cite{Dutt2025}); values were not obtained under the same
conditions.}
\small{†Volumetric normalization: area-based comparability with other
technologies is limited (see Table~\ref{tab_Normierungen}).}
\small{‡Peak value of tri-hybridized system; increase of $\geq
\SI{50}{\percent}$ compared to best single component; PV+TEG hybrids without
normalized area values (see Table~\ref{tab_LeistungsdichtenHybrid}).}
\end{table*}

Figure~\ref{fig_Leistungsdichten} highlights two structural findings at
a glance
that are
central to the subsequent analysis. First, the
technologies
differ not only in their absolute performance but also in the range
of their values: while PV Outdoor and RF-EH have relatively narrow ranges,
where power density varies by around one decade, the
range of thermoelectrics spans more than two orders of magnitude within a
single
technology,
depending on whether it is used in an industrial high-performance context or on
the human
body. This demonstrates that for TEGs and piezoelectric devices, the
application context
is at least
as decisive for the achievable power density as the
choice of material. Second, the figure shows that the power ranges of
adjacent technologies
overlap in several locations. The upper range of the TENG under intense
biomechanical excitation overlaps with the lower range of
industrial piezo harvesters,
and the lower range of the IPV under low-light conditions overlaps with
the wearable TEG range. These overlaps underscore the fact that the
choice of technology in practice cannot be made solely on the basis of maximum
power density but that the availability of the respective
environmental energy source
at the specific location of use must be taken into account.

\subsection{Interim conclusion}
\label{IV.H}

The research findings presented in Sections~\ref{IV.A} to~\ref{IV.G}
constitute the complete empirical data set for
answering research questions
SQ1 to SQ5 in Chapter~\ref{VI}. The following interim conclusion summarizes the
key methodological and substantive findings from Chapter~\ref{IV}
and establishes the link
to the Chapters~\ref{V} and~\ref{VI}, without prejudging their
analysis.

The research initially empirically confirms the standardization problem
described in Section~\ref{II.E} and Chapter~\ref{III}. A cross-technology
comparison of power densities
is robust only if the measurement conditions and normalization basis are
explicitly
stated. This applies particularly to photovoltaics, where
the
PCE alone does not constitute a sufficient comparison criterion, as
it
is always specified relative to the optical input power of the respective light
source.
Similarly, volumetric normalization for piezo harvesters and certain
TENG configurations is physically justified but complicates direct
comparison with
area-normalized technologies. Thus, the normalized comparison basis
consolidated
in
Table~\ref{tab_Leistungsdichten} and
Figure~\ref{fig_Leistungsdichten}
already addresses significant parts of SQ1.

For each technology, a dominant primary parameter can be identified,
the variation of which spans the entire power range investigated:
illuminance for PV, $\Delta T_{\mathrm{eff}}$ for TEG, resonance frequency
for piezo, contact frequency for TENG, and source distance for RF-EH. The
quantitative
analysis is evaluated quantitatively in the discrepancy analysis
(Section~\ref{VI.B}) and in the
answers to the research questions (Section~\ref{VI.F}).

\section{Commercially available energy harvesting applications}
\label{V}

This section bridges the gap between research and the market reality.
While Chapter~\ref{IV} examines the theoretical potential of the technologies,
this section analyses products that are actually available and their
areas of application. It is clear that energy harvesting is already an
integral
part of modern IoT ecosystems, although the level of technological maturity
varies significantly depending on
the transducer principle.

The commercialization of energy harvesting is largely driven by the trend
towards
\enquote{energy-autonomous systems}. As Fraunhofer IIS emphasizes,
energy self-sufficiency is the key enabler for the Internet of Things,
as it enables the scalability of sensor networks without the logistical
hurdles of battery replacement~\cite{Becker2021}.

\subsection{Smart Home and Building Automation}
\label{V.A}

Market penetration 
driven by kinetic and photovoltaic solutions is the most advanced in this
sector. Fully commercialized products with
documented performance data are available for both conversion principles.

\textit{Self-powered wireless switches (kinetic energy harvesters):} The
EnOcean Standard
is the market leader. The ECO 200 electromechanical energy converter
utilizes the
pressure force of a button press (\SIrange{2.7}{3.9}{\newton} at
\SI{1.2}{\milli\metre} stroke) to generate energy via electromagnetic
induction. According to the datasheet, each 
actuation delivers an energy of $\SIrange{120}{210}{\micro\joule}$ at a
voltage of \SI{2}{\volt}, which is sufficient to transmit a complete wireless
telegram
wirelessly~\cite{2026c}.
This principle is purely event-driven. Energy is converted exclusively during
user interactions and no buffer is required.
\textit{IPV sensors:} Manufacturers, such as Epishine, offer printed organic
solar cells that are specifically optimized for low-light conditions.
The LEH3 module (50 x 50 mm) delivered a power density of
\SI{22}{\micro\watt\per\centi\metre\squared} at \SI{500}{\lux} and a total
power of approximately
\SI{550}{\micro\watt}\cite{2026d}.
Owing to the approximately linear dependence of the power density on
illuminance, this value drops to approximately
\SI{8}{\micro\watt\per\centi\metre\squared} at \SI{200}{\lux}
(dimly lit office corridor) and rises to approximately
\SI{44}{\micro\watt\per\centi\metre\squared} at \SI{1000}{\lux} (well-lit
supermarket). The open-circuit voltage typically lies
between 3.4 and \SI{4.0}{\volt}, which ensures direct compatibility with common
PMICs such as the e-peas AEM10941\cite{2026d}.

\textit{Comparison with research values:} At
\SI{22}{\micro\watt\per\centi\metre\squared} at \SI{500}{\lux}, the Epishine
LEH3 confirms the
research values for typical office environments
and simultaneously illustrates the factor-5 gap -- documented in
Section~\ref{IV.A} and
analysed in Section~\ref{VI.B}, from
perovskite laboratory peak values.

\subsection{Industry \& Condition Monitoring}
\label{V.B}

In industry, the focus is on monitoring machinery and plants,
where vibration and waste heat are continuously
and predictably available as operational by-products. This
provides
an
ideal
environment for the
self-powered sensor technology.

\textit{Thermoelectric generators (TEGs) for industrial surfaces:}
Perpetua Power offers, with its Power Pucks$^{\text{TM}}$, a commercially
established solution for pipes, valves and rotating machinery. The system
uses the Seebeck effect to convert the temperature difference
between
a warm industrial surface and ambient air into electrical energy. According
to the manufacturer’s specifications, a Power Puck, with a
temperature gradient of $\Delta T \geq \SI{20}{\kelvin}$, an Emerson
Rosemount \textit{Wireless}HART transmitter (e.g. Rosemount 3051) with
sufficient power for operation,
and at $\Delta T \geq \SI{30}{\kelvin}$ the device can operate the entire
operational lifetime with a \SI{2}{\second} update interval
completely
independent of batteries~\cite{2026e}. This makes Power Pucks
particularly suitable for hard-to-access industrial plants, where a
battery change
would entail considerable costs and safety risks.

A more technically detailed perspective was provided by the Micropelt TE-Power
NODE
evaluation system. It is based on the MPG-D751 chip thermogenerator
(bismuth telluride thin film, 288 thermocouples) and demonstrates that, with a
net temperature gradient of $ \Delta T > \SI{10}{\kelvin}$, sufficient
energy can be provided for the
continuous wireless transmission of 13 bytes per second at
\SI{2.4}{\giga\hertz}~\cite{2026f}.

At the system level, including the housing, heat sink, and thermal
contact resistances, this results in a
power density of
approximately \SIrange{60}{200}{\micro\watt\per\centi\metre\squared},
consistent
with
the
industry values documented in Table~\ref{tab_Leistungsdichten}.

\textit{Vibration-based sensors (electromagnetic):} Products such as VS1
from ReVibe Energy use electromagnetic induction transducers to convert the
kinetic
energy of the rotating machinery into electrical current. A key
advantage over piezoelectric solutions is their broadband
operating characteristic.
VS1 is designed for machine vibrations in the industrial frequency range of
10
to \SI{1000}{\hertz} and, owing to a continuous
power supply, enables
real-time streaming of vibration data with a sampling rate of up to
\SI{16}{\kilo\hertz}~\cite{2026g}. The data sheet specifies a
continuous
output power of \SIrange{1}{5}{\milli\watt} for industrial
machine vibrations without specifying the active transducer area. For
the power density,
a range of \SIrange{100}{500}{\micro\watt\per\centi\metre\squared} is assumed
based on a typical transducer area of
\SIrange{10}{50}{\centi\metre\squared} for
electromagnetic induction transducers in this power class; an
area-normalized manufacturer’s specification is not available. In contrast to
battery-powered systems, which must limit their
transmission intervals based on battery capacity,
EH-based sensors enable continuous condition monitoring under a full load.
This is a decisive advantage of predictive maintenance.

\textit{Comparison with research values:} The Perpetua and
Micropelt systems confirmed the research values at the system level. The
crucial
difference between laboratory and market conditions lies not in the transducer
material, but in the
overall thermal system; housing effects and interface areas
reduce the effective $\Delta T$ at the PTC compared to the nominal
surface gradient by typically \SIrange{30}{60}{\percent}.

\subsection{Logistics \& Retail (Ambient RF)}
\label{V.C}

An emerging field is radio frequency (RF) harvesting, which is primarily
used in inventory tracking and supply chain management.
In this sector, system architecture is crucial. Since
ambient RF power densities ranging from
\SIrange{0.1}{1.0}{\micro\watt\per\centi\metre\squared} (see
Table~\ref{tab_LeistungsdichtenRF}) are structurally low and
cannot be planned, commercially successful products pursue a
consistent strategy of power optimization at the system level.

\textit{Wiliot IoT Pixel (Gen3):} The latest generation of Wiliot
battery-free
IoT sticker sensors represents the most advanced
commercially
available implementation of ambient RF harvesting. The $2.8 x
\SI{4.4}{\centi\metre}$ device integrates a processor, BLE radio transmitter,
environmental sensors, and
RF energy harvesters on a single chip with
dual-band architecture~\cite{2026h}.
The key to functionality in ambient RF lies in reducing
its energy consumption to below \SI{1}{\micro\watt}
on average. The so-called \enquote{wave computing} principle divides all
computational operations into small work packets that are executed only
when sufficient
energy is stored in an internal capacitor. During the waiting time between
packets, the power consumption is in the nanowatt range~\cite{2026h}.
The device can begin the
harvesting process even with input signals as low as \SI{-30}{\dBm},
thereby enabling operation within a radius of
several meters of standard
BLE or Wi-Fi infrastructure elements.

\textit{RF-to-DC converter chips (Powercast PCC114):} At the component level,
the Powercast PCC114 power harvester chip enables the integration of the RF-EH
into any sensor design.
The chip achieves an RF-to-DC conversion efficiency of up to \SI{75}{\percent}
and covers a wide input power range from -17 to \SI{+20}{\dBm},
as well as a frequency range
from \SI{10}{\mega\hertz} to \SI{6}{\giga\hertz}~\cite{2026i}. The
sensitivity limit of \SI{-17}{\dBm}
(corresponding to \SI{20}{\micro\watt}) marks the minimum
ambient signal
from which the system can still generate a usable DC voltage. 
This limit is thus approximately \SI{2.4}{\dB} above the research limit of
\SI{-19.4}{\dBm}
of \SI{-19.4}{\dBm}\cite{Wang2026a},
which illustrates the gap that still exists between research prototypes and
commercially
available chips and directly confirms the discrepancy analysed in
Section~\ref{VI.B}
between laboratory and market values for RF-EH at the component level.
At typical ambient RF field strengths in urban indoor environments
(approximately
\SIrange{0.1}{0.3}{\micro\watt\per\centi\metre\squared} from LTE and Wi-Fi,
corresponding to approximately \SIrange{-25}{-15}{\dBm} on a \SI{50}{$\Omega$}
antenna)
the PCC114 is thus capable of providing direct current from ambient signals for
micro-consumers~\cite{2026i}, \cite{Dembowski2011}.

\textit{Comparison with research values:} The ambient RF power density of
\SIrange{0.1}{1.0}{\micro\watt\per\centi\metre\squared} listed in 
Table~\ref{tab_LeistungsdichtenRF}
reflects the
physically
available energy density in urban environments. Commercially
successful products such as the Wiliot IoT Pixel overcome the resulting
system limitation
not by improving the converter, but through a radical
optimization of the energy requirements of the entire electronics to well below
\SI{1}{\micro\watt}. This
represents a system-level innovation that goes beyond mere
harvester efficiency and defines the fundamental design principles for this
technology category.

\subsection{Wearables \& Medical Technology}
\label{V.D}

This sector represents the most challenging domain for energy harvesting. The
concurrent requirements for minimal size, wearing comfort, mechanical
flexibility, and biocompatible materials are structurally at odds with the
physical prerequisites of high converter efficiency. The research values
documented in
Chapter~\ref{IV}
for body-heat TEGs
(\SIrange{1}{50}{\micro\watt\per\centi\metre\squared}) and biomechanical
piezo harvesters (\SIrange{2.5}{50}{\micro\watt\per\centi\metre\squared})
do indeed indicate the principle of feasibility,
but complete energy self-sufficiency has so far
only been achieved in commercial wearables under highly restricted conditions.
The following
subsection analyses the actual state of commercialization based on
representative products and compares this with the current
research values.

\subsubsection{Thermoelectric wearables – The Matrix PowerWatch as a
case study}
\label{V.D.1}

The best-known commercial product that uses body-heat-based energy
harvesting as its primary energy source is the Matrix PowerWatch series
(Matrix Industries, Menlo Park, USA). The watch utilizes a proprietary
thermoelectric generator (Matrix Gemini TEG), which uses the entire back of the
watch case as the
hot side, and the metal case and bezel as the cold side.
According to the manufacturer, a temperature difference of $\Delta T \geq
\SI{1}{\kelvin}$ between the
skin temperature
and ambient air is sufficient to keep the system active~\cite{2026j}. In the
second generation (PowerWatch 2), an amorphous silicon solar cell in a
ring-shaped arrangement was additionally integrated around
the display to enable GPS, a heart rate sensor, and a color
display~\cite{2026k}.

Thus, the PowerWatch series is the most striking market example of hybrid
TEG-PV harvesting on a wearable device, and at the same time, the most
revealing
case study
of the limitations of this combination of technologies. Real-world usage tests
show that
the device has a daily energy requirement of
approximately \SI{6000}{\micro\watt\hour} under normal everyday conditions,
while
an
active user (11,000
steps, \SI{30}{\minute} of direct sunlight, \SI{60}{\minute} of exercise)
could generate
only approximately \SI{108}{\micro\watt\hour}
from TEG and solar combined
(user test~\cite{Song2019}). This discrepancy of approximately
a factor of 55 clearly illustrates that for a device with a constantly
active color display,
GPS, and a heart rate sensor, the gap in energy self-sufficiency through
body-heat-based harvesting even in combination with PV cannot be bridged
with the current
state of
the art. The scientific value of this
platform lies less in its market performance than in demonstrating
the minimal conditions under which a TEG system can start up reliably and
remain
in
continuous operation.

\subsubsection{Photovoltaic wearables – solar-powered
smartwatches}
\label{V.D.2}

Photovoltaics are more widespread in the wearables market than thermoelectrics,
as
solar cells do not require a temperature difference and deliver significantly
higher power densities
under outdoor lighting conditions. The most commercially successful
example is the Garmin Instinct Solar Series (Garmin Ltd., Olathe, USA). 
Garmin Instinct 2 Solar incorporates a transparent solar charging lens (Power
Glass$^{\text{TM}}$) positioned between the display glass and the
display surface~\cite{2026l}. The manufacturer claims that with
\SI{3}{\hour}
of direct sunlight (\SI{50000}{\lux}) per day, an unlimited
battery life is achieved in smartwatch mode, assuming a calculated
solar output that fully
compensates for the typical standby consumption of
smartwatches (approximately \SIrange{1}{3}{\milli\watt})~\cite{2026l}.

From a power density perspective, smartwatch solar cells deliver, under
\SI{50000}{\lux} conditions (bright summer day), approximately
\SIrange{1}{10}{\milli\watt\per\centi\metre\squared}; given the limited
active solar cell area of a wristwatch case (approximately
\SIrange{2}{4}{\centi\metre\squared}), this corresponds to a total output of
\SIrange{2}{40}{\milli\watt}~\cite{2026m}. This allows the
energy balance to be closed when usage is limited to pure outdoor display
functions. GPS activity, with a typical \SIrange{20}{50}{\milli\watt}
peak demand, on the other hand,
is only feasible with simultaneous sunlight. The indoor PV power densities
($< \SI{44}{\micro\watt\per\centi\metre\squared}$, cf.~\ref{V.A}) are
insufficient for the
direct power supply of a
smartwatch without a buffer. This can delay the self-discharge rate of an
internal battery.
Garmin addressed this with a hybrid energy concept (solar +
lithium-ion battery), which positions solar not as a primary source, but as a
battery life-extending.
supplementary source.

\subsubsection{Kinetic harvesting and medical technology – the state of
commercialisation}
\label{V.D.3}

In the field of biomechanical kinetic harvesters (piezoelectric and
triboelectric) for wearables and medical devices, the level of
commercialization
is significantly lower than that in the preceding segments. Market-ready
products
that utilize piezoelectricity or triboelectricity as the primary energy source
in wearable
consumer products are not currently available (2025/2026)
in significant numbers. This is because of technical and
regulatory
factors, which have been consistently documented in the literature.

On the technical side, the problem of frequency matching is particularly
pronounced in wearable
scenarios: biomechanical movements (walking, breathing,
heartbeat)
lie in the range of \SIrange{0.5}{5}{\hertz} and are stochastic, whereas
piezoelectric harvesters must be operated resonantly at a
specific
natural frequency $\omega_0$ to achieve maximum power density (see
Section~\ref{II.C}).
Flexible PVDF-based harvesters, which are suitable for wearable
integration,
exhibit significant performance deficits in the Hz range compared 
with industrial
PZT ceramics in the kHz range.
In medical technology, the requirement for biocompatibility is an additional
factor:
according to the current state of the
scientific literature, implantable piezoelectric systems for all relevant
application areas
(pacemakers, neural implants, and in-body pressure monitoring)
are exclusively
at the research and prototype stage and have not yet overcome the regulatory
approval hurdles (FDA, CE)~\cite{Kim2025a}.

The most advanced path to market readiness in kinetic wearable segments
is being pursued using triboelectric approaches for textile integration. 
Li et al.~\cite{Li2026}
demonstrated TENG systems with a constant voltage output, which enabled a
simplified rectifier architecture to be integrated 
wearable
textiles. Although these systems are not yet commercially
available, they form the most direct link between the TENG power densities
documented in Table
\ref{tab_LeistungsdichtenTENG}
(\SIrange{5}{450}{\micro\watt\per\centi\metre\squared}) and future
market applications.

\subsubsection{Comparison with research findings}
\label{V.D.4}

An analysis of the market situation in the wearables sector reveals a
structurally
different discrepancy from that found in Sections~\ref{V.A} to~\ref{V.C}.
In
building automation
and industry, the gap between research and market values is primarily explained
by
material maturity and manufacturing costs. The dominant
barrier
in the wearable segment lies in the system architecture, and the combined power
consumption
of modern sensors, displays, and radio modules typically exceeds the physically
available
energy yield from body heat or biomechanical movement under real-world
wearing conditions by one to two orders of magnitude. The wearable TEG values
shown in
Table~\ref{tab_LeistungsdichtenTEG}
of \SIrange{1}{50}{\micro\watt\per\centi\metre\squared} and
the biomechanical piezo values of
\SIrange{2.5}{50}{\micro\watt\per\centi\metre\squared} are, in themselves,
not insufficient. They are sufficient for pure
sensor applications with duty-cycle operations (see Section~\ref{VI.C}).
However, marketable smartwatches with a display, GPS, and continuous sensor
technology have
an
energy requirement that practically rules out a completely battery-free supply
of body heat
or movement, even with optimal system design. Successful market products
(Garmin, Matrix) therefore consistently address this
through hybridization with PV and supplementary storage.

\subsection{Hybridisation as a system strategy – the current state of
commercialisation}
\label{V.E}

The sections thus far paint a consistent picture: no single
energy harvesting technology meets all requirements at the same time.
Indoor PV leads to power density, but is dependent on lighting. TEGs provide
a continuous output but require a temperature gradient. The RF-EH operates
independently of energy sources but remains structurally limited to very low
power densities. The industry’s consistent response to these
individual weaknesses
is hybridization through the simultaneous use of two or more
energy sources in a single system. This section documents the
current manifestations of this
trend in marketable products and platforms.

\subsubsection{Product-level hybridisation -- TEG and PV in
wearables}
\label{V.E.1}

The PowerWatch 2 matrix, already analysed in Section~\ref{V.D}, is the
most direct market example of a purpose-built TEG-PV hybrid architecture. 
Principle
of Complementary Availability. TEG power output independent of
lighting conditions and solar power output under outdoor lighting form the
technical basis
for hybrid wearable designs~\cite{Mirza2021}, \cite{Gurbuz2023}.

\subsubsection{Component-level hybridisation -- dual-source
PMICs}
\label{V.E.2}

The key enabler for cost-effective hybrid electric vehicle (HEV) systems is the
availability of power management ICs (PMICs) capable of managing multiple power
sources
simultaneously. In 
August 2023, the company e-peas (Louvain-la-Neuve, Belgium) announced the
launch of AEM13920, which it claims is the industry’s first PMIC
capable of simultaneously processing two fully independent energy
sources~\cite{2026n}. The chip accepts any combination of PV, TEG, RF harvester
or kineticsources at each of its two
inputs and executes independent MPPT algorithms
(Maximum Power Point Tracking) for both inputs. According to the manufacturer,
the source-to-storage efficiency
exceeds \SI{90}{\percent}, and a cold start
is possible from your 
\SI{275}{\milli\volt} with a minimum input power of
\SI{5}{\micro\watt}~\cite{2026n}.

The significance of this component for the EH market lies not in the chip
itself,
but in the design freedom it affords system developers. An
IoT sensor,
which is powered by IPV during the day and relies on a small TEG or
stored RF harvesting at night, was previously only achievable with complex
multi-chip architectures. The AEM13920 reduces this complexity to
a single-chip solution.

\subsubsection{Platform-level hybridisation – OPV and ultra-low-power
MCU}
\label{V.E.3}

A practical example of the systematic approach to hybrid
EH architectures is demonstrated by the
collaboration
between Dracula Technologies (Valence, France) and STMicroelectronics,
showcased at Embedded World 2024. Based
on Dracula’s LAYER® OPV module and STMicroelectronics’ STM32U0
ultra-low-power microcontroller
from STMicroelectronics, a battery-free lux meter was developed
that operates reliably even at illuminance levels as low as
\SI{5}{\lux}~\cite{2024d}. The system does not require 
a PMIC, as STM32U0 is powered directly by
a capacitor charged by the OPV module. Thus, the
system architecture is reduced to essential. The LAYER®
vault variant
of the OPV module also integrates harvesting and storage (supercapacitor) into
a
single flexible film. This forms a two-in-one solution that
further reduces the system complexity~\cite{2024d}.

This approach illustrates a second form of hybridization that goes beyond
mere source combinations. Integration of harvester and storage
into a single physical component. While conventional hybrid EH systems
increase the
number of components, this integration strategy aims to reduce
the
system complexity. This is a crucial factor for industrial scaling.

\subsubsection{Analysis and Outlook}
\label{V.E.4}

The products and platforms described demonstrate that hybridization
has evolved from a research concept into a real-world market architecture
between 2023 and 2026.
Available component solutions (e-peas AEM13920) and
platform demonstrations (Dracula/ST) are in place. The issue of
market penetration in end products
is, in our own assessment, primarily a question of
the device manufacturers’ system integration experience and unit costs.

\subsection{A comparison of the energy requirements of typical
applications}
\label{V.F}

\begin{figure}[h]
    \centering
\includegraphics[width=0.53\textwidth]
{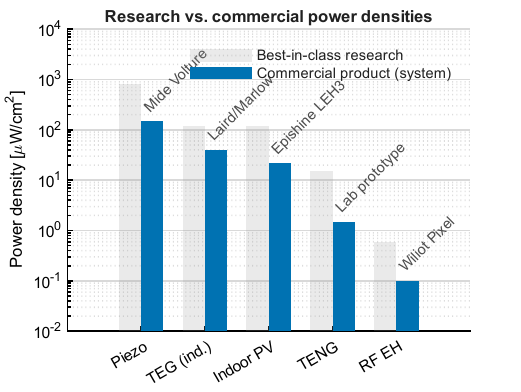}
\caption{Market research comparison. The comparison shows that
market systems (blue) for PV and TEG are typically \SIrange{50}{80}{\percent}
below
laboratory efficiencies; the values for PV refer to \SI{500}{\lux}
(WLED). The labels cite representative market products as benchmarks;
the full product analysis is provided in sections~\ref{V.A}
to~\ref{V.E}.}
    \label{fig_Produkte}
\end{figure}

To assess the performance of real-world EH products, it is necessary to examine
the
energy budget of end devices. Table~\ref{tab_AnwendungenEH}
compares the EH products in terms of energy consumption and 
power density. A graphical analysis of the performance ranges of the
commercial products
compared with the literature values is shown in Figure~\ref{fig_Produkte}.

\begin{table*}[t]
\renewcommand{\arraystretch}{1.2}
\newcolumntype{L}[1]{>{\RaggedRight\arraybackslash}p{#1}}
    \centering
    \caption{Comparison of the energy requirements of different applications}
    \label{tab_AnwendungenEH}
    \begin{tabular}{L{3cm}L{3cm}L{3cm}L{3cm}L{3.2cm}}
        \noalign{\smallskip}\hline\noalign{\smallskip}
\textbf{Application} & \textbf{Protocol} & \textbf{Power consumption (average)}
&
\textbf{EH solution (example)} & \textbf{Typical power density} \\
\noalign{\smallskip}\hline\noalign{\smallskip}

Temperature / humidity logger & BLE, ZigBee & $\sim$
\SIrange{10}{50}{\micro\watt} & Epishine LEH3 (IPV) &
\SI{22}{\micro\watt\per\centi\metre\squared} \@ \SI{500}{\lux} \\
\noalign{\smallskip}\hline\noalign{\smallskip}
        
Wireless switch & EnOcean & $\sim$ \SIrange{120}{210}{\micro\joule} &
EnOcean ECO 200 (kinetic) & \SIrange{120}{210}{\micro\watt} / key press \\
\noalign{\smallskip}\hline\noalign{\smallskip}

Industrial transmitters (pipe/valve) & \textit{Wireless}HART & $\sim$
\SIrange{0.5}{2}{\milli\watt} & Perpetua Power Puck (TEG) & $\sim$
\SIrange{60}{200}{\micro\watt\per\centi\metre\squared} (system)* \\
\noalign{\smallskip}\hline\noalign{\smallskip}
        
Vibration sensor & \textit{Wireless}HART & $\sim$ \SIrange{1}{5}{\milli\watt}
&
ReVibe VS1 (EM induction) & $\sim$
\SIrange{100}{500}{\micro\watt\per\centi\meter\squared} (est.)† \\
\noalign{\smallskip}\hline\noalign{\smallskip}
        
Supply Chain Tag & Ambient IoT (BLE) & $< \SI{1}{\micro\watt}$ & Wiliot IoT
Pixel Gen3 (RF) & \SIrange{0.1}{1.0}{\micro\watt\per\centi\metre\squared}‡ \\
\noalign{\smallskip}\hline\noalign{\smallskip}

Wearable smartwatch (solar) & GPS, BLE, HR & \SIrange{1}{50}{\milli\watt} &
Garmin Instinct 2 Solar &
\SIrange{1000}{10000}{\micro\watt\per\centi\metre\squared}§ \\
\noalign{\smallskip}\hline\noalign{\smallskip}

Wearable smartwatch (TEG+Solar) & GPS, BLE, HR & \SIrange{5}{20}{\milli\watt} &
Matrix PowerWatch 2 & $\sim$
\SIrange{5}{20}{\micro\watt\per\centi\metre\squared} (TEG share, est.) \\
\noalign{\smallskip}\hline\noalign{\smallskip}

Dual-source IoT platform & BLE, Sub-GHz & $\sim$
\SIrange{10}{100}{\micro\watt} & Dracula LAYER + STM32U0 & from \SI{5}{\lux}
Start condition \\ \noalign{\smallskip}\hline\noalign{\smallskip}

    \end{tabular}
	\\[5pt]
\small{*System level including thermal resistance; chip level of up to
\SI{11.5}{\milli\watt\per\centi\metre\squared}.}
\small{†Estimate based on an assumed converter area of
\SIrange{10}{50}{\centi\metre\squared}; no published area data
available -- value not suitable for technology comparison.}
\small{‡Ambient RF power density at the sensor locations.}
\small{§Only under direct sunlight ($\geq \SI{50000}{\lux}$); indoor value
$\sim
\SI{44}{\micro\watt\per\centi\metre\squared}$.}
\end{table*}

In summary, it can be said that energy harvesting has moved beyond the stage
of purely laboratory experiments. Particularly in building automation
(PV/kinetic)
and industrial monitoring (vibration/TEG), EH systems are
economically competitive. The greatest challenge remains the
harmonization of very
low harvest yields with the energy peaks of modern wireless protocols, which
requires
highly specialized power management (PMICs)~\cite{2026n}.

\section{Analysis and discussion}
\label{VI}

In the preceding chapters, the physical principles of the
energy harvesting technologies under consideration are outlined
(Chapter~\ref{II}), the
methodology of the
literature review is described (Chapter~\ref{III}), the
power densities are documented on a technology-specific basis
(Chapter~\ref{IV}),
and
commercially available products are
analyzed (Chapter~\ref{V}). Chapter~\ref{VI} brings together these strands
and
critically evaluates the results.

The chapter pursues three interrelated objectives. First, a
quantitative discrepancy analysis is carried out between the power densities
reported in the literature and
those achievable in real
products
(Sections~\ref{VI.A} to \ref{VI.B}). Second, the system-level
loss mechanisms causing this discrepancy
are modelled (\ref{VI.C}), and the limits to scalability are derived from this
(\ref{VI.E}). Third, a technology-specific suitability matrix
is developed, which serves as
a basis for decision making regarding the selection of the optimal converter
principle
depending on the application scenario (\ref{VI.D}). The results culminate
in a
direct answer to the research question and its sub-questions in
Section~\ref{VI.F}.

The central finding highlighted in this section can be
summarized as follows: None of the EH technologies investigated delivered the
highest usable power density under all
conditions. Instead, the optimal
choice of technology is context-dependent and dominated by environmental
factors,
system-level loss chains and application scenarios. The hybridization
of multiple converter principles represents the most convincing system-level
response to this diversity of requirements.

\subsection{Quantitative discrepancy analysis: Reality Gap}
\label{VI.A}

The analysis was based on the three-level
evaluation model developed in Chapter~\ref{III} (Level 1: theoretical maximum;
Level 2: laboratory value; Level 3: realistic system value). The size of the
gap
between the levels varies considerably depending on the technology, and forms
the
central focus of the analysis in the following sections.

\begin{figure*}
    \centering
\includegraphics[width=\textwidth]
{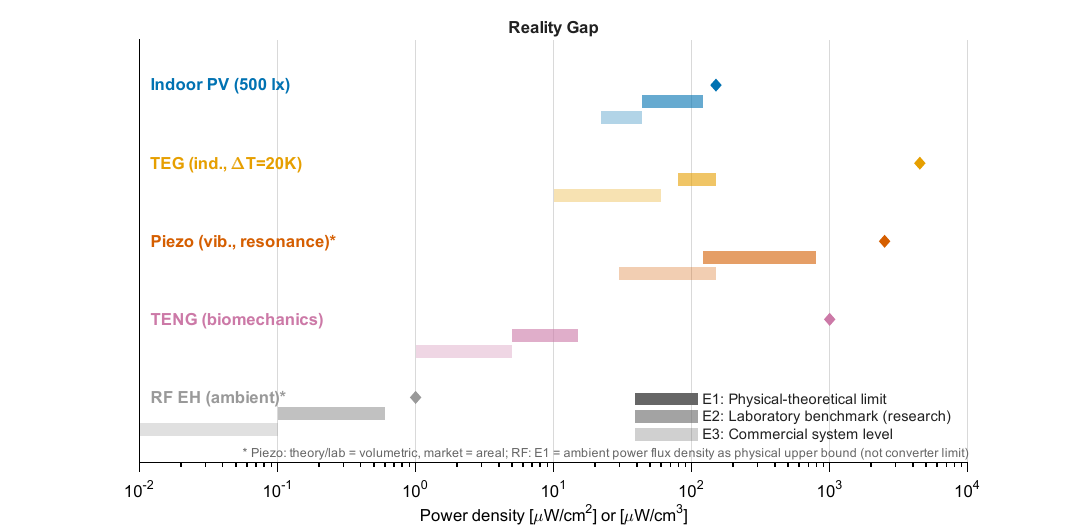}
\caption{Analysis of the reality gap across three levels. The shift from E1 to
E2
quantifies the physical design gap between the fundamental limit and
laboratory reality; the shift from E2 to E3 quantifies the loss of system
efficiency
due to real-world operating conditions during technology transfer into
commercial
products.
No single system bridges all three levels; hybridisation addresses
E2 $\to$ E3 structurally; logarithmic scale}
    \label{fig_LeistungsdichteVergleich}
\end{figure*}

Figure~\ref{fig_LeistungsdichteVergleich} visualises these three levels for
all the technologies examined on a logarithmic scale.
Hybrid systems are deliberately
not shown in Figure~\ref{fig_LeistungsdichteVergleich}, as their power density
is context-dependent, resulting from the sum
of the individual technologies involved, and does not possess any
technology-specific
level-1/2/3 boundaries; their system advantages are quantified in
Section~\ref{VI.D}. The width of the gap between the levels varies
considerably depending on the technology and is the central focus of analysis
in the
following sections.

The diagram reveals a basic pattern common to all technologies:
laboratory values typically reach \SIrange{5}{30}{\percent} of the theoretical
maximum,
while real-world system values are a further 2-10 times lower. The
greatest absolute gap between theory and market performance is found in
industrial TEGs
and piezoelectric harvesters. Structurally, RF-EH exhibits a different 
discrepancy characteristic to all other technologies, since the theoretical
maximum (E1) is already defined by
the physically available ambient power flux density, rather than
by the converter efficiency, and the gap between E1 and E3 is small.
The actual limitation lies not in the reality gap but in the
absolutely low level of all three levels.
These findings form the starting point for the following technology-specific
root cause analysis.

\subsection{Discrepancy analysis: causes of the reality gap}\label{VI.B}

The ‘reality gap’ documented in Figure~\ref{fig_LeistungsdichteVergleich}
is not a random variation, but has clearly
identifiable physical and
system-related causes for each technology. The following analysis links the
fundamental principles derived in
Chapter~\ref{II} with the quantitative
findings of the
literature review and the measured values of the real products from
Chapter~\ref{V}.

\subsubsection{Photovoltaics (indoor PV)}\label{VI.B.1}

The discrepancy between the best laboratory results (up to
$\sim\SI{120}{\micro\watt\per\centi\metre\squared}$ for individual perovskite
cells
at \SI{1000}{\lux}~\cite{Grandhi2025}) and commercially established
products
(typically \SIrange{20}{45}{\micro\watt\per\centi\metre\squared} at
\SIrange{500}{1000}{\lux}) results from two overlapping effects. First,
despite
documented laboratory power densities of up to
\SI{120}{\micro\watt\per\centi\metre\squared}, have not yet been successfully
transferred to commercially reproducible indoor PV modules. Their
long-term stability under the influence of moisture and oxygen, as well as
their
yield at the module scale, are not yet ready for production. Commercially
established amorphous silicon (a-Si) cells and printed organic photovoltaic
(OPV) modules
typically operate at \SI{1000}{\lux} and
\SIrange{22}{44}{\micro\watt\per\centi\metre\squared} (cf.~\ref{IV.A.1}).
A factor of 3–5 below the perovskite laboratory peak value, consistent with the
‘reality gap’ of a factor of 5–6 documented in
Section~\ref{IV.A}. Second,
the spectrum of the light source imposes a crucial limitation: while
laboratory prototypes can be measured under homogeneously illuminated, ideally
aligned
WLED light, commercial modules must compromise on
long-term stability, spectral tolerance, and resistance to soiling.
It is important to note the distinction between the optical
input power density (approximately
\SI{300}{\micro\watt\per\centi\metre\squared}
at
\SI{1000}{\lux}, cf. Section~\ref{II.D.1}) and the
electrically usable output power density, and that the theoretical
Shockley-Queisser limit for indoor spectra ($\approx 50 \%$ efficiency, cf.
Section~\ref{II.D.1})
would allow an electrical upper limit of
$\sim\SI{150}{\micro\watt\per\centi\metre\squared}$ at \SI{1000}{\lux}. It is 
worth noting that laboratory prototypes have not yet been achieved.

\subsubsection{Thermoelectricity (industrial TEG)}\label{VI.B.2}

The key mechanism behind this discrepancy lies in the thermal resistance of the
overall system. In the laboratory, a temperature gradient $\Delta T$
was applied directly to the semiconductor material. In real-world applications,
the housing, heat transfer surfaces, thermal
contact resistances, and coupling to ambient air significantly reduce the
effective $\Delta T_{\mathrm{eff}}$ at the converter compared to the nominal
$\Delta T$ of the heat source. In an industrial plant with a surface
temperature
of \SI{80}{\celsius} and
an ambient temperature of \SI{25}{\celsius} (nominal $\Delta T =
\SI{55}{\kelvin}$), the effective gradient across the TEG chip
may be reduced to \SIrange{10}{20}{\kelvin} -- a reduction in the usable
temperature gradient by \SIrange{64}{82}{\percent}. Because the
TEG power density scales quadratically with $\Delta T$ ($w \propto \Delta
T_{\mathrm{eff}}^2$, cf. Section~\ref{II.D.2}),
this yields
$$\left(\frac{\Delta T_{\mathrm{eff}}}{\Delta T_{\mathrm{nom}}}\right)^2 =
\left(\frac{\SIrange{10}{20}{\kelvin}}{\SI{55}{\kelvin}}\right)^2 \approx
0{.}03{-}0{.}13$$
The usable power thus drops to \textbf{\SIrange{3}{13}{\percent} of the
nominal value}, that is, to less than one-tenth to one-thirtieth of the
value achievable under direct laboratory conditions. This relationship
explains
why even well-designed commercial TEG systems, such as the
Micropelt TE-Power NODE or the Perpetua Power Pucks, structurally fall short of
their laboratory performance figures
under real installation conditions
(see Section~\ref{V.B}).

\subsubsection{Vibrations (piezoelectric and TENG)}\label{VI.B.3}

In the case of kinetic harvesters, frequency dependence is the key
discrepancy factor, with piezoelectric values being normalised on a volumetric
basis
(\si{\micro\watt\per\centi\metre\cubed})
and TENG values on an area basis (\si{\micro\watt\per\centi\metre\squared})
and therefore cannot be directly compared. Highly optimized
laboratory setups are
measured at the resonant frequency of the 
transducer (typically \SIrange{100}{1000}{\hertz}) with a defined sinusoidal
excitation, thereby achieving laboratory values of up to
\SI{800}{\micro\watt\per\centi\metre\cubed}. Real-world
environmental vibrations, however, are broadband, stochastic, and often
low-frequency ($< \SI{50}{\hertz}$). Narrowband piezoelectric harvesters
without active
frequency matching lose up to \SI{90}{\percent} of their laboratory performance
under these conditions.
Marketable values (\SIrange{50}{200}{\micro\watt\per\centi\metre\cubed})
were achieved through compromise designs
with a wider bandwidth, which in turn sacrificed the peak efficiency.
The same applies to TENG systems: laboratory tests demonstrate high-frequency
contact modes
at \SI{25}{\micro\watt\per\centi\metre\squared}, whilst mechanical
everyday movements typically yield \SIrange{1}{5}{\hertz} and thus only
enable \SI{15}{\micro\watt\per\centi\metre\squared}.

\subsubsection{RF Energy Harvesting}\label{VI.B.4}

The most pronounced discrepancy among all the technologies considered arises
from the structural difference between the laboratory and real-world
environment.
Highly sensitive
CMOS rectifiers can operate efficiently in the laboratory at \SI{-20}{\dBm}.
However, the
electromagnetic power flux density actually available in the free field from
environmental sources
(mobile communications, Wi-Fi, etc.) lies in the range of
\SIrange{0.01}{0.1}{\micro\watt\per\centi\metre\squared}, well below the
threshold required for efficient operation,
a value that Dembowski~\cite{Dembowski2011} consolidated from several
independent
field measurements in urban environments and which is consistently confirmed by
more recent
system studies
with documented reception powers of around \SI{-25}{\dBm} for
\SI{50}{\centi\metre\squared} antennas~\cite{Wang2025c}, \cite{2026i}.
Furthermore, theoretical models often assume a directional energy source,
whereas real-world antennas are omnidirectional and
cause massive aperture losses. The theoretical maximum under a
dedicated, directional transmission source in the immediate vicinity can be as
high as
(\SI{50}{\micro\watt\per\centi\metre\squared}), a condition that is by
definition
not met in ambient RF applications and, therefore, cannot be used as an
E1 benchmark
for the ambient scenario.

\subsection{Systematic efficiency analysis and
duty cycle modelling}
\label{VI.C}

The discrepancy analysis at the converter level explains only part of the
reality gap.
The overall system efficiency
$\mathrm{\eta_{\mathrm{tot}}}$, which results from the combination of
partial efficiencies of the power management chain, is crucial for
marketability.

\subsubsection{Quantification of losses in the converter chain}
\label{VI.C.1}

The three main loss mechanisms are impedance matching
($\eta_{\mathrm{MPPT}}$), voltage conversion ($\eta_{\mathrm{conv}}$) and
storage losses ($\eta_{\mathrm{storage}}$).
Under conservative but realistic conditions: $\eta_{\mathrm{MPPT}} =
0.80$, $\eta_{\mathrm{conv}} = 0.75$, $\eta_{\mathrm{storage}} = 0.90$, and
only approximately \SI{54}{\percent} of the energy provided by the harvester
is usable net power for the load. This system-related
chain of losses is
independent of the converter technology and has a multiplicative effect on all
market values analyzed in Section~\ref{VI.B}.

\subsubsection{Power budgeting and duty cycle analysis}
\label{VI.C.2}

The decisive factor for marketability is not the average
harvesting power $P_{\mathrm{avg}}$ alone, but its ratio to the required
peak power $P_{\mathrm{peak}}$ of modern communication protocols. The
relationship between the amount harvested and the usage time is defined by the
duty cycle $D$
as
$$P_{\mathrm{avg}} \cdot T = P_{\mathrm{peak}} \cdot t_{\mathrm{on}} \implies D
= \frac{t_{\mathrm{on}}}{T} = \frac{P_{\mathrm{avg}} \cdot
\eta_{\mathrm{tot}}}{P_{\mathrm{peak}}}$$
For an autonomous sensor with a PTC on the body ($P_{\mathrm{avg}} =
\SI{60}{\micro\watt}$, corresponding to $\sim
\SI{20}{\micro\watt\per\centi\metre\squared}$ for
\SI{3}{\centi\metre\squared} converter area and $\Delta T_{\mathrm{eff}}
\approx
\SIrange{2}{3}{\kelvin}$, see Table~\ref{tab_LeistungsdichtenTEG}, after
converter losses
$P_{\mathrm{net}} \approx \SI{32}{\micro\watt}$) and 
BLE transmission with $P_{\mathrm{peak}} = \SI{30}{\milli\watt}$ for
$t_{\mathrm{on}} = \SI{10}{\milli\second}$, which results in $D \approx
\SI{0.107}{\percent}$. This implies that the sensor can send a data packet
approximately
every 9.3 seconds.

As a second example, consider an indoor PV harvester: an
Epishine LEH3 module with an active area of \SI{5}{\centi\metre\squared}
delivers
an average gross power output of
$P_{\mathrm{avg}} = \SI{22}{\micro\watt\per\centi\metre\squared} \cdot
\SI{5}{\centi\metre\squared} = \SI{110}{\micro\watt}$ at \SI{500}{\lux}. After
the
system-level loss chain ($\eta_{\mathrm{tot}} \approx
\SI{54}{\percent}$),
$P_{\mathrm{net}} \approx \SI{59}{\micro\watt}$ was available. For a
BLE advertising transmission with $P_{\mathrm{peak}} = \SI{15}{\milli\watt}$
and
$t_{\mathrm{on}} = \SI{5}{\milli\second}$, this results in
$$D = (\SI{59}{\micro\watt} \cdot \SI{1}{\second}) / (\SI{15}{\milli\watt})
\approx \SI{0.39}{\percent}$$
Therefore, the sensor can theoretically send a complete
data packet every $\sim 1.3$ seconds, which, under constant office lighting,
enables
continuous operation without a battery.
This experimentally confirms the findings of Yufenyuy et
al.~\cite{Yufenyuy2026} documented in Section~\ref{IV.A}: Indoor PV enables
\SIrange{500}{1000}{\lux}
continuous, battery-free BLE data transmission.

A third, contrasting example is an ambient RF harvester: with
a typical urban power flux density of
\SI{0.5}{\micro\watt\per\centi\metre\squared} and an
omnidirectional antenna area of \SI{10}{\centi\metre\squared}, this gives
$P_{\mathrm{avg}} = \SI{5}{\micro\watt}$, and after converter losses
$P_{\mathrm{net}} \approx \SI{2.7}{\micro\watt}$.
For the same BLE transmission ($P_{\mathrm{peak}} = \SI{15}{\milli\watt}$,
$t_{\mathrm{on}} = \SI{5}{\milli\second}$) we have:
$$D = (\SI{2.7}{\micro\watt} \cdot \SI{1}{\second}) / (\SI{15}{\milli\watt})
\approx \SI{0.018}{\percent}$$
This corresponded to a maximum transmission interval of approximately
\SI{28}{\second}.
For
simple
asset tracking tags using LoRaWAN ($P_{\mathrm{peak}} \approx
\SI{25}{\milli\watt}$,
$t_{\mathrm{on}} \approx \SI{20}{\milli\second}$ per transmission every
\SI{15}{\minute}, average power requirement $\approx \SI{0.56}{\micro\watt}
<
\SI{1}{\micro\watt}$), the
required harvesting power, on the other hand, lies below the 
available RF density, which explains the battery-free operation of the Wiliot
IoT Pixel
Gen3~\cite{2026h} in terms of system design: it is not
greater harvester efficiency, but the radical reduction of self-consumption
to below \SI{1}{\micro\watt} that is the key to the market viability of this
technology category.

These calculations demonstrate that the power densities presented in
Chapter~\ref{IV}
in the \si{\micro\watt} range are entirely
sufficient for modern low-duty-cycle IoT applications, provided that the system
continuously stores energy via supercapacitors or thin-film batteries. The
discrepancy with products from Chapter~\ref{V} is often not due to
insufficient harvested energy but to the challenge of keeping the quiescent
current
of the PMIC sufficiently low.

Table~\ref{tab_AnwendungenEH} places the calculations in the context of the
market products presented in
Chapter~\ref{V} and illustrates that the
harvesters represent an energetically viable solution in all
scenarios considered, provided
the PMIC’s quiescent current remains below the average harvesting power.

\subsubsection{The impact of the \enquote{cold start} problem}\label{VI.C.3}

One aspect that is systematically underestimated is the minimum start-up power.
A
system with an RF or TEG harvester requires an initial amount of energy simply
to
start the PMIC. If the ambient energy falls below this
threshold, the efficiency effectively remains at \SI{0}{\percent}, even if
the harvester
is, in principle, active. Many concepts that work in the laboratory fail in 
\enquote{dark-start} scenarios in real-world applications due to this
mechanism, which
is
rarely explicitly mentioned as a limitation in laboratory documentation.

\subsection{Technological comparison using a suitability matrix}\label{VI.D}

Building on the discrepancy analysis~\ref{VI.B} and the
efficiency model in Section~\ref{VI.C}, this section first evaluates the
circuit-level implementation
of hybrid systems (Section~\ref{VI.D.1}), before a comparative
technology assessment is carried out using the suitability matrix
(\ref{VI.D.2} to~\ref{VI.D.3}).

\subsubsection{Hybrid architectures as a systems engineering response to
physical complementarity}

The physical complementarity developed in Section~\ref{II.D.6} forms
the basis for the circuit design of hybrid EH systems.
In practice, three basic architectures can be distinguished, which
allow for different trade-offs between cost, MPPT quality and system
availability
(see Figure~\ref{fig_HybridEH}, right; the
complementarity matrix on the left is physically justified in
Section~\ref{II.D.6}).

\textit{Architecture A -- Shared PMIC:} Both harvesters feed a
single power management IC. This solution is circuit-economical and
minimizes
system complexity but forces an MPPT compromise, as the shared
controller cannot simultaneously maintain the optimal operating point of both
sources.

\textit{Architecture B -- Independent PMICs, shared storage:} Each
harvester mechanism is assigned its own PMIC with a dedicated MPPT algorithm;
the conditioned outputs converge at shared energy storage.
This architecture maximizes the extractable power per source at
the cost of increased circuit complexity and higher
total quiescent current.

\textit{Architecture C -- Primary-backup:} The secondary source is
activated only
when the primary source falls below a defined energy threshold.
This maximizes system availability with minimal self-consumption of the
control logic but requires that the primary source be
sufficient under normal conditions.

The core technical challenge for all three architectures lies in
the differing electrical output characteristics of the combined
harvesters; 
different voltage levels, impedances, and power profiles require
input stages tailored to each source, which increases the overall circuit
complexity compared with
single-harvester systems. Available platform PMICs, such as the e-peas
AEM13920~\cite{2026n}, already reduce this complexity to
the level of a single-chip solution, thereby enabling Architecture B without
proprietary multi-chip implementation. The following suitability analysis
assesses
which architecture is suitable for the application.

\subsubsection{Comparative analysis of performance
characteristics}
\label{VI.D.1}

The following Table~\ref{tab_LeistungsdichtenBezug} compares the technologies
on the basis of their realistic power density, their primary dependency,
their scalability and their level of market readiness. This illustrates
that indoor PV offers the highest power density
under favorable lighting conditions 
but is the only technology subject to binary availability. TEGs offer
extreme reliability in industrial environments, but are dependent on a
stable heat source.

\begin{table*}[htbp]
\renewcommand{\arraystretch}{1.2}
\newcolumntype{L}[1]{>{\RaggedRight\arraybackslash}p{#1}}
    \centering
\caption{Comparison of technologies in terms of their energy density and
reliability}
    \label{tab_LeistungsdichtenBezug}
    \begin{tabular}{L{3cm}L{3cm}L{3.3cm}L{3cm}L{3cm}}
        \noalign{\smallskip}\hline\noalign{\smallskip}
\textbf{Technology} & \textbf{Realistic power density} & \textbf{Primary
dependency} & \textbf{Scalability} & \textbf{Market readiness} \\
\noalign{\smallskip}\hline\noalign{\smallskip}

Indoor PV & \SIrange{20}{100}{\micro\watt\per\centi\metre\squared} &
Illuminance / Spectrum & Very high & Market-leading \\
\noalign{\smallskip}\hline\noalign{\smallskip}

TEG & \SIrange{10}{60}{\micro\watt\per\centi\metre\squared} & Temperature
gradient
($\Delta T$) & Moderate (installation space) & Established (industry) \\
\noalign{\smallskip}\hline\noalign{\smallskip}

Piezo & \SIrange{50}{800}{\micro\watt\per\centi\metre\cubed}* &
Vibration frequency / amplitude & Low (resonance) & Niche applications \\
\noalign{\smallskip}\hline\noalign{\smallskip}

TENG & \SIrange{5}{15}{\micro\watt\per\centi\metre\squared} & Mechanical
frequency & High (flexibility) & Prototype stage \\
\noalign{\smallskip}\hline\noalign{\smallskip}

RF-EH & $\SI{<1}{\micro\watt\per\centi\metre\squared}$ & Distance from source
& Low (aperture) & Special applications \\
\noalign{\smallskip}\hline\noalign{\smallskip}

    \end{tabular}
    \\[5pt]
\small{*Volumetric standardisation: limited comparability on a per-unit area
basis with other
technologies (see Table~\ref{tab_Normierungen}).}
\end{table*}

\subsubsection{Suitability matrix for target systems}
\label{VI.D.2}

The suitability matrix below is based on the performance data compiled in
Chapters~\ref{IV}
and~\ref{V}. It should be
explicitly noted here that these data, as methodologically justified in
Section~\ref{II.E.2}, and in the interim conclusion in Section~\ref{IV.H},
do not represent strictly standardized metrics, but rather representative
estimates under technology-specific measurement conditions.
Matrix evaluation is therefore of a qualitative, indicative nature. It is
designed as
a structured decision-making aid and not as
a quantitative ranking with statistical validity.

\begin{figure*}
    \centering
    \includegraphics[width=\textwidth]{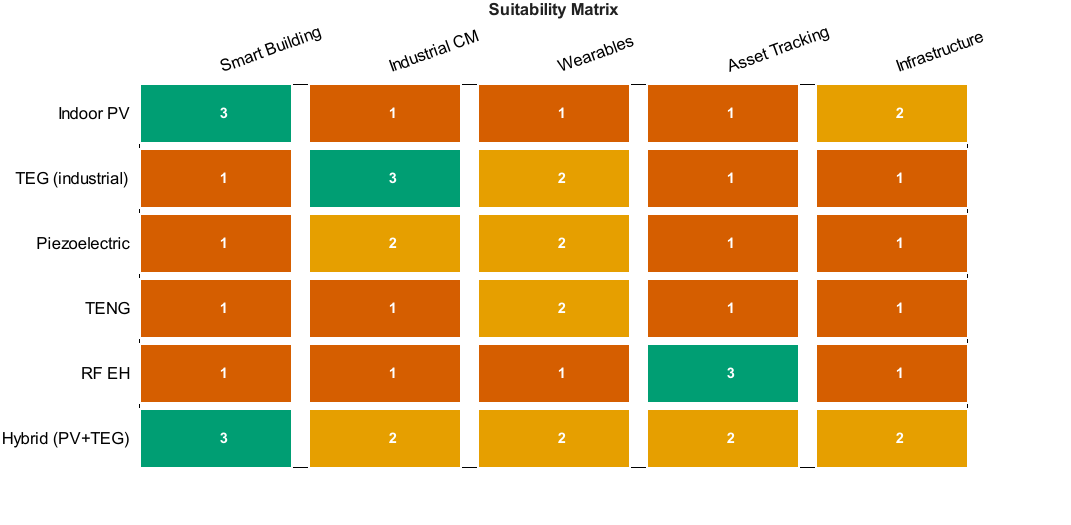}
\caption{Technology-specific suitability matrix for six
EH application scenarios. The matrix identifies IPV and TEG as the primary
enablers for
stationary systems, whilst kinetic converters are ideally suited
for wearables.}
    \label{fig_Eignungsmatrix}
\end{figure*}

Figure~\ref{fig_Eignungsmatrix} translates the qualitative
technology comparison into a quantitative suitability matrix, which links
the five
core application scenarios with the six
technologies under consideration. The assessment is based on the criteria of
power density under scenario-typical conditions, the availability profile
of the energy source, technological maturity, and system integration
complexity.
The assessment (1=low to 3=high) was based on the synthesis of
power density, temporal availability of the energy source, and technological
market maturity.

The different application areas are assessed as follows:
\begin{itemize}
\item \textit{Smart Building (IoT):} Here, IPV achieves top marks (3) because
modern buildings provide a reliable energy source through LED lighting
and highly efficient perovskite cells (see Section~\ref{V.A}) are easy
to integrate. RF-EH is classified as a supplementary option (1) because of its
low
power density.
\item \textit{Industrial Monitoring:} In scenario, the TEG dominates
with the highest rating (3). The continuously available waste heat from
machines, pumps, and piping enables reliable,
light-independent operation with stable temperature gradients.
Piezoelectric harvesters receive a medium rating (2). While
kHz vibrations close to the resonance frequency enable high power densities
in the laboratory, real-world industrial vibrations are often broadband and
stochastic. Without active frequency matching, narrowband
resonance harvesters lose up to \SI{90}{\percent} of their laboratory
performance (see 
Section~\ref{VI.B.3}), ruling out unrestricted suitability.
\item \textit{Wearables:} This segment imposes the highest mechanical and
geometric demand. Owing to body shading
and lack of controlled illumination in mobile scenarios, photovoltaics are
unsuitable as the sole
energy source (1). Piezoelectric harvesters receive an average
rating (2): although biomechanical harvesters with
\SIrange{2.5}{50}{\micro\watt\per\centi\metre\squared} achieve the highest
area-specific power densities among
kinetic converters in the wearable context, two
structural factors limit their suitability. The strong frequency dependence,
due to
which real
biomechanical excitation outside the resonance leads to power losses of up to
\SI{90}{\percent} (see Section~\ref{VI.B.3}), as well as the current 
lack of commercially viable proof of concept in the wearable segment (see
Section~\ref{V.D.3}). TENGs (2) benefit from high geometric
flexibility for
irregular movements, but are still predominantly at the
prototype stage. TEGs receive an average rating (2): thermal
coupling to the human body enables continuous 
operation but is limited to low power densities owing to the low effective
temperature gradient ($\Delta
T_{\mathrm{eff}} \approx \SIrange{1}{3}{\kelvin}$). TENGs (2) benefit from high
geometric flexibility for
irregular movements, but are still predominantly at the
prototype stage.
\end{itemize}

\subsubsection{Conclusion of the technological comparison: a trend towards
hybridization}
\label{VI.D.3}

The suitability matrix quantitatively confirms what the system-level analysis
already
implies: no single technology provides optimal coverage for more than two
scenarios.
This leads to a clear recommendation for hybridization. The combination of IPV
and TEG simultaneously addresses both light-dependent and temperature-dependent
environments and significantly increases the system availability. Dual-source
PMICs, 
such as
e-peas AEM13920, provide the necessary system architecture without
a proportional increase in cost. The latest research (Yu et al. 2025,
Zhao et al. 2026) shows that hybrid harvesters can achieve
performance increases of over \SI{50}{\percent}
compared to the
best
individual technology in each case~\cite{Zhao2026}, \cite{Yu2025}.

IPV and industrial TEGs are viable and commercially proven for their respective
environmental
classes. Piezoelectric harvesters
cover a niche for monitoring industrial conditions. TENGs and $\mu$TEGs
require further development steps towards commercial
reproducibility. The largest common research gap lies not in
further increasing the absolute laboratory power densities, but in
reducing the quiescent current of PMICs to below \SI{1}{\micro\watt}.

\subsection{Critical assessment: Limits of scalability}\label{VI.E}

A quantitative increase in the area covered by harvesters rarely leads to a
proportional increase in the performance. Physical- and system-level
feedback loops
limit scalability. This finding is of practical relevance
to the design
of energy-autonomous systems.

\subsubsection{Fundamental physical barriers}
\label{VI.E.1}

The Shockley-Queisser limit (approximately 33 per cent) for
single-junction solar cells cannot be thermodynamically overcome. An
increase in the PV area
increases the absolute power output linearly but not the efficiency. The
Carnot efficiency of TEGs is inextricably linked to the
temperature difference: At $\Delta T = \SI{5}{\kelvin}$, $\eta_\mathrm{C}
\approx
\SI{1.7}{\percent}$, whereas real materials ($\mathrm{zT} < 1$) at $\Delta T
= \SI{5}{\kelvin}$
often achieve only a fraction of the Carnot efficiency of $\eta_\mathrm{C}
\approx
\SI{1.7}{\percent}$. The physical
limitation, not the surface area, was the limiting factor.

\subsubsection{The scaling paradox}
\label{VI.E.2}

Increasing the surface area results in opposing effects. A larger PV surface
area
increases the likelihood of material defects, which act as parasitic
resistance ($R_{\mathrm{sh}}$). A larger TEG required a 
proportionally larger heat sink. If only the converter is scaled up,
the internal temperature gradient collapses because the waste heat cannot be
dissipated
quickly enough. Larger masses in piezoelectric harvesting increase the
mechanical inertia and shift the resonance frequency to ranges with
lower ambient energy. The power density
(\si{\watt\per\centi\metre\squared}) decreases
as the area increases.

\subsubsection{Space efficiency and wearable integration}
\label{VI.E.3}

In target systems, particularly wearables, space is the most precious
resource. Doubling the harvester area directly competes with the
battery capacity or wearing comfort. The principle for system optimization is
therefore not \enquote{maximum area} but \enquote {minimum
harvester area for a
given duty cycle}. This represents a paradigm that should steer research in
the coming years more towards power density per volume and system integration
than towards
absolute laboratory records. Specific development recommendations are
presented in Section~\ref{VII.C}.

\subsection{Answering the research question}
\label{VI.F}

The research question formulated in Section~\ref{I.D} and its sub-questions
are answered directly below on the basis of the findings presented in this
section.
\textit{Research question:} Which energy harvesting technologies deliver
the highest usable power densities under realistic environmental conditions,
and
how
do these technologies differ in terms of efficiency,
material properties, and typical areas of application?

The research question cannot be answered by a single technology, as the ranking
of usable power density depends directly on
environmental conditions. Under the conditions most relevant to IoT
applications, the evaluation of the literature reviewed
(Chapter~\ref{IV})
and the discrepancy analysis carried out in Section~\ref{VI.B} yield the
following
picture:

Indoor photovoltaics achieve, at moderate illuminance levels
(\SIrange{200}{1000}{\lux}) with
\SIrange{20}{100}{\micro\watt\per\centi\metre\squared}
of all the technologies examined,
and is the option with the highest power density for stationary, illuminated
indoor applications. Thermoelectric
generators offer, in industrial environments with stable
temperature gradients ($\Delta T \geq \SI{10}{\kelvin}$) of
\SIrange{10}{60}{\micro\watt\per\centi\metre\squared} a
reliable, continuous power supply that is independent of
illumination conditions. Under
mechanical
vibrations in the resonant case, piezoelectric harvesters achieve volumetric
power
densities
of
\SIrange{50}{800}{\micro\watt\per\centi\metre\cubed} and thus outperforming all
other technologies in specific
resonance scenarios, but are highly frequency-dependent. Triboelectricity and
RF energy harvesting deliver, under realistic environmental conditions,
\SIrange{1}{15}{\micro\watt\per\centi\metre\squared} and
\SI{1}{\micro\watt\per\centi\metre\squared} respectively, the lowest usable
power densities in steady-state operations.

In terms of technological and commercial maturity, IPV and
industrial TEGs are the only technologies that are widely used in marketable
products (see Chapter~\ref{V}).
Piezoelectric harvesters cover a niche for monitoring industrial conditions.
TENGs, RF harvesting, and $\mu$TEGs are
still predominantly at the prototype stage or in the early market phases.

In terms of efficiency, material properties, and areas of application, the
technologies differ as follows. IPV is limited by the
Shockley-Queisser limit
($\approx \SI{33}{\percent}$ theoretically, $\approx
\SIrange{10}{20}{\percent}$
realistically for a-Si under artificial light) and binary availability (light
on/off).
TEGs are thermodynamically limited by their Carnot efficiency. At $\Delta T
= \SI{5}{\kelvin}$, $\mathrm{\eta_\mathrm{C}} \approx \SI{1.7}\percent$,
real-world systems
often achieve less than
\SI{0.1}{\percent} owing to material losses ($\mathrm{zT} < 1$), which limits
the absolute power output despite the high reliability. Piezoelectric and
triboelectric systems are not subject to a thermodynamic efficiency limit in
the same
sense, but are limited by mechanical damping, impedance matching and
material fatigue. RF harvesting is structurally limited by the isotropic
radiation characteristics and a quadratic decline in power with distance.

\subsubsection{SQ1: Power densities and standardisation}\label{VI.F.1}

The literature values tabulated in Chapter~\ref{IV} show a significant
range, which depends heavily on the measurement conditions.
Table~\ref{tab_Leistungsdichten} summarizes the representative
values. A direct comparison (see Section~\ref{VI.B}) demonstrates that
the maximum values reported in the literature, particularly for
perovskite solar cells ($\sim\SI{120}{\micro\watt\per\centi\metre\squared}$),
high-quality piezo (\SI{800}{\micro\watt\per\centi\metre\cubed}) and TENG
($> \SI{10}{\micro\watt\per\centi\metre\squared}$), are achieved under
ideal
laboratory conditions and are regularly
one to two orders of magnitude lower under real-world conditions.

\subsubsection{SQ2: Discrepancy between laboratory and market
values}\label{VI.F.2}

The discrepancy analysis carried out in Section~\ref{VI.B} shows that the
maximum values reported in the primary literature overestimate the
realistically achievable system power across all technologies by \textbf{one to
two orders of magnitude}. The causes
are technology-specific and stem from the physical
conversion principles.

In the case of \textbf{IPV}, the reality gap lies primarily in the lack of
long-term stability of highly efficient individual perovskite cells as well as
in the
difference between an ideally illuminated laboratory setup and real diffuse
room light. The commercial system value
(\SIrange{22}{44}{\micro\watt\centi\metre\squared}) corresponds to
approximately
\SIrange{18}{37}{\percent} of the documented laboratory peak value ($\sim
\SI{120}{\micro\watt\per\centi\metre\squared}$).

For \textbf{industrial TEGs}, the thermal contact resistance between
the heat source, housing, and semiconductor material is the determining
factor: a nominal $\Delta T$ of \SI{55}{\kelvin} (industrial surface
\SI{80}{\celsius}, ambient \SI{25}{\celsius}) is reduced
at the TEG chip to \SIrange{10}{20}{\kelvin}, which, owing to the quadratic
$\Delta T$ dependence, corresponds to a power reduction of
\SIrange{3}{13}{\percent} of the nominal value (cf.
Section~\ref{VI.B.2}).

For \textbf{piezoelectric and triboelectric} devices, the frequency dependence
is the
dominant factor causing discrepancies; under real-world broadband
environmental vibrations, narrowband resonant harvesters without active
frequency matching lose up to \SI{90}{\percent} of their laboratory
performance.

In the case of \textbf{RF-EH}, the discrepancy exceeds that of all other
technologies: The
ambient market value of \SIrange{0.1}{1.0}{\micro\watt\per\centi\metre\squared}
corresponds to less than \SI{2}{\percent} of the theoretical maximum, as real
ambient fields are structurally below the efficiency threshold of the
rectifier circuits and omnidirectional antennas cause significant
aperture losses.

\subsubsection{SQ3: Influence of environmental factors}\label{VI.F.3}

For IPV, illuminance is the dominant factor. The power density
scales almost linearly with the lux value, although the spectrum of the light
source
(WLED vs. fluorescent tube) also influences material absorption. For
TEGs, the effective temperature gradient at the converter is crucial.
The thermal
resistance at the interfaces within the housing and to the environment
significantly reduces the usable
$\Delta T$ compared to the nominal value. For piezoelectric and
triboelectric devices,
matching the mechanical excitation frequency with the resonant frequency of
the
converter is the most critical parameter. Deviations lead to a
decrease in power
by a factor of 10 or more. For RF harvesting, the distance to the transmission
source
is the determining environmental factor, owing to the quadratic drop in power.

\subsubsection{SQ4: Suitability for use}\label{VI.F.4}

Figure~\ref{fig_Eignungsmatrix} (Section~\ref{VI.D}) systematically documents
the
suitability matrix. The key classifications are as follows: IPV for
stationary IoT sensor nodes in office
and building environments, TEG for industrial condition monitoring of thermally
active machinery and pipework, Piezo for vibration-prone
industrial plants
with a defined operating frequency, TENG for textiles and flexible wearables
with
low-frequency mechanical excitation, and hybrid solutions (PV+TEG, Piezo+TENG)
for applications with variable or difficult-to-predict environmental
conditions.

\subsubsection{SQ5: Future trends}\label{VI.F.5}

Three lines of development show the greatest potential for increasing usable
power densities: (i) nanostructured materials in perovskite PV and TENG,
which gradually translate laboratory efficiencies into commercially
reproducible designs;
(ii) dual-source PMICs (e.g. e-peas AEM13920), which
reduce the
loss chain through parallel multi-source management; and (iii) ambient
backscatter and, according to current development forecasts, 6G-based networks,
which structurally generate higher RF field densities while simultaneously
reducing the power requirements of the sensor systems.

In summary, universally superior technology cannot answer the research
question.
The
highest
usable
power density is determined by the dominant ambient energy source at
the deployment site. For most relevant IoT application scenarios,
IPV represents a single technology with the highest power density. In
environments without
sufficient lighting, thermoelectricity plays this role and provides a
stable temperature gradient. The most robust and
future-proof solution in terms of system engineering is the hybridization of
complementary
conversion principles,
as it maximizes the available harvestable energy and reduces the dependence on
individual
environmental parameters.

\section{Conclusion and outlook}
\label{VII}

This study systematically examined various aspects of energy harvesting 
from the fundamental physical principles of
converter technologies
through a structured literature review with quantitative
power density documentation, market analysis, and a
critical evaluation.
This conclusion summarizes the key findings, identifies the limitations of tis
study, and derives concrete recommendations for research and development.

\subsection{Summary of the key findings}
\label{VII.A}

The results of this study can be summarized as three overarching findings
that go beyond the consideration of individual technologies.

\textit{Finding 1:} The reality gap is structural and non-random. The analysis
consistently shows that published laboratory values overestimate usable
system output
by one to two orders of magnitude. For indoor photovoltaics,
the commercial system value
(\SIrange{22}{44}{\micro\watt\per\centi\metre\squared}) is approximately
\SIrange{18}{37}{\percent} of the documented
peak laboratory value (up to \SI{120}{\micro\watt\per\centi\metre\squared} for
single perovskite cells~\cite{Grandhi2025}). Commercial
perovskite mini-modules
(\SI{97.5}{\micro\watt\per\centi\metre\squared}~\cite{Decitre2025}) are
already significantly closer to the
laboratory peak value
($\sim \SI{120}{\micro\watt\per\centi\metre\squared}$) than conventional
a-Si/OPV products, thereby signalling an advanced, but
not yet completed, technology transfer. This discrepancy is not
primarily attributable to inadequate product development
but rather to fundamental differences between idealized laboratory conditions
and real-world application scenarios: broadband rather than narrowband
excitation,
thermal contact resistances rather than direct material gradients, and
omnidirectional rather than directional radiation. This insight is
methodologically
relevant: performance data from the primary literature cannot be used as system
specifications without specifying
measurement conditions.

\textit{Finding 2:} No universal technology, but clear contextual logic.
The research question regarding technology with the highest usable
power density cannot be answered in a context-free manner. Indoor photovoltaics
dominate illuminated indoor spaces, industrial TEGs in thermally
active production environments, and piezoelectric harvesters in
frequency-defined machine vibrations. Thus, the choice of the optimal
converter principle
follows a clear contextual logic: what is decisive is not the theoretical
maximum power density, but the availability, continuity, and
intensity of the dominant form of ambient energy at a specific location of
use.

\textit{Finding 3:} The system-level loss chain, and not the converter, is
the limiting factor. The efficiency analysis shows that with a
conservative design of the power management chain (MPPT, voltage conversion,
and
storage), only approximately \SI{54}{\percent} of the energy provided by the
harvester
is available as net power. Therefore, for market viability,
the quiescent current of the power management IC is often more
significant
than an additional percentage point of converter efficiency. This has
shifted the
focus of future development from materials research towards
system architecture and power electronics.

\subsection{Limitations of the study}\label{VII.B}

The validity of the results was limited by methodological choices,
which are explained in detail below.

\textit{Comparability of literature values:} A key problem in
systematic research is the lack of standardization of measurement conditions
in the primary literature. Power densities are sometimes given as surface area
values and sometimes as
volume values, with varying excitation intensities
and without a uniform definition of the system boundaries. The values
summarized
in
Table~\ref{tab_LeistungsdichtenBezug} therefore represent
representative
estimates and not strictly comparable measured quantities. Meta-analytical
standardization based on uniform test conditions,
which is also increasingly discussed in the literature, was not possible within
the scope of this
work.

\textit{Timeliness of market data:} The analysis of commercially available
products
(Chapter~\ref{V}) is based on the status of available data sheets and
published
system studies at the time of research. The energy harvesting market,
particularly in the field of PMIC integration and perovskite PV, is developing
at a pace that causes quantitative
product comparisons to quickly become obsolete.

\textit{No experimental validation:} The study was designed as a systematic
literature and market study, and no independent experimental
measurements were carried out. The duty cycle modelling and
efficiency chain calculation are based on manufacturer specifications and
literature values,
and not on data collected by the authors. The experimental validation of a
real prototype system is a useful extension.

\textit{Heterogeneity of standardization in primary sources:} Despite the
standardization conventions defined in
Chapter~\ref{III}, complete
standardization
of the extracted power densities was not possible in all cases, as some
of the primary sources had incompletely documented measurement conditions or
reported values in
incompatible units. Therefore, the values shown in the tables
represent well-founded estimates for the individual cases.

\subsection{Recommendations and outlook}\label{VII.C}

The findings of this study provide a basis for practical
recommendations and scientific research priorities.

\textit{System development:} The first design decision when
developing energy-autonomous systems should be, prior to selecting the
converter technology,
an analysis of the dominant ambient energy source at the deployment site. For
most stationary IoT applications in buildings,
indoor photovoltaics is a technically and economically validated starting
point.
For mobile or industrial applications without reliable lighting,
the combination of a TEG or kinetic harvester with a
dual-source PMIC is recommended. The system design should be consistently
derived from the duty cycle
of the target application backward to the required harvesting power, and not
forward from the harvester specification.

Despite documented progress, structural barriers remain
in the widespread market adoption of energy harvesting: the stochastic
variability of available ambient energy, the physically imposed limits
on miniaturization without loss of efficiency (see Section~\ref{VI.E}),
and the system-level cold-start problem (see Section~\ref{VI.C}).
Recent research publications from to 2024–2026 address
these barriers along four specific lines of development.

First, the development of broadband
kinetic harvesters and structurally integrated electronics is the
most
urgent
challenge for wearable and industrial applications. TENG systems
with
phase-shifted electrode architectures enable an approximately
constant voltage output, thereby significantly simplifying the downstream
rectifier stage~\cite{Li2026}. Printed organic
PV modules and origami TEGs also allow integration into clothing
and uneven surfaces, shifting the system boundary from
discrete modules towards structurally integrated EH components.
Piezoelectric transducers with an adaptive resonance frequency that
dynamically tune their maximum power output to changing excitation frequencies 
remain a key focus for industrial condition monitoring.

Second, dual-source PMICs and the zero-power IoT at the system level offer the
greatest
short-term market penetration potential. Platform PMICs,
such as the e-peas AEM13920~\cite{2026n},
enable simultaneous management of two independent
harvesting mechanisms with minimal self-consumption within a single chip.
Zero-power IoT concepts, in which sensors utilize existing
RF signals not only for energy harvesting but also for communication via
backscatter, can reduce the system’s internal power consumption
to such an extent that even the lowest RF power densities are sufficient for
continuous operation~\cite{2024d}.

Third, there is still a lack of a methodologically standardized,
scientifically
accepted test procedure for EH power densities that is comparable to the
Standard
Test Conditions (STC) of the photovoltaic industry. Such standardization would
fundamentally improve the comparability of research results
and accelerate the technology transfer into product development.

Fourth, the next generation of mobile communications (6G) is predicted to
generate higher
energy densities in the near field and support ambient backscatter protocols
on the infrastructure side. This could fundamentally reposition the RF EH
category, which has hitherto been structurally limited
to low power densities,
and for the first time, open up usable ambient RF densities exceeding
\SI{1}{\micro\watt\per\centi\metre\squared} in urban environments.

\textit{Final assessment:} Energy harvesting has crossed the threshold from
the laboratory concept to industrial reality without having exhausted its
full
potential. The technology is ready for
low-duty-cycle IoT applications in buildings and industry but not yet for
universal battery replacement in more power-intensive systems. The path to
self-powered sensor technology does not lie in a single breakthrough
in converter physics but in the systematic optimization of the
system chain from the harvester through power management to the load.
Thus, this study provides a quantitative
basis for decision making. As broadband kinetic
harvesters
and integrated dual-source PMICs become increasingly market-ready, the
identified system-level
limits will gradually be pushed back -- the methodological basis for their
evaluation remains valid regardless of technological progress.

\begin{dci}
The authors declare that they have no
affiliations with or involvement in any organization or entity with any
financial interest in the subject matter or materials discussed in this
manuscript.
\end{dci}
%\end{verbatim}

%\begin{verbatim}
\begin{funding}
This study was not funded by any source. This work was
carried out as part of the master’s program, a lecture series at Wilhelm
Büchner
University, Darmstadt, Germany. The authors
Adrian Büning and Rüdiger G.
Ballas received no financial support for this
work.
\end{funding}
%\end{verbatim}

%\begin{verbatim}
\begin{sm}
The manuscript does not include additional data to
support this research. The necessary data were obtained from the
reference list.
\end{sm}
\bibliographystyle{SageV} 
\bibliography{Energy_Harvesting.bib}

\begin{thebibliography}{10}
\providecommand{\url}[1]{\texttt{#1}}
\providecommand{\urlprefix}{URL }
\expandafter\ifx\csname urlstyle\endcsname\relax
  \providecommand{\doi}[1]{DOI:\discretionary{}{}{}#1}\else
  \providecommand{\doi}{DOI:\discretionary{}{}{}\begingroup
  \urlstyle{rm}\Url}\fi
\providecommand{\eprint}[2][]{\url{#2}}

\bibitem{Akinaga2020}
Akinaga H.
\newblock {Recent advances and future prospects in energy harvesting
  technologies}.
\newblock \emph{Jpn J Appl Phys} 2020; 59(11): 110201.
\newblock \urlprefix\url{https://doi.org/10.35848/1347-4065/abbfa0}.

\bibitem{Jonsson2025}
{Ericsson Mobility Report} 2025;
  \urlprefix\url{https://www.ericsson.com/en/reports-and-papers/mobility-report/reports}.

\bibitem{Harper2019}
Harper G, Sommerville R, Kendrick E et~al.
\newblock {Recycling lithium-ion batteries from electric vehicles}.
\newblock \emph{Nature} 2019; 575(7781): 75--86.
\newblock \urlprefix\url{https://pubmed.ncbi.nlm.nih.gov/31695206}.

\bibitem{Du2025}
Du H, Lu J, Zhang W et~al.
\newblock {Advancements and Future Prospects of Energy Harvesting Technology in
  Power Systems}.
\newblock \emph{Micromachines (Basel)} 2025; 16(8): 964.
\newblock \urlprefix\url{https://pubmed.ncbi.nlm.nih.gov/40872471}.

\bibitem{Spies2026}
Spies P.
\newblock {Energy Harvesting - Autarke Energieversorgung}.
\newblock \emph{Fraunhofer-Institut f{\"u}r Integrierte Schaltungen IIS} 2026;
  \urlprefix\url{https://www.iis.fraunhofer.de/de/ff/lv/iot-system/tech/energy-harvesting.html}.

\bibitem{2026a}
{Bluetooth Technology Overview}.
\newblock \emph{Bluetooth} 2026;
  \urlprefix\url{https://www.bluetooth.com/learn-about-bluetooth/tech-overview/}.

\bibitem{2013d}
{{IEC} 62591 WirelessHART System Engineering Guide}.
\newblock \emph{HART Communication Foundation} 2013;
  \urlprefix\url{https://www.fieldcommgroup.org/sites/default/files/imce_files/technology/documents/WirelessHART_system_eng_guide.pdf}.

\bibitem{Tran2020}
Tran DC, Ibrahim R and Bingi K.
\newblock {Battery's Life-Time Estimation of Industrial WirelessHART Sensor
  Actuator Node}.
\newblock \emph{Arabian Journal for Science and Engineering} 2020; 45(8):
  6287--6295.
\newblock \urlprefix\url{https://doi.org/10.1007/s13369-020-04391-z}.

\bibitem{Hansen2020}
Hansen A.
\newblock {Solve 6 Leading Pressure and Temperature Measurement Issues Using
  Advanced Instrumentation}.
\newblock \emph{Emerson} 2020;
  \urlprefix\url{https://www.emersonautomationexperts.com/2020/measurement-instrumentation/solve-6-leading-pressure-and-temperature-measurement-issues/}.

\bibitem{Someya2016}
Someya T, Bao Z and Malliaras GG.
\newblock {The rise of plastic bioelectronics}.
\newblock \emph{Nature} 2016; 540(7633): 379--385.
\newblock \urlprefix\url{https://pubmed.ncbi.nlm.nih.gov/27974769}.

\bibitem{Zhao2026}
Zhao L, Chen Z, Chen X et~al.
\newblock {Design and analysis of a mechanically intelligent system for
  biomechanical energy harvesting}.
\newblock \emph{Applied Mathematics and Mechanics} 2026; 47(2): 235--254.
\newblock \urlprefix\url{https://doi.org/10.1007/s10483-026-3353-7}.

\bibitem{Wang2026a}
Wang C, Liu J, Li A et~al.
\newblock {A high-sensitivity {CMOS} rectifier with wide input power range for
  ambient {RF} energy harvesting}.
\newblock \emph{AEU - International Journal of Electronics and Communications}
  2026; 206: 156181.
\newblock \urlprefix\url{https://doi.org/10.1016/j.aeue.2025.156181}.

\bibitem{Bouguera2018}
Bouguera T, Diouris JF, Chaillout JJ et~al.
\newblock {Energy Consumption Model for Sensor Nodes Based on LoRa and
  LoRaWAN}.
\newblock \emph{Sensors (Basel)} 2018; 18(7): 2104.
\newblock \urlprefix\url{https://pubmed.ncbi.nlm.nih.gov/29966354}.

\bibitem{Grandhi2025}
Grandhi GK, Koutsourakis G, Blakesley JC et~al.
\newblock {Promises and challenges of indoor photovoltaics}.
\newblock \emph{Nature Reviews Clean Technology} 2025; 1(2): 132--147.
\newblock \urlprefix\url{https://doi.org/10.1038/s44359-024-00013-1}.

\bibitem{Dutt2025}
Dutt AS, Pulumati NB, Deng K et~al.
\newblock {High Power Density Micro Thermoelectric Generators for Powering
  IoTs}.
\newblock \emph{Advanced Electronic Materials} 2025; 11(2): 3.
\newblock \urlprefix\url{https://doi.org/10.1002/aelm.202400198}.

\bibitem{Luo2026}
Luo N, Wang Z, Verma AK et~al.
\newblock {Printed origami thermoelectric generator achieves > 20
  Wm\textsuperscript{-}² from low-grade heat via material and process design}.
\newblock \emph{Nat Commun} 2026; 17(1): 1259.
\newblock \urlprefix\url{https://pubmed.ncbi.nlm.nih.gov/41620426}.

\bibitem{Li2026}
Li X, Yin L, Li P et~al.
\newblock {Phase-shift engineered triboelectric nanogenerators for
  constant-voltage output and efficient energy harvesting}.
\newblock \emph{Communications Materials} 2026; 7(1): 0.
\newblock \urlprefix\url{https://doi.org/10.1038/s43246-026-01091-3}.

\bibitem{Dembowski2011}
Dembowski K.
\newblock \emph{Energy Harvesting f{\"u}r die Mikroelektronik Energieeffiziente
  und -autarke L{\"o}sungen f{\"u}r drahtlose Sensorsysteme}.
\newblock VDE-Verlag Berlin, 2011.

\bibitem{Wang2023}
Wang Y, Cao X and Wang N.
\newblock {Recent Progress in Piezoelectric-Triboelectric Effects Coupled
  Nanogenerators}.
\newblock \emph{Nanomaterials (Basel)} 2023; 13(3): 385.
\newblock \urlprefix\url{https://pubmed.ncbi.nlm.nih.gov/36770350}.

\bibitem{Kay2025}
Kay AM, Ahmed SN, Burridge N et~al.
\newblock {Optimising photovoltaic modules for indoor energy-harvesting
  systems}.
\newblock \emph{Journal of Physics: Energy} 2025; 7(3): 035019.
\newblock \urlprefix\url{https://doi.org/10.1088/2515-7655/ade38b}.

\bibitem{Yufenyuy2026}
Yufenyuy SW, Mengata GM, Nneme LN et~al.
\newblock {Indoor photovoltaic energy harvesting system based on maximum power
  point control for battery-free smart sensors}.
\newblock \emph{Computers and Electrical Engineering} 2026; 133: 111046.
\newblock \urlprefix\url{https://doi.org/10.1016/j.compeleceng.2026.111046}.

\bibitem{Decitre2025}
Decitre H, McDaid A, Doughlas S et~al.
\newblock {High-performance, mini modules of halide perovskite indoor
  photovoltaics with carbon counter electrode and sensor powering}.
\newblock \emph{Journal of Physics: Energy} 2025; 7(3): 035023.
\newblock \urlprefix\url{https://doi.org/10.1088/2515-7655/ade501}.

\bibitem{Wang2024a}
Wang W, Cui Y, Yu Y et~al.
\newblock {Indoor organic photovoltaic module with 30.6 $\SI{}{\percent}$
  efficiency for efficient wireless power transfer}.
\newblock \emph{Nano Energy} 2024; 128: 109893.
\newblock \urlprefix\url{https://doi.org/10.1016/j.nanoen.2024.109893}.

\bibitem{Elawady2026}
Elawady YT, Elmorsy MR, Abdel-Latif E et~al.
\newblock {Pushing the limits of indoor photovoltaics:  
  $\SI{25.65}{\percent}$ efficient tandem {DSSC}s with complementary N719 and
  piperonal sensitizers}.
\newblock \emph{Dyes and Pigments} 2026; 247: 113451.
\newblock \urlprefix\url{https://doi.org/10.1016/j.dyepig.2025.113451}.

\bibitem{Tountas2025}
Tountas M, Anagnostou K, Polyzoidis C et~al.
\newblock {Enhanced efficiency and stability in indoor organic photovoltaics
  with spray-deposited, liquid-processable MoS\textsubscript{2} and
  {WS}\textsubscript{2} hole transport layers}.
\newblock \emph{Discover Materials} 2025; 5(1): 4.
\newblock \urlprefix\url{https://doi.org/10.1007/s43939-025-00270-2}.

\bibitem{2026b}
{Amorphous Silicon Cells}.
\newblock \emph{Panasonic Industry Europe GmbH} 2026;
  \urlprefix\url{https://industry.panasonic.eu/products/energy-building/amorphous-solar-cells}.

\bibitem{Freunek2013}
Freunek M, Freunek M and Reindl LM.
\newblock {Maximum efficiencies of indoor photovoltaic devices}.
\newblock \emph{IEEE Journal of Photovoltaics} 2013; 3(1): 59--64.
\newblock \urlprefix\url{https://doi.org/10.1109/jphotov.2012.2225023}.

\bibitem{Green2025}
Green M, Dunlop E, Yoshita M et~al.
\newblock {Solar Cell Efficiency Tables (Version 66)}.
\newblock \emph{Progress in Photovoltaics: Research and Applications} 2025;
  33(7): 795--810.
\newblock \urlprefix\url{https://doi.org/10.1002/pip.3919}.

\bibitem{Sherkat2025}
Sherkat N, Pelz U and Woias P.
\newblock {Maximized power output of {PCB}-based vertical micro thermoelectric
  generators}.
\newblock \emph{Journal of Physics: Energy} 2025; :
  2\urlprefix\url{https://doi.org/10.1088/2515-7655/ae0eec}.

\bibitem{Kuang2025}
Kuang N, Kang Y, Lou B et~al.
\newblock {High power density of flexible thermoelectric generator with low
  thermal resistance model based on body heat harvesting}.
\newblock \emph{Chemical Engineering Journal} 2025; 506: 159682.
\newblock \urlprefix\url{https://doi.org/10.1016/j.cej.2025.159682}.

\bibitem{Miao2024}
Miao L, Zhu S, Liu C et~al.
\newblock {Comfortable wearable thermoelectric generator with high output
  power}.
\newblock \emph{Nat Commun} 2024; 15(1): 8516.
\newblock \urlprefix\url{https://pubmed.ncbi.nlm.nih.gov/39353932}.

\bibitem{Prasad2024}
Bermel P, Das NC and Omair Z (eds.).
\newblock \emph{Multi-source energy harvesting technology using piezoelectric
  and thermoelectric materials}. SPIE, 2024.

\bibitem{Radeef2025}
Radeef ZS, Jweri ARK, Alsayah AM et~al.
\newblock {Advances in piezoelectric energy harvesting: Materials,
  configurations, and power optimisation strategies}.
\newblock \emph{Results Eng} 2025; 28: 107782.
\newblock \urlprefix\url{https://doi.org/10.1016/j.rineng.2025.107782}.

\bibitem{Ren2025a}
Ren Z, Deng S, Shao J et~al.
\newblock {Ultrahigh-power-density flexible piezoelectric energy harvester
  based on freestanding ferroelectric oxide thin films}.
\newblock \emph{Nat Commun} 2025; 16(1): 3192.
\newblock \urlprefix\url{https://pubmed.ncbi.nlm.nih.gov/40180966}.

\bibitem{He2025a}
He Q, Lee M and Wu W.
\newblock {Fully integrated magneto-mechano-triboelectric nanogenerator for
  power-line stray magnetic field harvesting with record 48.2
  mW/cm\textsuperscript{3} packaged power density}.
\newblock \emph{Nano Energy} 2025; 145: 111449.
\newblock \urlprefix\url{https://doi.org/10.1016/j.nanoen.2025.111449}.

\bibitem{Duan2023}
Duan Y, Xu H, Liu S et~al.
\newblock {Scalable rolling-structured triboelectric nanogenerator with high
  power density for water wave energy harvesting toward marine environmental
  monitoring}.
\newblock \emph{Nano Research} 2023; 16(9): 11646--11652.
\newblock \urlprefix\url{https://doi.org/10.1007/s12274-023-6035-x}.

\bibitem{Wang2025c}
Wang W, Zhang J, Sun X et~al.
\newblock {A Compact Five-Band Omnidirectional {RF} Ambient Energy Harvesting
  System for IoT Applications}.
\newblock \emph{IEEE Access} 2025; 13: 86110--86119.
\newblock \urlprefix\url{https://doi.org/10.1109/access.2025.3569843}.

\bibitem{Keshavarz2022}
Keshavarz R and Shariati N.
\newblock {Highly Sensitive and Compact Quad-Band Ambient {RF} Energy
  Harvester}.
\newblock \emph{IEEE Trans Ind Electron} 2022; 69(4): 3609--3621.
\newblock \urlprefix\url{https://doi.org/10.1109/tie.2021.3075888}.

\bibitem{Ha2024}
Ha TD, Nie X, Ba\v{g}cı H et~al.
\newblock {A Low-Profile, Wide-Angle, and Bandwidth- Enhanced Rectenna for
  Radiative Energy Harvesting in the 12 {GH}z Band}.
\newblock \emph{IEEE Antennas and Wireless Propagation Letters} 2024; 23(11):
  3807--3811.
\newblock \urlprefix\url{https://doi.org/10.1109/lawp.2024.3387925}.

\bibitem{Mohammadshah2023}
Mohammadshah I, Adelpour Z and Sadeghi M.
\newblock {Customizable and upgradable design triple-band dual circular
  polarization rectenna for ambient {RF} energy harvesting}.
\newblock \emph{AEU - International Journal of Electronics and Communications}
  2023; 166: 154662.
\newblock \urlprefix\url{https://doi.org/10.1016/j.aeue.2023.154662}.

\bibitem{Yu2025}
Yu C, Wang J, Zhao P et~al.
\newblock {Low-frequency vibration energy harvesting using
  electret-piezoelectric complementary coupling with optimized bandwidth and
  power density}.
\newblock \emph{Journal of Cleaner Production} 2025; 532: 146953.
\newblock \urlprefix\url{https://doi.org/10.1016/j.jclepro.2025.146953}.

\bibitem{Mirza2021}
Mirza AF, Mansoor M, Zerbakht K et~al.
\newblock {High-efficiency hybrid {PV}-TEG system with intelligent control to
  harvest maximum energy under various non-static operating conditions}.
\newblock \emph{Journal of Cleaner Production} 2021; 320: 128643.
\newblock \urlprefix\url{https://doi.org/10.1016/j.jclepro.2021.128643}.

\bibitem{Gurbuz2023}
G{\"u}rb{\"u}z H, Demirt{\"u}rk S, Ak{\c c}ay H et~al.
\newblock {Thermal stabilization and energy harvesting in a solar
  {PV}/T-PCM-TEG hybrid system: A case study on the design of system
  components}.
\newblock \emph{Energy Convers Manage} 2023; 294: 117536.
\newblock \urlprefix\url{https://doi.org/10.1016/j.enconman.2023.117536}.

\bibitem{Becker2021}
Becker T and Kiziroglou ME.
\newblock {Energy harvesting for a green internet of things, {PSMA} White
  Paper}.
\newblock \emph{PSMA Energy Harvesting Technical Committee} 2021; .

\bibitem{2026c}
{Kinetic Switches}.
\newblock \emph{EnOcean} 2026;
  \urlprefix\url{https://www.enocean.com/en/product-category/kinetic-switches/}.

\bibitem{2026d}
{Light Energy Harvesting Module Generation 3 ({LEH}3)}.
\newblock \emph{Epishine} 2026;
  \urlprefix\url{https://www.epishine.com/products/indoor-solar-cells}.

\bibitem{2026e}
{Power Pucks - Energy harvesting solutions for wireless}.
\newblock \emph{Perpetua by Grace Technologies} 2026;
  \urlprefix\url{https://perpetuapower.com/home-page/power-pucks/}.

\bibitem{2026f}
{{TE}-Power {NODE} Self-Sufficient Wireless Sensor System - Datasheet}.
\newblock \emph{micropelt} 2026; .

\bibitem{2026g}
{{VS}1 - Energy Harvesting Sensor}.
\newblock \emph{ReVibe} 2026;
  \urlprefix\url{https://revibeenergy.com/products/vs1-vibration-sensor/}.

\bibitem{2026h}
{Introducing: The Wiliot Gen3 IoT Pixel -- Debuting at {NRF} 2026}.
\newblock \emph{Wiliot} 2026;
  \urlprefix\url{https://www.wiliot.com/blog/introducing-gen3-iot-pixel}.

\bibitem{2026i}
{Powercast j Products j {RF} Wireless Power j {PCC}114}.
\newblock \emph{Powercast} 2026;
  \urlprefix\url{https://www.powercastco.com/products/rf-wireless/edge-node-pcc114}.

\bibitem{2026j}
{Smartwatch Powered by You - {MATRIX} PowerWatch 2}.
\newblock \emph{Indiegogo} 2026;
  \urlprefix\url{https://www.indiegogo.com/de/projects/teamjuno/smartwatch-powered-by-you-matrix-powerwatch-2}.

\bibitem{2026k}
{Self-Powered Intelligence Everywhere}.
\newblock \emph{Matrix} 2026; \urlprefix\url{https://www.matrixindustries.com}.

\bibitem{Song2019}
Song V.
\newblock {{ACCESSORIES} \& {WEARABLES} This Body Heat-Powered Smartwatch May
  Never Die, but It Sure Made Me Want To}.
\newblock \emph{Gizmodo} 2019;
  \urlprefix\url{https://gizmodo.com/this-body-heat-powered-smartwatch-may-never-die-but-it-1839674673}.

\bibitem{2026l}
{Instinct 2 Solar Graphite}.
\newblock \emph{Garmin} 2026;
  \urlprefix\url{https://www.garmin.com/en-US/p/775697/pn/010-02627-10/}.

\bibitem{2026m}
{Garmin Solar Technology: Deep Dive -- Power Glass, {MIP}, and Forever
  Battery}.
\newblock \emph{the5krunner} 2026;
  \urlprefix\url{https://the5krunner.com/2025/11/27/garmin-solar-technology-power-glass-unlimited-battery-mip/}.

\bibitem{Kim2025a}
Kim JH, Yoon H, Viswanath S et~al.
\newblock {Conformable Piezoelectric Devices and Systems for Advanced Wearable
  and Implantable Biomedical Applications}.
\newblock \emph{Annu Rev Biomed Eng} 2025; 27(1): 255--282.
\newblock \urlprefix\url{https://pubmed.ncbi.nlm.nih.gov/40310886}.

\bibitem{2026n}
{{AEM}13920 High-efficiency dual-source constant voltage and {MPPT} boost
  {PMIC} with {DCDC} output}.
\newblock \emph{e-peas} 2026;
  \urlprefix\url{https://e-peas.com/product/aem13920/}.

\bibitem{2024d}
{Dracula Technologies Selected by {STM}icroelectronics for Full Autonomous
  {MCU}; Joining {ST} Partner Program}.
\newblock \emph{Dracula Technologies} 2024;
  \urlprefix\url{https://dracula-technologies.com/dracula-technologies-selected-by-stmicroelectronics-for-full-autonomous-mcu-joining-st-partner-program/}.

\end{thebibliography}

%\begin{thebibliography}{99}
%\bibitem[Kopka and Daly(2003)]{R1}
%Kopka~H and Daly~PW (2003) \textit{A Guide to \LaTeX}, 4th~edn.
%Addison-Wesley.
%
%\bibitem[Lamport(1994)]{R2}
%Lamport~L (1994) \textit{\LaTeX: a Document Preparation System},
%2nd~edn. Addison-Wesley.
%
%\bibitem[Mittelbach and Goossens(2004)]{R3}
%Mittelbach~F and Goossens~M (2004) \textit{The \LaTeX\ Companion},
%2nd~edn. Addison-Wesley.
%
%\end{thebibliography}

\end{document}